\documentclass[aps,prb,amsmath,amssymb,twocolumn,showpacs,superscriptaddress,secnumarabic,nofootinbib]{revtex4-2}
\usepackage{graphicx}  
\makeatletter
\let\OriginalIncludeGraphics\includegraphics
\renewcommand{\includegraphics}[2][]{%
  \IfFileExists{#2}{%
    \OriginalIncludeGraphics[#1]{#2}%
  }{%
    \begingroup
    \setlength{\fboxsep}{6pt}%
    \fbox{\parbox[c][0.22\textheight][c]{0.82\linewidth}{\centering\footnotesize Missing figure:\\ \texttt{\detokenize{#2}}}}%
    \endgroup
  }%
}
\makeatother
\usepackage{dcolumn}   
\usepackage{bm}   
\usepackage{times}
\usepackage{physics}
\usepackage{dsfont}
\usepackage{siunitx}
\usepackage[utf8]{inputenc}
\usepackage[T1]{fontenc}
\usepackage[colorlinks, citecolor=blue]{hyperref}

\newcommand{\be}{\begin{equation}}
\newcommand{\ee}{\end{equation}}

\newcommand{\B}{{\boldsymbol B}}

\usepackage{xcolor}

\makeatletter

\renewcommand\thesection{\Roman{section}}
\renewcommand\thesubsection{\thesection.\arabic{subsection}}

\newcounter{subsubsubsection}[subsubsection]

\makeatother

\begin{document}

\title{Nonreciprocal magnetotransport through unidimensional helical states in crystalline Bismuth Josephson junctions
}
\author{Matthieu Bard}
\affiliation{Universit\'e Paris-Saclay, CNRS, Laboratoire de Physique des Solides, 91405 Orsay, France.}
\author{Alexandre Bernard}
\affiliation{Universit\'e Paris-Saclay, CNRS, Laboratoire de Physique des Solides, 91405 Orsay, France.}
\author{Alik Kasumov}
\affiliation{Universit\'e Paris-Saclay, CNRS, Laboratoire de Physique des Solides, 91405 Orsay, France.}
\author {Y. A. Kasumov}
\author{D. Volkov}
\author{Franck Fortuna}
\affiliation{Universit\'e Paris-Saclay, CNRS, Laboratoire de Physique des Solides, 91405 Orsay, France.}
\author{Meydi Ferrier}
\affiliation{Universit\'e Paris-Saclay, CNRS, Laboratoire de Physique des Solides, 91405 Orsay, France.}
\author{Richard Deblock}
\affiliation{Universit\'e Paris-Saclay, CNRS, Laboratoire de Physique des Solides, 91405 Orsay, France.}
\author{François Brisset}
\affiliation{Institut de Chimie Mol\'eculaire et des Mat\'eriaux d'Orsay, Univ. Paris-Sud, Universit\'e Paris-Saclay, CNRS UMR 8182, Orsay Cedex, 91405, France}
\author{Nathaniel Finding}
\affiliation{C2N Universit\'e Paris-Saclay}
\author{Gilles Patriarche}
\affiliation{C2N Universit\'e Paris-Saclay}
\author{Sophie Gu\'eron}
\affiliation{Universit\'e Paris-Saclay, CNRS, Laboratoire de Physique des Solides, 91405 Orsay, France.}
\author{H\'el\`ene Bouchiat}
\affiliation{Universit\'e Paris-Saclay, CNRS, Laboratoire de Physique des Solides, 91405 Orsay, France.}

\date{\today}

\begin{abstract}
We investigate nonreciprocal magnetotransport in crystalline bismuth nanowires connected to superconducting electrodes, both in the normal state (above the electrode superconducting critical temperature) and in the proximity-induced superconducting state where a supercurrent flows through the wire. In the induced superconducting state, nonreciprocity takes the form of a Josephson diode effect -- a different critical current for positive and negative current bias. In the normal state, nonreciprocity takes the form of a bilinear magnetoresistance, linear in both current and magnetic field. In the device on which we conducted experiments both in the normal and superconducting states, we find that both nonreciprocal responses display closely matching dependence on the magnetic field orientation, including a sign change at the same in-plane field angle. This suggests a common origin for both responses: a current-induced spin polarization along a well defined crystalline axis. The field dependence of the nonreciprocal critical current is consistent with a situation in which the supercurrent is carried by $\sim 50-100$ spin-momentum-locked, ballistic one-dimensional helical channels, in agreement with the bulk higher-order crystalline topology of bismuth established in previous works. These measurements are complemented with \textit{ab initio} calculations of the (nested) Wilson loops and spin-resolved topology of bulk bismuth, surface angular momentum texture, as well as the Rashba-Edelstein response of the crystal facets for different nanowire devices to be published in \cite{Bard_Gerber2027}. 
\end{abstract}

\maketitle
\section{Introduction}

Nonreciprocal magnetotransport refers to transport responses that depend on the sign of the bias current in the presence of a magnetic field. In normal conductors nonreciprocity manifests as a nonlinear contribution to $dV/dI(I)$ that is proportional to both current and magnetic field and is commonly termed bilinear magnetoresistance (BMR), see for example \cite{Vignale,Bibes}. In proximity Josephson junctions, nonreciprocity manifests as a field-dependent superconducting diode effect, in which the critical current depends on the sign of the current, and is not an even function of magnetic field \cite{Strunk}.
Particularly strong nonreciprocal effects are expected in
systems with strong spin-orbit coupling: a bias current can induce a non-equilibrium spin polarization via the Edelstein effect~\cite{Edelstein, Dyakonov}. 
In the presence of a magnetic field, the coupling between the field and the current-induced spin polarization can then produce transport
responses that depend on the relative orientation of current, field, and spin texture, leading to nonreciprocal transport in both the normal and superconducting regimes, as observed in the present work. 
In this paper, we focus on crystalline bismuth (Bi) nanowires contacted by superconducting tungsten electrodes.
Past experiments on bismuth nanowire Josephson junctions have determined that supercurrents run ballistically over
micrometer-scale distances through a relatively small number of quasi-one-dimensional (1D) conducting channels~\cite{Li2014,Murani2017,Bernard2023}.
This conclusion was reached given the measured magnetic-field interference patterns of the junctions and the sawtooth-shaped current-phase relations (CPR) that were measured, a striking signature of
well-transmitted ballistic channels. These observations are consistent with theoretical proposals that crystalline bismuth
can host topological hinge states associated with higher-order topology~\cite{schindler2018higherordera}, and with recent observations of edge-dominated supercurrents
in other bulk-conducting topological materials~\cite{liu2026snte}. 
In inversion-symmetric rhombohedral bismuth,
such hinge states are expected to occur at boundaries between
surfaces characterized by distinct topological mass terms.
The hinge channels form Kramers pairs of counterpropagating
1D modes related by time-reversal ($\mathcal{T}$) symmetry.
Although real nanowires generally break the ideal crystalline
symmetries assumed in higher-order topological models,
transport and STM experiments~\cite{AliEarlyBismuth,herveHingeSTM,Zhao2025,VidyaTaylor2021NatComm} nevertheless
are consistent with the existence of narrow quasi-one-dimensional states
along surface step edges and facet boundaries in bismuth
nanostructures.

In the present work we focus on nonreciprocal transport in crystalline bismuth nanowires, presenting a unified set of measurements in both the normal (non superconducting, N) and proximity-induced superconducting (S) states of the same nanowire. The nanowire axis and the orientation of the principal crystallographic directions relative to the substrate plane were identified by scanning transmission electron microscopy (STEM). This information is essential for the interpretation of the strong angular dependence of the nonreciprocal response that we find.
 The key experimental result is that the angular dependence of the superconducting diode response and the normal-state BMR closely track each other, and change sign at the same in-plane field angle. This supports the hypothesis of a common origin for the two nonreciprocal responses, namely a current-induced spin density pinned to a well-defined crystalline axis of the wire. 

The paper is organized as follows: In Section~\ref{nonrecipSOC} we recall basic relations between nonreciprocal magnetotransport and the Edelstein effect in noncentrosymmetric devices, contrasting the case of a 2D system with Rashba spin-orbit interactions and the case of a single 1D helical state at the edge of a 2D topological insulator or a 3D second order topological insulator. 
In Section~\ref{magnetotransporthelical} we discuss experiments on a Bi nanowire, whose nonreciprocal response was determined both in the proximity-induced superconducting regime and the normal regime, sample S1. Three other Bi nanowires, samples S2, S3 and S4, whose responses were measured in only one of the two regimes, are presented in the Appendix~\ref{extradata}. We first present the crystallographic structure of S1, determined via transmission electron microscopy (TEM). We then present the nonreciprocal response in the proximity-induced superconducting regime. 
We measure the variations with field of the critical current for positive and negative current bias, $I_c^+(B)$ and $I_c^-(B)$. Time-reversal symmetry $\mathcal{T}$ maps the
positive critical current branch at field $B$ to the negative
critical current branch at field $-B$:
\(
I_c^{+}(B)=I_c^{-}(-B)
\).
Indeed, under
\(
\mathcal T:(\phi,B,I)\rightarrow(-\phi,-B,-I)
\),
the CPR satisfies
\(
I(\phi,B)=-I(-\phi,-B)
\),
so reciprocity relates opposite-current branches at opposite
magnetic fields rather than enforcing
\(
I_c^{+}(B)=I_c^{-}(B)
\)~\cite{Budzin2008PRL,Assouline}. 
The superconducting diode effect is precisely the remaining
inequivalence
\(
I_c^{+}(B)\neq I_c^{-}(B)
\)
at fixed field. We observe a pronounced superconducting diode effect, which we quantify, following previous works~\cite{Shabani,Strunk,Parkin}, 
via the dimensionless coefficient known as the diode efficiency:
\begin{equation}
\eta(\mathbf{B})=\frac{I_c^+(\mathbf{B})-I_c^-(\mathbf{B})}{I_c^+(\mathbf{B})+I_c^-(\mathbf{B})}.
\label{eq:eta}
\end{equation}
As generally observed, we find that at low magnetic field $\eta(\bf{B})$, an odd function of $B$, is linear in $B$ for a fixed in-plane field orientation. We also find that the slope and magnitude of the low-field response strongly depends on the in-plane field angle. The nonreciprocal signal changes sign at a well-defined in-plane angle and exhibits a clear maximum. We note that a purely geometrical or inductive effect would not cause the weak temperature dependence of the characteristic nonreciprocity parameters we find, given that over this temperature range the critical current is seen to decrease significantly. The self-field estimated from the Biot-Savart law is also not large enough to explain the phenomena we report.
We therefore provide an interpretation in which the several one-dimensional (1D) supercurrent-carrying channels interfere, via spin-orbit-induced Zeeman phase shifts. We also include the effect of current-induced spin density. The phenomenological model we build, detailed in Appendix \ref{Modelofinterference}, reproduces the large field scale of the critical current decay (much larger than that occurring in junctions with uniformly distributed supercurrent). We find that the shape and large magnitude of the diode efficiency are reproduced in a model that assumes an imbalance of helicities (helicity being the spin orientation for a given sign of kinetic momentum) and includes the current-induced modification of the CPR, which has not been considered thus far in the literature.

We then turn to the normal state, accessed by raising the temperature above the critical temperature of the superconducting tungsten electrodes. Nonlinear transport is probed by measuring the second-harmonic voltage response $V_{2\omega}$ to an \emph{ac} current excitation $I_{\omega}$, yielding the leading nonlinear contribution to $V(I)$. At low field, the nonlinear signal contains a component linear in $B$, which we take to be the BMR contribution. Mechanisms for the BMR in helical channels include spin-dependent scattering generated by disorder in the spin-orbit potential~\cite{Gorini,Fert21}. In bismuth, additional surface-state contributions are expected to complicate this analysis, but the observed magnitude and the angular correspondence with the superconducting diode response support the hypothesis of a specific axis of the current-induced spin density controlling the nonreciprocal response.

To summarize, we demonstrate nonreciprocal magnetotransport in crystalline Bi nanowires in both the normal and proximity-induced superconducting regimes. Devices exhibit a pronounced superconducting diode effect in the critical current and a sizable normal-state BMR. The central result is that these two nonreciprocal responses share the same angular dependence in the same device, including a sign reversal at the same in-plane field angle, which indicates a common origin. The results support an interpretation in which nonreciprocity is governed by a current-induced spin accumulation along a sample-dependent crystalline axis, with supercurrent carried by several ballistic one-dimensional channels. 

\section{Nonreciprocal transport as a signature of spin-orbit interactions}
\label{nonrecipSOC}

\subsection{Nonlinear magnetotransport in noncentrosymmetric conductors}\label{sec:nonlinconduct}
 Broken spatial inversion symmetry $\mathcal{I}$ in a two terminal conductor is expected to lead to nonreciprocal magneto-transport, i.e. a resistance which depends on the sign of the current and has an odd component in magnetic field~\cite{Riken}. Nonreciprocal magnetotransport was initially observed in macroscopic systems with the form of a helix, such as macroscopic coils ~\cite{Rikken2002}. At the mesoscopic level, electron-electron interactions were shown to induce nonreciprocal transport in disordered phase-coherent systems~\cite{Marcus,Angers}. 
Crystals in which the atoms form a helix, such as chiral carbon nanotubes ~\cite{Rikken2002} and trigonal tellurium also display nonreciprocal magnetotransport ~\cite{Rikken2019,Liu2023,Hueso2023}. 
Inversion-symmetry breaking can then be considered a necessary, though not always sufficient, condition for observing bilinear transport in a device, regardless of its origin, which can range from its atomic structure, global shape or mesoscopic scales, including the asymmetry of its contacts (see Appendix ~\ref{Modelofinterference}).

In devices with magnetic field-dependent resistance, nonreciprocity appears as a nonlinear contribution to the current-versus-voltage curve:
\begin{equation}
V (I) =R_0\left( I(1 + A B^2) + \gamma I^2B + ...\right ),
\end{equation}
where $R_0$ is the linear resistance at $B=0$ \cite{Guillet} . The coefficient $\gamma$ characterizes the bilinear magnetoresistance $R_\textit{BMR}$: 
\begin{equation}
 \frac{R_{BMR}}{R_0} = \gamma IB.
 \label{gamma}
\end{equation}
The BMR is then modeled by introducing an effective magnetic field~\cite{Bibes,Gorini,Guillet}
\begin{equation}\label{eq:beff}
B_{\mathrm{eff}}=\beta I ,
\end{equation}
which parametrizes the current-induced magnetic self-induction and spin or orbital magnetization. 
Assuming that the linear two-probe magnetoresistance is even under
$B\rightarrow -B$, the leading small-field correction near $B=0$ is quadratic:
\begin{equation}
R(B)/R_0-1\simeq A(B+B_{\mathrm{eff}})^2 .\label{eq:quadraticexpansion}
\end{equation}

Expanding in powers of current gives
\begin{equation}
\frac{R(B)-R_0}{R_{0}}
=
AB^2+2A\beta IB+A\beta^2I^2 .
\end{equation}
Keeping only terms linear in current yields
\begin{equation}
\frac{R_\textit{BMR}}{R_0}=2A\beta IB ,
\end{equation}
so that
\begin{equation}
\gamma=2A\beta . \label{eq:BMRgamma}
\end{equation}

This description is a phenomenological transport parametrization rather than a microscopic theory~\cite{Bibes,Gorini,Guillet}. The only assumptions entering Eqs.~\eqref{eq:quadraticexpansion}-\eqref{eq:BMRgamma} are that the current-induced magnetisation can be represented by an effective field proportional to $I$, and that the linear resistance is even in $B$ near $B=0$ as expected for two probes time-reversal-symmetric conducting devices \cite{Onsager}. 

Bilinear magnetotransport has recently been used to determine SOC in 2D conducting systems, including surface states with Rashba SOC~\cite{Rashba},
SOC in semiconductors~\cite{Guillet} and 2D oxide interfaces~\cite{Bibes}, surface states of 3D topological insulators~\cite{Vignale}, Fermi arcs in Weyl semimetals~\cite{Fermiarcs} and, finally, in the 2D topological insulator WTe$_2$~\cite{Cobden,Liu2023}. These systems have different microscopic electronic structures. The common feature contributing to bilinear magnetotransport is that SOC produces momentum-dependent spin expectation values in the conducting states. A transport current changes the occupation of momentum space states and can therefore generate a nonequilibrium spin polarization, i.e. an Edelstein response~\cite{Dyakonov,EdelsteinN}.

\subsection{Estimates of the nonreciprocal transport due to spin-orbit interactions in two simple cases: 2D isotropic Rashba surface and 1D helical mode}\label{sec:rashbaSOC}
\subsubsection{Edelstein effect in the normal state}

Since transport in bismuth nanowires is expected to occur via both 2D (Rashba spin-split) surface states and 1D helical states, it is worthwhile to compare current-induced spin density in both types of states. 

i) Current-induced spin polarization in an isotropic Rashba spin-split surface

In the simplest description of an isotropic 2D system with Rashba SOC, one considers an effective spin Hamiltonian that couples the Bloch wavevector $\mathbf{k}$ to the electronic spin, represented by the Pauli matrices $\bm{\sigma}$~\cite{Rashba1959}:
\begin{equation}
H_R = \alpha_R\,\hat{\mathbf{z}}\cdot
(\mathbf{k}\times\bm{\sigma}),
\label{eq:Hrashba}
\end{equation}
where $\alpha_R$ is the Rashba SOC parameter and $\hat{\mathbf{z}}$ is the unit vector normal to the surface.
Equation~(\ref{eq:Hrashba}) breaks $\mathcal{I}$ but preserves $\mathcal{T}$ symmetry.
This simplified Hamiltonian does not explicitly account for orbital degrees of freedom.
More generally, in multiorbital systems, broken inversion symmetry can also give rise to an orbital Rashba interaction and a momentum-dependent orbital angular momentum (OAM) texture~\cite{Go2017SciRep,ParkOAM}.

The current-induced surface magnetization density ${\bm \mu}$ is in-plane and perpendicular to the current density, $\mathbf{J}$:
 \begin{equation}
{\bm \mu} (\mathbf{J}) = g_{\it{eff}} \mu_B  
\delta S= (g_{\it{eff}}\mu_B) eN_F \alpha_R\tau_e \frac{\hat{\mathbf{z}} \times \mathbf{J}}{\hbar\sigma_D},
\label{eq:mrashba_diffusive}
\end{equation}
where $\hat{\mathbf{z}}$ is the unit vector normal to the surface$, \tau_e$ is the elastic scattering time, $N_F$ the density of states at the Fermi energy and $\alpha_R$, $g_{\it{eff}}$, $\mu_B$, $\sigma_D$ are the effective $g$-factor, Bohr magneton, 2D conductivity of the device, respectively. This equation can be simplified to:

 \begin{equation}
{\bm \mu} (\mathbf{J}) = g_{\it{eff}} \mu_B  
\frac{\hat{\mathbf{z}} \times \mathbf{J}}{ev_F} \frac{\alpha_R k_F}{\epsilon_F},
\label{eq:mrashba}
\end{equation}

where $\epsilon_F$ is the Fermi energy. This current induced magnetisation is what is called the Erdelsein effect \cite{Edelstein} in a non centrosymmetric device with spin-orbit interactions. Eq.~\eqref{eq:mrashba} shows that the effective field $\mathbf{B}_{\it{eff}}$ introduced above is parallel to ${\bm \mu}$, and can be considered an effective exchange Zeeman field acting on spin~\cite{Guillet,Bibes,Gorini}. Its modulus is proportional to the total current and reads:

 \begin{equation}
g_{\it{eff}} \mu_B B_{\it{eff}} = \frac{\alpha_R k_F}{\epsilon_F}\frac{h}{e}I,
\label{Brashba}
\end{equation}
 
ii) Current-induced spin polarization in a single helical state

If, rather than the surface of a material with Rashba SOC, one considers a ribbon made from a 2D topological insulator with 1D helical edge states~with a fixed spin accumulation axis \cite{Kanemele, Tchakhov2015}, one obtains, for a single current-carrying edge state (see Fig.~\ref{Fig1}) 
\begin{equation}
\frac{S}{L} = \pm \frac{I}{e v_F},
\label{eq:mhelic}
\end{equation}
where $S/L$ is the current-induced spin polarization per unit length whose sign depends on the helicity of the state.

In the present discussion, a helical state is a Kramers pair of counterpropagating modes with opposite spins at the edge of the sample. ``Helicity'' refers specifically to the sign of the spin expectation value, which depends on the propagation direction. 
More precisely, we assume that the spin expectation values remain approximately aligned along a single direction $\hat s$, and that the two counterpropagating branches satisfy
\begin{equation}
\langle +k|\bm{\sigma}|+k\rangle \approx +\hat s,
\qquad
\langle -k|\bm{\sigma}|-k\rangle \approx -\hat s . \label{eq:helicitydef}
\end{equation}
Equation~\eqref{eq:mhelic} is written within this effective 1D description. 
Note that this Edelstein effect cancels in a ribbon containing two states with opposite helicities (which we will call paired states), 
equally coupled to the contacts. The condition for this cancellation is not inversion symmetry of the crystal structure of the device, but rather whether contributions from different helical states are paired and weighted equally.
In a realistic device with a finite number of helical states, the Edelstein response depends on how the states are connected to the reservoirs, not on the spatial distribution of the paired edges of opposite helicities. Even in a ribbon with few irregularly distributed helical states, one still has reciprocity if both helical states of a pair are equally contacted. Thus $\mathcal{I}$-breaking is associated with nonreciprocity insofar as it causes the transmissions of opposite-helicity edge pairs to become imbalanced. $\mathcal{I}$-breaking permits, but does not guarantee this condition (see Appendix~\ref{Modelofinterference} for details). 

In the limit of a single helical channel it is possible to define an effective field~\cite{Gorini} by writing: 
\begin{equation}
g_{\it{eff}}\mu_B B_{\it{eff}}= \frac{h}{e} I.
\label{Elderstein_helic}
\end{equation}
However one has to keep in mind that applying a Zeeman field to a 1D helical channel give rise to opposite spin polarization for right and left moving charge carriers, therfore no net magnetisation is expected in the absence of current in contrast with spin-split Rashba bands considered above. 
Equations~\eqref{eq:mhelic} and \eqref {Elderstein_helic} correspond to Eqs.~\eqref{eq:mrashba} and \eqref{Brashba}, respectively, when the Rashba spin-orbit energy \(E_{\rm SOC}=\alpha_R k_F\) is equal to the Fermi energy. In this effective 1D limit, \(E_{\rm SOC}\) does not appear explicitly in Eq.~\eqref{Elderstein_helic}. However, the derivation assumes that transport near \(E_F\) is dominated by a single helical pair of counterpropagating modes, that the dispersion is linearized near \(E_F\), and that the current-induced energy shift and Zeeman energy remain small compared with the spin-orbit energy scale:
\begin{equation}
(h/e)I,\ g_{\rm eff}\mu_B B \ll E_{\rm SOC}. 
\end{equation}

The quantity controlled by SOC is therefore not the
prefactor appearing in Eq.~\eqref{Elderstein_helic}, but rather the validity of
the effective helical description entering Eq.~\eqref{eq:mhelic}.
Equation~\eqref{Elderstein_helic} is a low-energy result that assumes the
counterpropagating modes remain characterized by opposite
spin expectation values, as in Eq.~\eqref{eq:helicitydef}, over the relevant
energy window. Although $E_{\rm SOC}$ does not appear
explicitly in the final expression, the result relies on SOC
being sufficiently strong to maintain this helical structure.
When this condition is not satisfied, Eq.~\eqref{eq:helicitydef} no longer
provides an accurate description of the low-energy states,
and Eq.~\eqref{Elderstein_helic} is not expected to apply.
In this limit, the magnetization density induced by the current through a single helical state is generally much larger than in a 2D Rashba conductor.

\subsubsection{Nonreciprocal transport in the superconducting proximitized state: Josephson diode effect}

We now turn to nonreciprocal, field-dependent effects in the proximity-induced superconducting regime, in which the contacts to the nanowire are superconducting, forming a superconducting-normal-superconducting (SNS) Josephson junction. Nonreciprocity in Josephson junctions has been observed for decades (see, for example, \cite{Paterno,Balestro,Fu} and references therein), and takes the form of a critical current $I_c$ that is not an even function of magnetic field and depends on the sign of the current through the sample. The functions $I_c^+(B)$ and $I_c^-(B)$, measured, respectively, with positive and negative current, are different:
\begin{equation}
I_c^+(B) \neq I_c^-(B).
\end{equation}
 
Nevertheless, the critical currents satisfy
\begin{equation}
I_c^+(B)=I_c^-(-B),
\end{equation}
which follows from the transformation of the junction under time reversal. The SOC Hamiltonian is invariant under $\mathcal{T}$, whereas the magnetic field changes sign,
\begin{equation}
B\rightarrow -B,
\end{equation}
while the positive- and negative-current branches are exchanged,
\begin{equation}
I_c^+ \leftrightarrow I_c^- .
\end{equation}

Thus the full finite-field junction Hamiltonian is not $\mathcal{T}$-symmetric at fixed $B$, but the time-reversed problem at field $B$ maps onto the original problem at field $-B$.

In many cases this field-dependent diode effect is a consequence of the non-homogeneous spatial distribution of currents or magnetic field in the device. This occurs, for example, in spatially asymmetric devices, or as the result of self-fields induced by large supercurrents or vortices~\cite{Paterno,Hou2023PRL}.
More recently, Rashba SOC was recognized as an important ingredient to understand the field dependence of the critical current of 2D SNS junctions \cite{Budzin2008PRL}. 
As described by Edelstein~\cite{EdelsteinS}, Rashba SOC allows a supercurrent to induce a finite spin polarization in a system without inversion symmetry. In Refs.~\cite{Maschulkov2008,bobcvova}, this effect was derived microscopically for a diffusive 2D SNS junction described by a Rashba Hamiltonian as in Eq.~\eqref{eq:Hrashba}, using semiclassical Gor'kov-Usadel theory in the diffusive limit, with elastic scattering included through the transport time \(\tau_e\) and orbital magnetic effects neglected. In this model the induced magnetic moment density \(\mu\) is proportional to the supercurrent density \(J\):
\begin{equation}
\mu= (g_{\it{eff}}\mu_B) eN_F \alpha_R \frac{\tau_e J}{\hbar\sigma_D}.
\label{eq:mrashbaS}
\end{equation}

As noted in~\cite{Maschulkov2008,Maschulkov2011}, the amplitude of the magnetization induced by a supercurrent in a Rashba system connected to superconducting electrodes is the same as in Eq.~\eqref{eq:mrashba} for the normal-state Edelstein effect. Microscopically, this magnetization is associated with a triplet component of the proximity-induced pair correlations~\cite{Maschulkov2010,Alicea}.
The reciprocal effect, a current induced by a spin polarization (the inverse Edelstein effect in a Josephson junction) via a phase shift (\(\varphi_0\)-shift~\cite{Buzdin}) in the current-phase relation. This phase shift was derived within a ballistic quasi-1D Bogoliubov-de Gennes (BdG) model of a short semiconductor nanowire Josephson junction with Rashba SOC and Zeeman splitting~\cite{Nazarov,Murani_simus}. The derivation assumes that transport is carried by spin-split Andreev bound states and neglects orbital magnetic effects. For current parallel to the wire axis (the $\hat{\mathbf{x}}$-axis), the Rashba term \(\alpha p_x\sigma_y\) produces opposite spin expectation values for right- and left-moving branches. A Zeeman field component parallel to this spin polarization shifts the Andreev spectrum differently for the two spin branches. When the spin-dependent Fermi velocities \(v_F^\pm\) differ, which requires at least two conducting modes, the result is a phase shift
\begin{equation}
\varphi_Z = \frac{g_{\it{eff}}B_Z\mu_B L}{\hbar}
\left(
\frac{1}{v_F^+}
-
\frac{1}{v_F^-}
\right),
\label{phirashba}
\end{equation}
where \(v_F^\pm\) are the Fermi velocities of the two spin-split Andreev branches whose difference is proportional to $\alpha_{R}$, $L$ is the junction length, and $B_Z$ is the component of the Zeeman field parallel to the spin expectation values of the right- and left-moving Rashba branches.

\begin{figure}
    \centering
    \includegraphics [width=0.4 \textwidth]{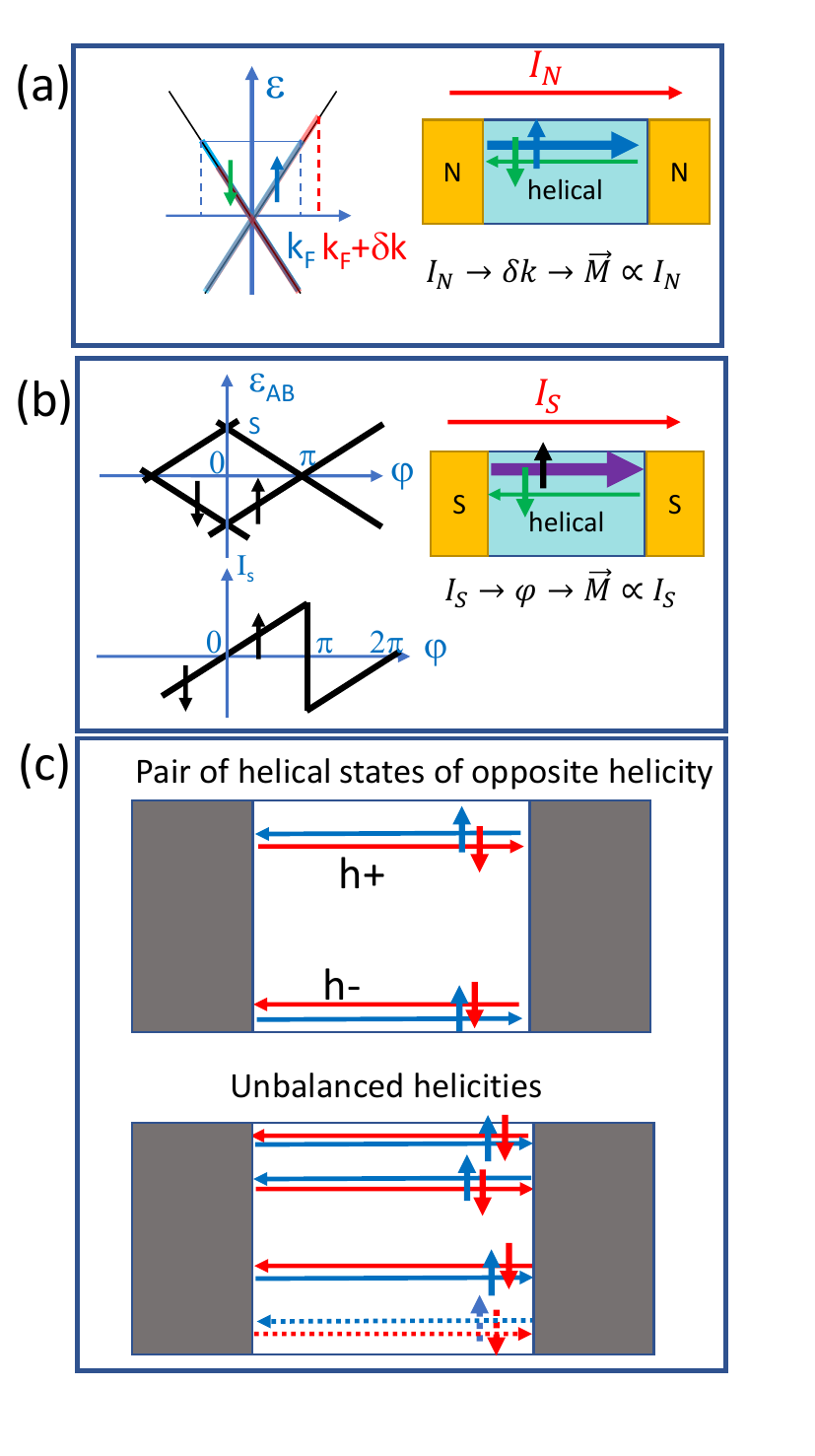}
    \caption{{\bf Sketch of magnetization induced in a single helical state by a normal current (a) or a supercurrent (b), and (c), possible distribution of helical states and their helicities.} We model the helical state as a state in which the spin expectation value has a fixed direction, and the helicity labels the sign of the spin projection along this direction, associated to the propagation direction. In the normal state, a charge current $I_N$ increases the population of right-movers and decreases the population of left-movers, generating a momentum change $\delta k$. Since in helical states the spin direction is linked to the sign of the momentum, this variation in momentum produces a spin magnetization $\mathbf{M=\mu_B S}$ that is proportional to the current, see Eq. (\ref{eq:mhelic}). 
    In the case of a supercurrent carried by helical Andreev bound states, a supercurrent $I_S$ generated by a phase difference $\varphi$ corresponds to a spin-polarized Andreev quasiparticle, and a magnetization proportional to the supercurrent in the case of a sawtooth supercurrent CPR, see Eq. (\ref{eq:mrashbaS}) and discussion in text. In (c), we illustrate the two possible helicities, h+ and h-, defined by the relation between the propagation direction and the sign of the spin expectation value of helical states, as well as an unbalanced configuration, in which the helical states of opposite helicities are not paired. The unbalanced scenario allows an Edelstein effect to occur. One helical state of a given helicity comprises a Kramers pair of two counterpropagating states.}
    \label{Fig1}
\end{figure} 

Similarly, a topological junction in which the supercurrent is carried by a single helical edge channel~\cite{Dolcini} displays a current-induced spin polarization identical to that of the normal state, given in Eq.~\eqref{eq:mhelic}
for a single edge (see Fig.~\ref{Fig1}). This result was derived in Ref.~\cite{Dolcini} within a linearized quasi-1D BdG description of a proximitized helical edge state in the presence of a Zeeman field $B_Z$, under the assumption that transport near $E_F$ is dominated by a single Kramers pair of counterpropagating modes with approximately linear dispersion, and that superconductivity is introduced through proximity-induced $s$-wave pairing between the two branches. Within this approximation the Josephson response satisfies
\begin{equation}
\left.\partial_{B_Z} I_J(\phi=0,B_Z)\right|_{B_Z=0}=e/\pi .
\end{equation}
As explicitly noted in Ref.~\cite{Dolcini} (footnote 40), the derivation further assumes that the spin expectation values remain approximately aligned along a single axis over the relevant energy range, neglecting momentum-dependent rotation of the spin texture on energy scales comparable to the induced superconducting gap. Equation~\eqref{eq:mhelic} is therefore a low-energy effective result for this linearized helical-edge model rather than a generic property of arbitrary spin-orbit-coupled edge states.
The phase shift induced by a Zeeman field for a single edge is given by $\pm \varphi_Z $, where 
\begin{equation}
\varphi_Z = \frac{1}{\hbar} g_{\it{eff}}B_Z\sigma\mu_{B} L/v_{F} = g_{\it{eff}}B_Z\sigma\mu_{B} / E_{Th},
\label{phihelic}
\end{equation}
with $ E_{Th}$ = $\hbar v_F/L$ the Thouless energy for a ballistic wire. Note that Eqs.~\eqref{eq:mrashba} and \eqref{phirashba} do not contain the SOC strength explicitly, in contrast with the case of Rashba SOC. 

Experimentally, this phase shift induced by a spin polarisation which gives rise to a current, the inverse Edelstein effect, has been observed in ballistic junctions \cite{Perge,Murani2017} and in diffusive junctions~\cite{Assouline}. 
This $\varphi_0 $ Josephson effect also gives rise to a bilinear term in the Josephson kinetic inductance $L_K =\it{lim}_{\varphi\rightarrow 0}(\partial I_J/\partial \varphi) ^{-1}$ which was recently measured in InAs-based Josephson junctions~\cite{Strunk}. 
In semiconducting quantum wires~\cite{Harmonics}, a clear connection was made between the different Zeeman phase shifts of the two first harmonics of the CPR and the Josephson diode effect. Concerning topological junctions made with 2D TI or 3D higher-order topological insulators in which the supercurrent is carried by 1D helical edge states, the correspondence between the $\varphi_0$ Josephson effect and the superconducting diode effect was established only for short ballistic junctions (whose length is shorter than the superconducting coherence length) and related to the induced spatial modulation of the superconducting gap by SOC ~\cite{Dolcini,Fu}. In fact, this correspondence does not hold in long junctions with a single helical state as the weak link. Indeed, there the effect of $B_z$ is only a global shift of the sawtooth CPR \cite{Dolcini,Murani_simus}, the critical current is unchanged and there is no diode effect.

By contrast, interference between helical channels
of opposite helicity with unequal contributions and
nonsinusoidal CPRs can give rise to a superconducting
diode effect in a magnetic field, as discussed in
Appendix~\ref{Modelofinterference} and
Refs.~\cite{Bernard2023,Souto2022PRL,Fominov2022}.

\begin{figure*}[t] 
 \includegraphics[width=0.85\textwidth]{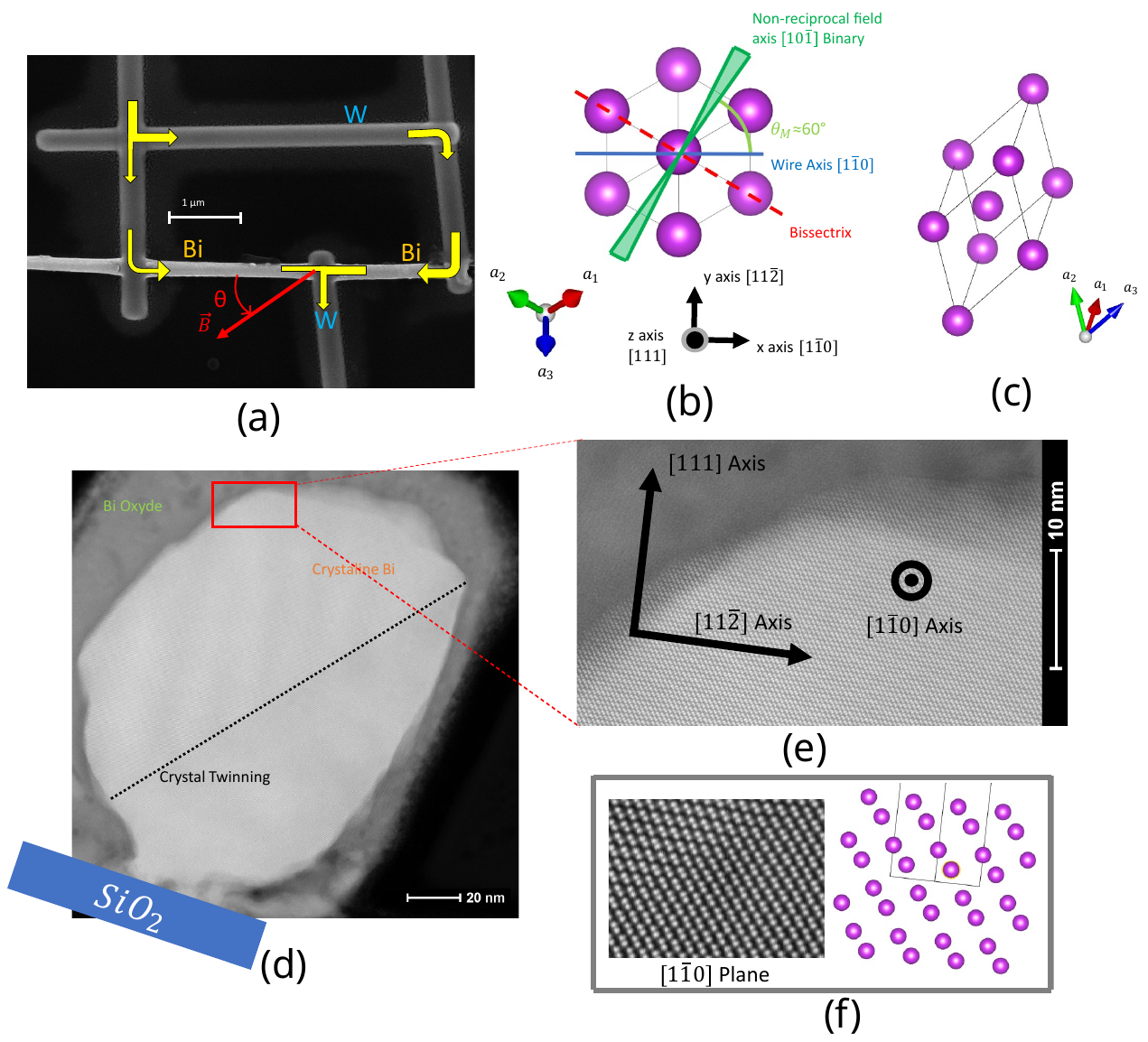}    
\caption{\label{DeviceS1} {\bf Device geometry and crystallographic orientation:} {\bf (a)} Scanning electron microscope image of Bi nanowire $S_1$ connected between two superconducting W electrodes in a SQUID geometry {\bf (b) }Crystallographic axes of the sample and crystallographic orientation of the wire. The substrate plane $(x,y)$ is perpendicular to the $[111]$ axis in rhombohedral coordinates.
The axis of the nanowire is along the $[1\bar{1}0] $ axis whose coordinates are expressed in the rhombohedral basis of the bismuth crystal, $(\mathbf{a}_1$,$\mathbf{a}_2$ and $\mathbf{a}_3)$. The non-reciprocal field axis, deduced from the angular dependence of magnetochiral effects (see Fig. \ref{Comp} below) is also represented, and makes an angle $\theta_M = 65\pm5^\circ $ with the wire axis which corresponds approximately to the binary axis. Side view of the rhombohedral Bismuth lattice {\bf (d)}, {\bf (e)}, {\bf (f)} Transmission Electron Microscopy (TEM) images of a transverse slice of this wire $S_1$ at different levels of magnification. These pictures show the global crystallographic orientation of the wire as well as the presence of crystalline facets and steps. \textbf{(d)} displays a global slice of the wire on which we can already see facets and hinges. On the middle of the wire a crystal twinning is distinguishable which separates the wire into two very close crystal orientations. \textbf{(e)} At an higher magnification the atomic facet is clearly visible. The different shades of gray correspond to different planes in the $x$ direction. \textbf{(e)} Highest magnification obtained by TEM. This allows to determine the crystallographic orientation as detailed in Appendix~\ref{appendixTEM}. 
}
\label{figure_geometry}
\end{figure*}

\section{Nonreciprocal transport in Bismuth nanowires and role of helical states}
\label{magnetotransporthelical}

Transport in crystalline Bi nanowires has produced many instances of complex behavior due to the coexistence of bulk and surface states, which have different mobilities and carrier densities~\cite{bismuth_gene}. 
More recently, in our group, supercurrents were measured in Bi nanowires connected to S electrodes up to 2 $\mu$m apart, well within the long junction limit. 
The critical current is quasi-periodically modulated by a perpendicular magnetic field, with a periodicity corresponding to one flux quantum through the wire area~\cite{Li2014,Murani2017,Bernard2023}. 
Moreover, the supercurrent persists up to very high fields, in the few Tesla range. Both experimental findings indicate that the supercurrent is not uniformly distributed over the wire section but rather runs through narrow ballistic channels. Those channels could be located at hinges between facets of the nanowire, along atomic step edges, or could propagate via a percolating path in a network of 1D domain walls. 
The contributions of diffusive bulk and surface channels, which dominate in the normal state, are much reduced in the proximity-induced superconducting state relative to the contribution of ballistic states. 
In addition, the sawtooth-shaped supercurrent-versus-phase relation, and the slow relaxation of Andreev pairs we recently demonstrated, point toward topologically protected 1D transport~\cite{Murani2017,Bernard2023}. These results are in agreement with work~\cite{schindler2018higherordera} showing that bismuth, despite its semi-metallic character, is a higher-order topological insulator. 

In addition to transport experiments, scanning tunnel microscopy (STM) of faceted Bi nanocrystals~\cite{herveHingeSTM} also revealed a higher density of states along particular edges, suggestive of 1D conduction states, as also observed along shallow pits or mesas on the top surface of Bi crystals~\cite{AliEarlyBismuth}. More recently, the authors in \cite{Zhao2025} also observed edge states in Bi nanocrystals, with some of them exhibiting spin-splitting. 

In the present work, we analyze nonreciprocal transport in Bi nanowires as a probe of the helical character of the 1D ballistic states. 
Whereas nonreciprocal transport was observed across all Bi devices we investigated~\cite{ Murani2017, Bernard2023, Bernard_thesis}, 
we focus primarily on data from device $S_1$, in which we succeeded in probing nonreciprocal transport with the electrodes in both the superconducting and normal states. This is in fact rather challenging since inducing a superconducting proximity effect requires short wires whereas an accurate measurement of the BMR requires long wires.
Comparing measurements in varying magnetic field orientation allows us to attribute both nonreciprocal responses to a common origin, namely the strong spin-orbit-induced spin-momentum locking of the topological 1D states of bismuth. In Appendix~\ref{extradata}, we present data on other samples, measured either exclusively in the superconducting state for different field orientations (samples $S_2$ and $S_3$), or exclusively in the normal state in a single field orientation, sample $S_4$.

\subsection{Device Geometry }\label{devicgeometry}

\begin{figure}[t]
 \includegraphics [width=0.5 \textwidth]{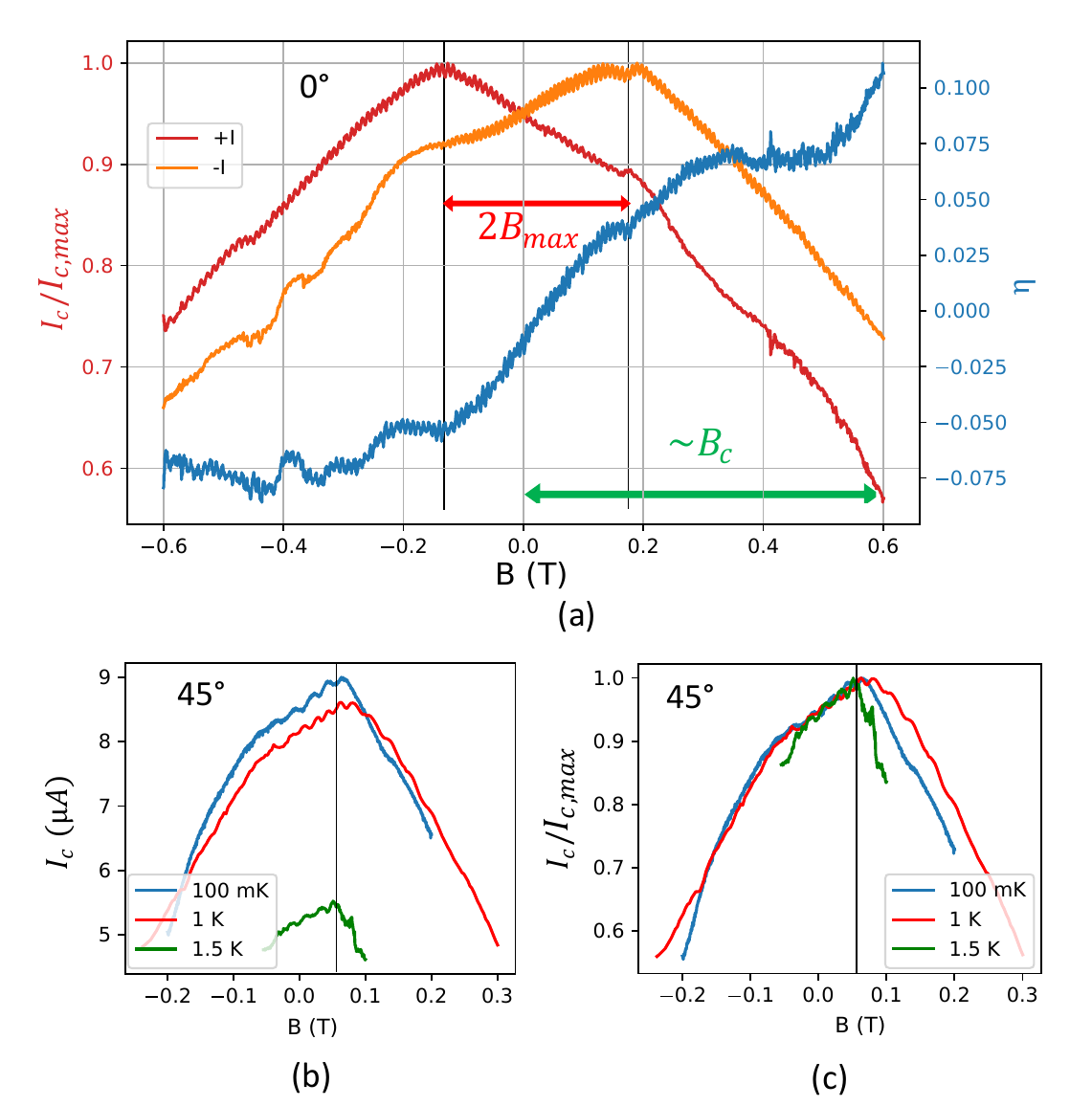}                  
    \caption{\label{Icdiode} {\bf Nonreciprocity of the critical current $I_c(B)$:} {\bf (a)} Field dependence of $I_c^+$ and $I_c^-$, the critical current measured for positive and negative current bias. The orientation of the magnetic field is along the wire axis ($\theta =0^\circ$). Low-field oscillations are due to the SQUID geometry. 
    $I_{c,\pm}$ decreases with field on a scale given by $\pm B_c$, defined as the field at which the critical current is half of its maximum value i.e. $0.7$ T at $\theta = 0^\circ$. A striking feature is the shift away from $B=0$ of the maximum critical current, at $\pm B_{\it{max}}$. The blue curve (right scale) is the dimensionless diode efficiency parameter $\eta(\bf{B})$ (Eq.~\eqref{eq:eta}), an odd function of $B$ quantifying the nonreciprocity of the critical current.
   {\bf (b)} Comparison of the field dependence of the critical current measured at three different temperatures, for the field in the sample plane and at an angle $\theta =45^\circ$ with respect to the wire axis. {\bf (c)} Same data than in {\bf (b)} rescaled with maximum value of $I_c$. We find that the maximum critical current occurs at a field $B_{max}$ that does not decrease with temperature, whereas the critical current decreases by a factor of 2 between $100$ mK and $1.5$ K. This rules out an interpretation in terms of simple inductive effects, which would cause a shift of $B_{max}$ proportional to $I_c$ (see text).}
\end{figure}

Sample $S_1$ is connected in an asymmetric SQUID geometry to superconducting 
tungsten electrodes (see Fig.~\ref{DeviceS1}). Josephson junctions are fabricated from two sections of the same bismuth wire whose respective lengths are 1 and 2 $\mu$m. The transverse section of the faceted crystalline nanowire is irregular, and its area is about 200 $\times$ 200 $\text{nm}^2$. The crystallographic orientation of the wire was determined by STEM on a thin crystalline slice cut perpendicular to the wire, see Fig.~\ref{DeviceS1}(d-f) and Appendix~\ref{extradata}. 

The $z$-, or crystalline $[111]$ axis of bismuth, is identified to be perpendicular to the substrate plane, and the nanowire growth direction is along the $[1\bar{1}0]$ axis. 
Here and throughout we use coefficients $[hkl]$ in square bracket notation as a shorthand for a surface normal direction expressed in the basis of the primitive rhombohedral lattice vectors $\mathbf{a}_{1,2,3}$, i.e. $h\,\mathbf{a}_1 + k\,\mathbf{a}_2 + l\,\mathbf{a}_3$, and coefficients $(hkl)$ in round bracket notation to denote standard Miller indices. Note that in bismuth for the $h=k=l=1$ case, both $(111)$ and $[111]$ describe the same surface.

Throughout this work we refer to the \emph{device plane} as the plane containing the direction of the current and having normal direction collinear with the substrate normal.
This definition allows us to distinguish the three possible orientations of the current-induced spin accumulation probed by the
BMR measurements: parallel to the current, perpendicular to the
current within the device plane, and normal to the substrate. 
In device $S_1$, the current flows along $\hat{\bf x}$ and the substrate
normal is $\hat{\bf z}$, so these directions are respectively
$\hat{\bf x}$ ($[1\bar{1}0]$), $\hat{\bf y}$ ($[11\bar{2}]$), and $\hat{\bf z}$ ($[111]$). 
This decomposition
allows us to determine whether a response is longitudinal,
transverse and in-plane, or out-of-plane, corresponding to the field
orientations studied experimentally. 

The nanowires were contacted using Focused Ga$^+$ Ion Beam-assisted deposition of a superconducting tungsten compound, after a step of Ga etching to remove the oxide layer covering the bismuth surface. 
The tungsten compound, doped with carbon and gallium, is a disordered superconductor, with a transition temperature of 5.5 K and a critical field higher than 8 T.
In the next section we present our observations of nonreciprocal critical current in the proximitized SC state.

\begin{figure}[t]
 \includegraphics [width=0.35 \textwidth]{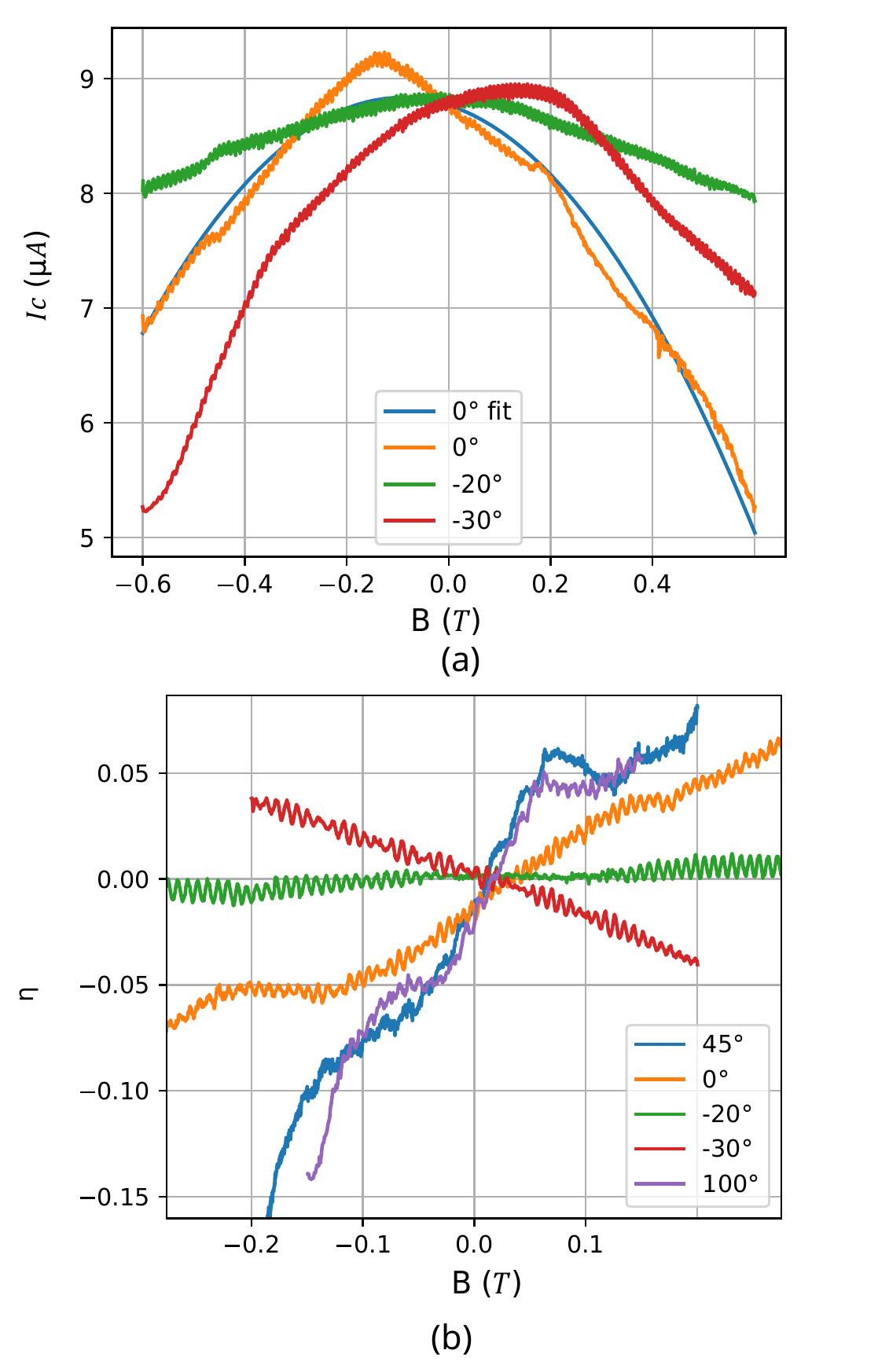}            
    \caption{\label{etaB} {\bf Nonreciprocity of the critical current in device $S_1$:} {\bf (a)} Field dependence of the critical current for different in-plane field orientations. {\bf (b)} Field dependence of the superconducting diode efficiency $\eta=(I_c^+ -I_c^-)/(I_c^+ +I_c^-)$ at different angles $\theta$ obtained by rotating the sample in the $xy$ plane.
  }
\end{figure}

\subsection{Nonreciprocity in the proximity-induced superconducting state.}\label{scstate}

\begin{figure}[t]
\includegraphics[width=0.35\textwidth]{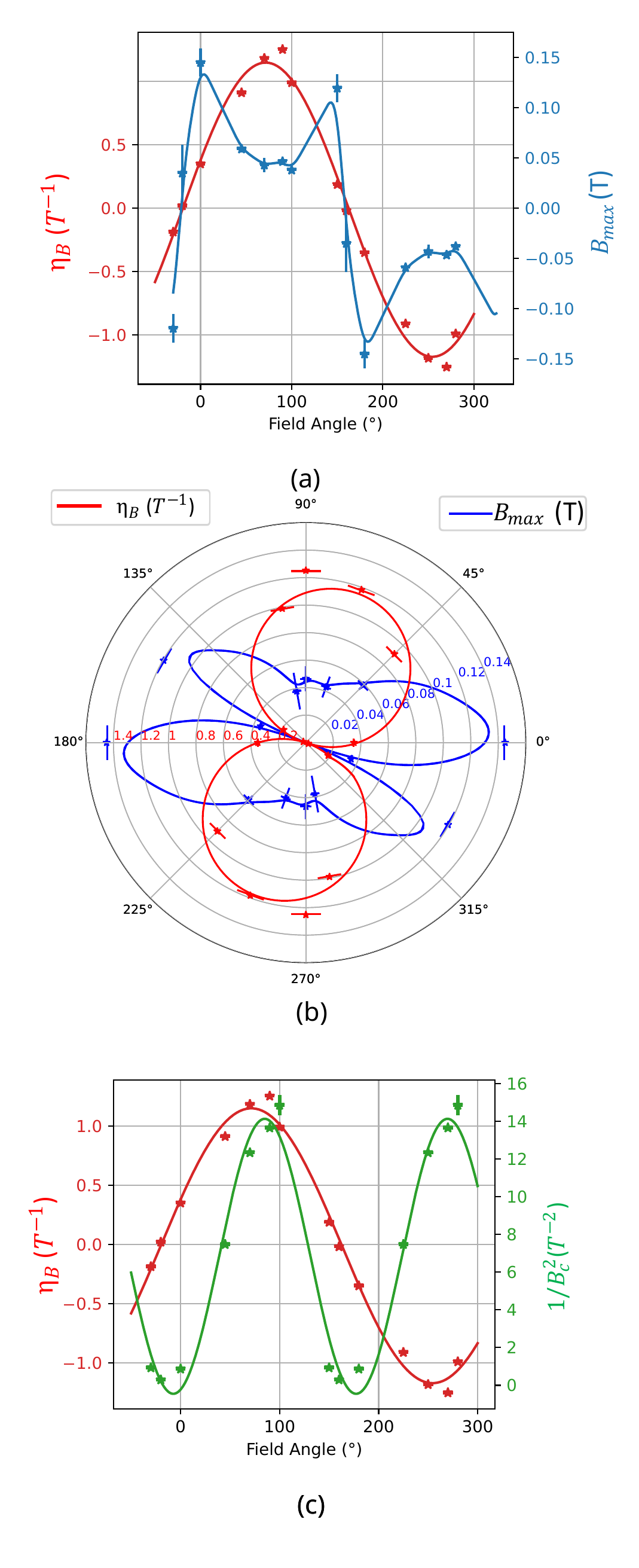} 
\caption{\label{eta_ang} {\bf Analysis of critical current nonreciprocity:} {\bf (a), (b)} Comparison between the angular dependence of $\eta_B=\frac{\partial\eta}{\partial B}$ with the effective field $B_{\it{max}}$. In both figures the continuous lines are guides to the eyes. {\bf (c)} Angle dependence of $A_c$, the square inverse of the field-scale decrease of the critical current, $B_c$, compared to $\eta_B$. The angular dependence is measured by rotating the sample between fixed horizontal split coils. Note that, by construction, the data are antisymmetric (or symmetric for $A_c$) with respect to the transformation $\theta \rightarrow \theta +180 ^\circ$. This is why the same experimental points appear in the graph for two values of $\theta$ shifted by $180^\circ$.} 
\end{figure}

The critical current, defined in our experiments as the bias current above which the differential resistance switches from zero to the normal state resistance, is measured as a function of magnetic field, for different field orientations. 
The field dependence of the critical current is shown for different in-plane magnetic field orientations and temperatures in Fig.~\ref{Icdiode} and \ref{etaB}. As expected in an asymmetric SQUID, most of the supercurrent (in the few-$\mu$A range) is carried by the shortest section of the nanowire and determines the SQUID's critical current. The additional 100-200 nA oscillations visible in the figures are SQUID oscillations produced by the small residual field perpendicular to the SQUID plane. The period corresponds to a flux quantum through the SQUID loop. 
In the limit of sufficiently asymmetric junction CPRs
and negligible inductive screening, these oscillations
reflect the CPR of the junction with the smaller
critical current~\cite{Delaroca}, i.e., the longer
Bi segment. However, accurate extraction of the
intrinsic CPR requires sufficient asymmetry in the
phase derivatives of the CPRs, rather than merely
in their critical currents~\cite{Babich2023}.
Additional inductances, including those associated
with the superconducting contacts, can further
distort the measured oscillations~\cite{Endres2023}.
The observed triangular oscillations are consistent
with the nonsinusoidal CPR of a long ballistic
junction~\cite{Murani2017,schindler2018higherordera,Bernard2023},
but their shape alone does not establish ballistic
or topologically protected transport.
In the following, we focus on the variations of the critical current on larger field scales. These variations are determined by the critical current of the shortest bismuth junction. Figs \ref{Icdiode} and \ref{etaB} display several remarkable features:

i) The critical current is not an even function of the magnetic field, and depends on the sign of the bias current, as mentioned in section II.2.2. This leads to a field-dependent diode effect, characterized by the "diode efficiency" $\eta(\bf{B})$ defined in Eq.~\eqref{eq:eta}. We find that $\eta(\bf{B})$ varies linearly with $B$ at low field (Fig.~\ref{etaB}(b)), leading to defining the slope as $\eta_B= \eta (B,\theta )/B$.

ii) The critical current decreases on a large field scale, labeled $B_c$, in the Tesla range. 

iii) The critical current is not maximal at zero field: We call $B_{max}$ the field corresponding to the maximal critical current.

iv) Finally, all these parameters depend on the relative angle $\theta$ between the field (applied in the sample plane) and the wire axis, defined in Fig. \ref{figure_geometry}, see Fig.~\ref{eta_ang}(a,b). 
 
Interestingly, both $\eta_B(\theta) $ and $B_{\it{max}}(\theta)$ change sign at $\theta_m \simeq -25^\circ$. However, while $\eta_B(\theta) $ is purely sinusoidal, with a maximum occurring at $\theta_M= 65 \pm 5^\circ$, $B_{\it{max}}(\theta)$ is strongly anharmonic. 
This can be understood by considering that at low field, $I_c$ scales with B as $I_c(B)=-I_c(0)A_c(B-B_{\it{max}})^2$, where $A_c=1/(B_c)^2$
varies as $\cos(\theta-\theta_M)^2 $, as shown in Fig.~\ref{eta_ang}(c). 
Finally we also observe a nonreciprocal critical current for out-of-plane-magnetic field along the $[111]$ z axis, see Appendix~\ref{extradata}. The amplitude of $\eta_B$ along the z axis is found to be two times smaller than its maximum value, observed for in-plane field.
These experimental curves point towards a well-defined direction in the device plane for the non reciprocal effect. 

Before interpreting these results as due to current-induced spin accumulation effects, we first discuss why other phenomena which would lead to similar manifestations can be neglected.

We first estimate self-field and inductive contributions to the asymmetric field-dependence of the critical current. Neglecting screening in the Bi wire, the typical field generated at the Bi wire surface by the current is given by the Biot-Savart law: $B_{\it{max}}/I=\mu_0/ \pi D \simeq 3~ \text{T}/\text{A} $, where $D\simeq200~\text{nm}$ is the wire diameter. This is orders of magnitude smaller than the values of about $10^4 ~ \text{T}/\text{A}$ that we measure. 
A much larger effect could be due to the kinetic inductance $L_K$ of the superconducting electrodes contacting the bismuth nanowires (via $B_{\it{max}} \propto L_KI$). A typical estimate $L_K \simeq 15~\text{pH}/\mu \text{m}$~\cite{Murani2017} yields inductances of 30 and 75 pH for the electrodes connecting the nanowire. We cannot exclude even higher uncontrolled inductance values in the contact regions, where the deposition of tungsten can lead to nanometer-size superconducting grains in series, on top of the nanowire near the contact region. 
However, whereas these large inductances could distort the CPR of the SQUID by contributing a phase shift proportional to the current, they can explain neither the sign changes of $\eta$ and $B_{\it{max}}$ with in-plane field orientation (also observed in the N state, see below), nor the absence of $T$-dependence observed in the field-dependence of the critical current (Fig.~\ref{Icdiode}(b) and (c)). 
Indeed, whereas the inductive contribution should lead to a decrease with T of $B_{\it{max}}$ and $\eta$ that is proportional to $I_c(T)$, we find that these parameters are nearly independent of $T$ between 0.1 and 1.5 K (at $\theta = 45 ^\circ$), whereas the critical current is more than halfed over that temperature range (see Fig.~\ref{eta_ang}(b,c)). 
In addition, the critical current decay scale $B_c$ is about one Tesla, much less than the roughly 10 T critical field of the contacts ~\cite{Kasumov}, suggesting that the field dependence of the critical current is not determined by the physics of the superconducting contacts. 
Finally, we can also exclude destructive interference generated by the magnetic flux through the wire, since the flux (and thus the effect) would be smallest when the field points along the nanowire axis, which is not what is observed. 

The angular and temperature dependencies of the
nonreciprocal critical current disfavor an
interpretation based on a simple inductive phase
shift proportional to the current, assuming a
temperature-independent inductance. In the following section and
in Appendix~\ref{Modelofinterference}, we therefore
assume that the supercurrent is predominantly
carried by ballistic 1D helical channels in the
long-junction limit, with nonsinusoidal intrinsic CPRs.
Within this model, we investigate the
nonreciprocity resulting from Zeeman-induced phase shifts and current-induced spin polarization,
neglecting electromagnetic inductive screening.

\subsection{Interference patterns of many 1D supercurrent-carrying helical states in parallel. }\label{sec:interferencepattern}
 
We develop a simple model to reproduce the unusual magnetic field dependence of the critical current, by considering the interference of many 1D helical channels in parallel. 
Each channel $n$ is characterized by a critical current $i_n$, a sawtooth supercurrent-versus-phase relation, and its helicity $h_n$. 
The Josephson current $I_J(\varphi)$ through the nanowire is the sum of the supercurrents through each channel:
\begin{equation}
I_J(\varphi) =\sum_{n} i_{n} \left( Saw( \varphi + h_n\varphi_{n}(B_Z))\right).
\label{IJtheo}
\end{equation}
Here $Saw(x)$ $= Mod [x + 1, 2] - 1$, with $x= \varphi/\pi$, and the helicity $h_n=\pm 1$. The phase difference between the superconducing electrodes is $\varphi$, and $\varphi_n$ is the phase accumulated along channel $n$ due to the applied field (we only consider Zeeman effects and not orbital dephasing). Therefore, following cite{Dolcini}:
 
\begin{equation}
\varphi_n (B)= \cos(\Psi) g_{\it{eff}} \mu_B B_Z/ E_{Th,n}, \label{phiZ}
\end{equation}
with $\Psi$ the angle between the applied Zeeman field and the spin-polarization axis of the helical channel. In the minimal model we assume that this angle is identical for all channels, i.e., we replace the possibly channel-dependent spin-polarization axes $\hat{\mathbf{s}}_n$ by a single effective ensemble axis $\hat{\mathbf{s}}_{\rm eff}$. (This is a strong simplifying assumption, since different hinge or edge channels may possess different microscopic spin textures and therefore different local spin-polarization axes, even if they propagate along crystallographically equivalent directions. This assumption nonetheless seems justified by our observation of the sinusoidal dependence of the non reciprocity.
A microscopic distribution of spin-polarization axes would generally broaden and reduce the contrast of the angular response. Such effects are neglected in the present minimal model, whose parameters should therefore be regarded as effective phenomenological quantities).
In a realistic system, the contact between S and the helical channels may vary from channel to channel. The sawtooth CPR is preserved even if the transmission is not perfect (\cite{Adroguer,Murani_simus}), but the velocity, and hence $i_n$ and the Thouless energy $E_{Th,n}=hv_{F,n}/L$ decrease. Hence $\varphi_n(B)$ varies from channel to channel. Channel-to-channel variations of $E_{{\rm Th},n}$ and $i_n$ are retained, in contrast with the variation of the spin polarization axis, because they are required to reproduce the broad field scale and nonuniform interference envelope of the critical current.

\begin{figure*}[t]
\includegraphics [width=0.8 \textwidth]{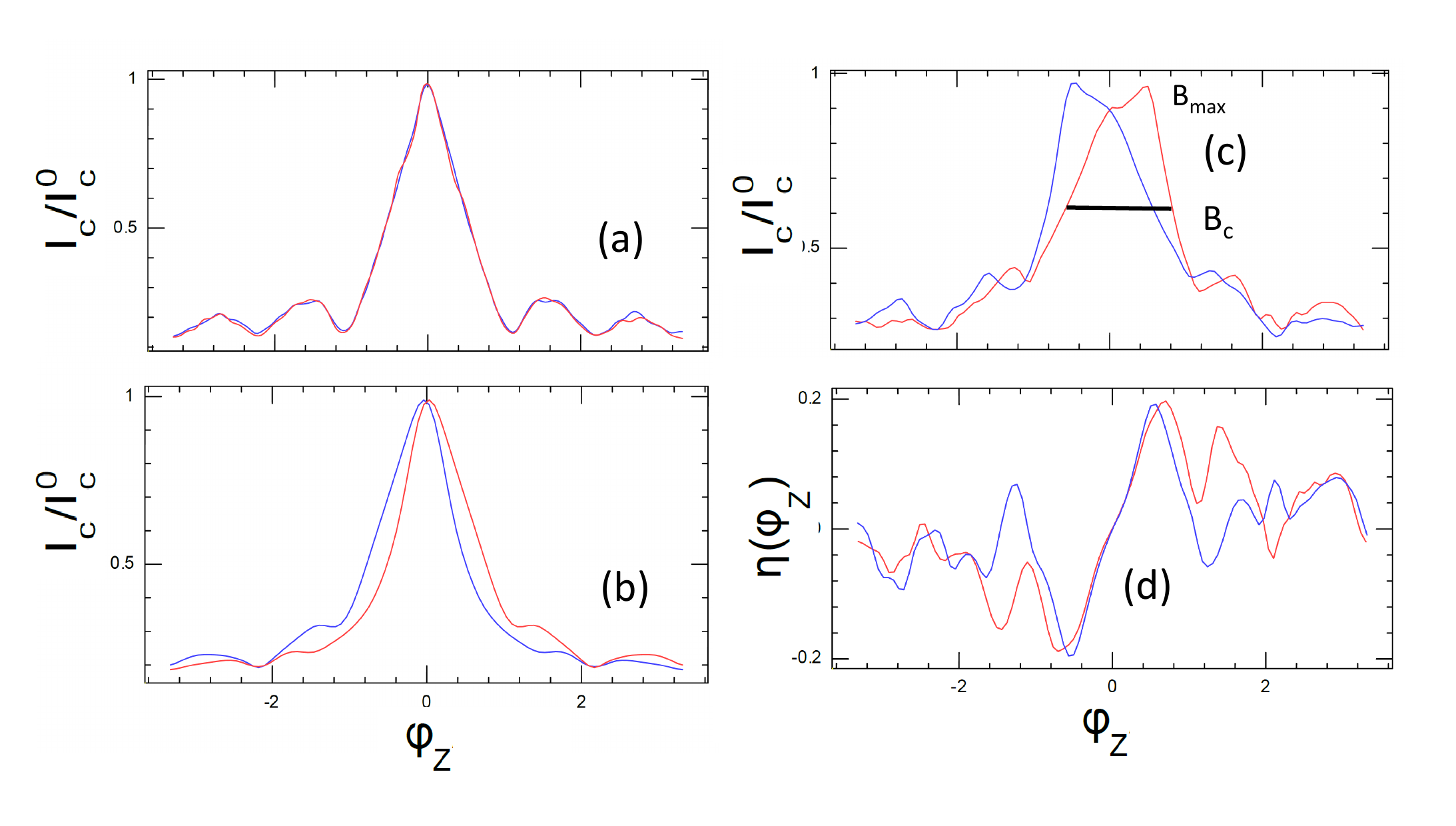}
\caption{\label{Simudiode} {\bf Calculated field-dependent critical current of a multi-edge state ribbon:} Critical current of a ribbon with a large number N of helical states calculated from Eq.~\eqref{IJtheo} with a random distribution of parameters $i_{n}$ and $\varphi_{n}$. 
Magnetic field is expressed in units of $\varphi_Z =\langle\mu_Bg_{\it{eff}}cos(\psi) B/E_{Th}\rangle$. Inversion symmetry acts on this simple model as changing the sign of helicity parameters $h_n$. {\bf (a)} Case 1: Balanced helicities: $N=200$ and $h_n$ are randomly distributed, with a zero average, we find that there is no diode effect, just like when all hinge states constitute pairs of hinge states with opposite helicities with identical $i_n$ and $\phi_n$ see Appendix~\ref{Modelofinterference}{\bf (b)} Case 2: Unbalanced helicities. Three-quarter of the 200 helical states have a given helicity, and one quarter has the opposite helicity. There is a diode effect, and the critical current is maximum at zero field. {\bf (c)} Case 3: Unbalanced helicities and self consistent phase. $N=150$, two-thirds of the edge states have a given helicity, one third has the opposite helicity. In addition, the CPR of $\phi_n$ the edge states with the helicity in excess number is modified by the Edelstein effect, see Appendix~\ref{Modelofinterference}, for details. The critical current is maximal at nonzero field. {\bf (d)} Comparison between the diode efficiency $\eta(\bf{B})$ for cases (b) and (c), (red and blue, respectively), showing similar behavior. }
\end{figure*}

To simulate the interference pattern, we take $\varphi_n$ and $i_n$ as independent random variables with a square distribution. For each realization we generate a set of $N$ helical channels characterized by the parameters $(h_n,i_n,\varphi_n)$. 
 $I_J(\varphi,B)$ is evaluated from Eq.~\eqref{IJtheo} and the critical current is obtained as
$I_c(B)=\max_\varphi I_J(\varphi,B)$. The parameter $\langle E_{Th}\rangle\simeq 2~\text{K} $ is estimated from the wire length and Fermi velocity of the 1D state \cite{Murani2017}. We take $\langle g_{\it{eff}}\rangle\simeq 30$, determined from quantum oscillations of the $[111]$ surface states of bismuth \cite{Du2016}.
We find that the interference pattern strongly depends on the configuration of helicities, as shown in three cases : 
i) Equal numbers of opposite helicities, see Fig.~\ref{Simudiode}(a);
ii) An imbalance in the number of channels with opposite helicities, shown in Fig.~\ref{Simudiode}(b), and 
iii) The same imbalance, with, in addition, a self-consistent Edelstein phase shift, discussed below, see Fig.~\ref{Simudiode}(c). 

Consider first the simplest case i) with equal numbers of opposite helicities, see Fig.~\ref{Simudiode}(a).
Several features of the experimental data are well-reproduced: the decrease of critical current on a field scale $\langle E_{Th}/ g_{\it{eff}}\rangle \mu_B$ identified as $B_c$ determined experimentally, and the fact that the critical current does not go to zero even at high field. It is reduced by a factor $\sqrt{N}$ with respect to the zero-field critical current. This contrasts with the much faster decay in diffusive junctions with a uniform current distribution, that have a scale of one flux quantum through the wire area. The decay is either Gaussian- or Fraunhofer-like, depending on the junction’s aspect ratio ~\cite{Chiodi,Cuevas}. Here, the decay scale $B_c$ , see Eq.~\eqref{phihelic}, is determined by the ratio of the typical Zeeman to Thouless energies. 
Equation \ref{phiZ} with $\Psi=0$ leads to the decay field scale $B_c \simeq\langle E_{Th}/ g_{\it{eff}}\rangle \mu_B\simeq0.6 ~\text{T}$, in qualitative agreement with the experimental results of Fig.~\ref{Icdiode} and Fig.~4.

However, the calculated critical current in Fig.~\ref{Simudiode}(a) is found to be an \textit{even} function of field and current, i.e. it does not display nonreciprocity (beyond fluctuations due to the randomness of the $i_n$ and $\varphi_n$). 
Nonreciprocity emerges only when the effective contributions of opposite-helicity channels become unequal, because of an imbalance in their relative weights via different critical currents, or a difference in the number of channels with a given helicity, or both... see Fig~\ref{Simudiode}(b). 
The simplest such configuration is the case ii) of an imbalance between opposite helicities, i.e. $N_+\neq N_-$, as in Fig. \ref{Fig1}. 
Using $N_+=N_-/3$ leads to the plot of Fig.~\ref{Simudiode}(b), in which a diode effect with $\eta$ as large as 0.2 is visible. In this case however, as in case i), there is no diode effect at zero field, and the field at which the critical current is maximum is $0$. This contrasts with the experimental results, in which the maximal critical current is shifted away from zero.
We therefore propose a third scenario, case iii), in which the same imbalance, along with a self-consistent Edelstein phase shift, lead to a skewness of the CPR and a critical current whose maximum occurs at non zero magnetic field, see Fig.~\ref{Simudiode}(c). 
As detailed further in Appendix B2 and B3, we surmise that a supercurrent-induced spin-polarization of the helical edge states, 
$M\propto I$ (Eq.~\eqref{eq:mhelic}), generates an effective Zeeman shift of the superconducting phase $\delta\varphi= \alpha \pi I/I_0$ (for a single channel), inducing a skewness in the CPR that can be opposite to that of the sawtooth CPR (see Fig. \ref{i_alpha}). This modification is analogous to the effect of an inductance in series with the helical channel albeit with opposite sign. In this case, the interference pattern computed with an excess of edge states of a given helicity (of the order of 20 $\% $), with a skewness opposite to that of the states which have both helicities in equal number, results in a nonreciprocal critical current whose maximum occurs at a field $B_{\it{max}}$ that is independent of $T$, and can be a sizable fraction of $B_c$ (see Fig.~\ref{Simudiode}(c) and Appendix ~\ref{Modelofinterference}), in agreement with experimental results. 

The simple model above shows that the field dependence of the critical current can be understood by considering the interference pattern of several tens of 1D helical states with different transmissions and an identical spin-polarization axis. Similar behaviors were found in three different samples (see Appendices ~\ref{appendixSCdiodeS2} and \ref{appendixdiodeS3} for samples $S_2$ and $S_3$ with superconducting leads) that showed similar sinus-like angular dependence of the Josephson diode parameter $\eta$. The spin-orbit axis varies from sample to sample.
In the next section, we present measurements of nonreciprocal transport in the normal state and compare them with those obtained in the proximitized superconducting state.

\subsection{Nonreciprocal transport in the normal state: bilinear magnetoresistance} 
\label{sec:NormalStateBMR}

\subsubsection{Bilinear resistance of device $S_1$}
Turning to magnetochiral effects in the normal state, we present nonreciprocal transport data on sample $S_1$, measured above the superconducting critical temperature of the contacts. We deduce the BMR from the field dependence of the second harmonic response $V_{2\omega}= R_{2\omega}I_{\omega}$ of sample $S_1$ biased with an AC current $I_\omega=2.5~\mu$A. In order to deduce the BMR of the Bi wire from the measurement of $R_{2\omega}$ we had to take into account the normal state resistance of the W electrodes in series and in parallel with the Bi wire, which was measured to be 30 $\Omega/\mu m$. We find that the detected BMR signal is dominated by the contribution of the more resistive junction of the SQUID, whose resistance is approximatively $400\Omega$. We extract the coefficient $\gamma$ from the fit to $R_\textit{BMR}= R_0 \gamma I_\omega B$, cf Fig.~\ref{Bilinear}(a). $\gamma$ 
is found to vary between 0 and 200 $\text{A}^{-1}\text{T}^{-1}$ for $B$ in the sample plane, and depends on the angle $\theta$ between the magnetic field and the wire axis see (Fig.~\ref{Comp}). We also observe a bilinear component of the magnetoresistance in the out-of-plane direction, whose amplitude at low field is two times weaker than that of the in-plane component (see Fig.~\ref{vertical_data} in Appendix A3).

Strikingly the sinus dependence of $\gamma$ observed in the sample plane
 (maximum at 65 $^\circ$ and sign change at -25$^\circ$ ) is almost identical to the angle dependence of $\eta_B$. 
 This is the most important result of our paper. 

This strikingly similar angle dependence (Fig.~\ref{Comp}) of the two nonreciprocity parameters in the normal and superconducting states, $\gamma_{exp}$ and $\eta_B$, 
points towards a similar physical origin for the two effects. Because we observed that the non reciprocity in the S state can be attributed to 1D helical channels, it is tempting to attribute the BMR in the N state as also due to those 1D channels. However another explanation could be that, in fact, the spin polarization axis detected in the S state is inherited from the spin texture of the 2D surface states whose contribution to the BMR can be substantial. This is why, in the following subsection we estimate the relative contribution of 1D and 2D states.

\subsubsection{Discussion of the relative contributions of 2D and 1D states to the measured BMR signal }

Since both surfaces and helical 1D states contribute to transport in the normal state, we present in the following orders of magnitude of their respective contributions to the BMR signal in device S1.

(i) Orders of magnitude of the BMR in 2D materials

We first compare our results with previous experiments performed in other 2D materials
The magnitude of the in-plane BMR signal detected in our experiment is comparable to the BMR reported
in Ge(111) subsurface states~\cite{Guillet} and in the LaAlO$_3$/SrTiO$_3$
Rashba two-dimensional electron gas (2DEG)~\cite{Bibes}. 

In both cases the BMR is explained by the current-induced
shift of the Rashba-split parabolic bands which produces an effective magnetic
field $B_{eff}(I)$, leading to a BMR contribution in the quadratic magnetoresistance (see discussion in section 2-1) due to impurity scattering.
Under these assumptions the BMR coefficient is~\cite{Bibes}
\begin{equation}
\gamma_R =
g_{\mathrm{eff}}\mu_B
\frac{\alpha_R \tau^2 \sin(\theta)}
{e\hbar \epsilon_F W},\label{gammaR}
\end{equation}
where $W$ is the width of the device, $\tau$ the transport
relaxation time, $\epsilon_F$ the Fermi energy, and $\theta$ denotes
the angle between the current direction and the in-plane field.
Within this Rashba model, the bilinear response is in-plane, maximal when the
magnetic field is perpendicular to the current direction, and changes sign at $\theta=0^{\circ}$.

Using typical bismuth parameters $\alpha_R \simeq 15 \, \textnormal{meV}\cdot \textnormal{nm} $, $\tau= 10^{-13}s$ and $\epsilon_F \simeq 100\, \textnormal{meV}$ typically found in spin-split Bi surface states~\cite{bismuth_gene} and taking $g_{\mathrm{eff}} =30$ from \cite{Du2016}, we estimate
 $\gamma_R (\pi/2) $ to be on the order of $100~\text{A}^{-1}\text{T}^{-1}$, which is comparable to the experimental value $\gamma_{exp}(\pi/2)= 225~\text{A}^{-1}\text{T}^{-1} $. 
One notable difference, however, is the offset angle $\theta_a \simeq -25 \pm 5^\circ$, in the sinusoidal dependence we find. This means that the current-induced spin accumulation axis has a component parallel to the current, in contrast with the Rashba 2DEG model underlying Eq.~\eqref{gammaR}. 

Another considerable difference is the sizable response in an out-of-plane magnetic field.  \textit{ab initio} studies of Bi surface states \cite{Bard_Gerber2027} indeed reveals complex spin textures and current-induced spin accumulation responses of different bismuth surface states which are much more complex than the simple Rashba model.

\begin{figure}[t]
\includegraphics [width=0.5 \textwidth]{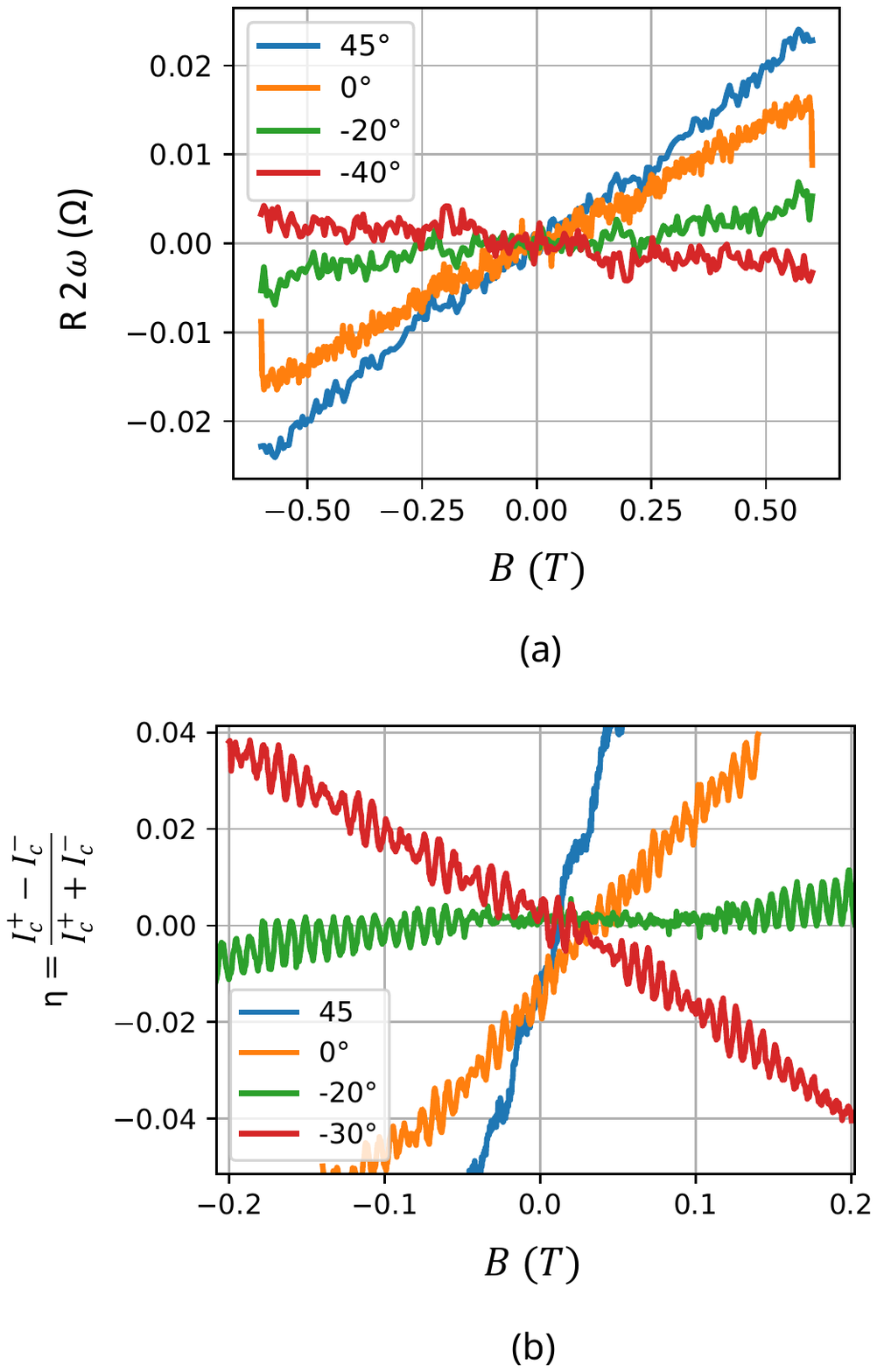}     
\caption{\label{Bilinear} {\bf Nonreciprocity in the normal and superconducting states:} {\bf (a)} Bilinear magnetoresistance measured at 6.5 K for different in-plane field orientations. 
The AC current excitation in the sample is 2.5 $\mu$ A. 
On top of this $B$-linear contribution there is a smaller contribution that is even in $B$, shown in Appendix~\ref{appendixmagnetochiralS1}. 
{\bf (b)} Angular dependence of the superconducting diode efficiency $\eta(\bf{B})$ at low field, measured at 0.1 K.}
\end{figure}

 \begin{figure}[t]
 \includegraphics [width=0.5 \textwidth]{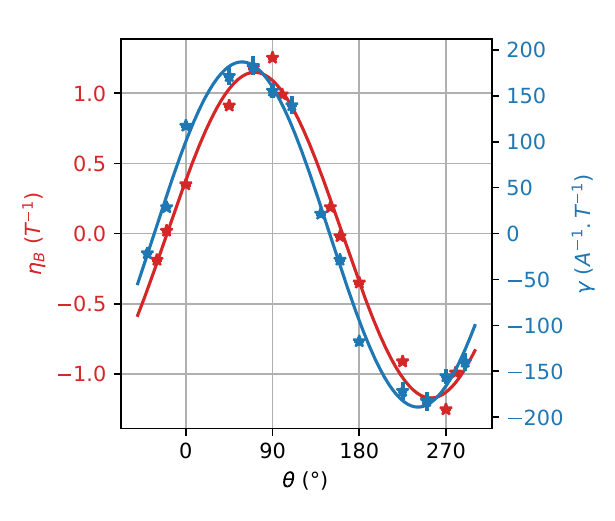}
 \caption{\label{Comp}
{\bf Comparing angular field-dependence in the normal and superconducting states:} Comparison between the angular dependence of the superconducting diode efficiency slope $\eta_B$ and the BMR coefficient $\gamma$. 
The continuous line is a fit to the function $\sin(\theta - \theta_a)$, where $\theta_a = - 25 \pm 5 ^\circ$. 
Data points between $-30^\circ$ and $100^\circ$ were measured and the others were obtained by symmetry transformation, $f(\theta+\pi)=-f(\theta)$ which amounts to applying $-B$ instead of $B$.} 
\end{figure}

(ii) Estimating the BMR of 1D helical channels.

We now discuss what is expected for the BMR of the helical 1D states. The situation is not as straightforward as for the Edelstein effect in 2D materials with Rashba split bands, which exhibit a quadratic magnetoresistance because of Zeeman field-induced spin polarization of charge carriers (see Sec.~\ref{sec:rashbaSOC}, Eq. (\ref{Elderstein_helic})). Indeed, a Zeeman field applied to a 1D system with a linear helical dispersion relation does not cause a spin population imbalance, and thus is not a priori expected to give rise to nonreciprocal transport, in contrast with our experimental observations.

Therefore, it is not a priori justified to define a current-induced effective field as in Eqs.~\eqref{eq:beff} and~\eqref{eq:quadraticexpansion}. 

A similar difficulty was discussed in the analysis of the BMR of 2D surface states in 3D topological insulators~\cite{Vignale}. In that case, the authors considered the trigonal warping contribution in the dispersion relation of the 2D helical topological band giving rise to a current induced spin polarisation, and possibly explaining the experimental results. 
A different explanation of BMR experiments was suggested later in Ref.~\cite{Fert21}, involving disorder in the spin-orbit potential. Whereas this disorder does not cause scattering in the case of $\mathcal{T}$-symmetry, current and magnetic field are shown to conspire to generate contributions proportional to the scattering potential, leading to a scattering rate proportional to the product $BI$, and hence producing a bilinear magnetotransport contribution. It was recently shown~\cite{Gorini2026} that a similar mechanism can also give rise to bilinear transport in 1D helical states along the edges of 2D topological or 3D higher-order topological insulators in the presence of spin-orbit scattering disorder whose relaxation rate $\Gamma_{SO}$ in the absence of topological protection is assumed to be given by Fermi's golden rule, 
For a single helical state with resistance $R_Q$, the BMR is found~\cite{Gorini2026} to be: 

\begin{equation}
R^{(1)}_\textit{BMR } = R_Q I \frac{h}{e} \Gamma_{SO} (L/v_F) \frac{g_{eff}\mu_B B}{\epsilon_F^2}.
\end{equation}

 It is interesting to contrast this prediction (see also \cite{Cobden}), obtained with a single helical state, with the expected absence of non-reciprocal transport in the superconducting proximitized state for a single helical state. For $N$ channels with identical helicity, each carrying a fraction $I/N$ of the total current, one finds a reduction of the BMR according to:

\begin{equation}
R^{(N)}_\textit{BMR } = R^{(1)}_\textit{BMR }/N^2= R_Q I \frac{h}{e}\Gamma_{SO} (L/v_F) \frac{g_{eff}\mu_B B} {N^2\epsilon_F^2}.
\end{equation}

 Moreover, when channels of both helicities are present in the wire, the BMR is expected to be further reduced by the fraction $f_h$ of unbalanced helicities. 
We can compare these predictions to the amplitude of $\gamma = R_\textit{BMR}/ R_0$ measured experimentally (Fig. \ref{Bilinear}) with $R_0=400~\Omega$. Taking $\Gamma_{SO} =10^{13}s^{-1}$ which is the spin-orbit relaxation rate measured in thin metallic Bi films~\cite{Komnik}, $N=100$, $L/v_F=$ 8 $10^{-12} s$, $E_Z=15~\text{K} \cdot\text{T}^{-1}$ (corresponding to $g_{eff}=30$ of the order of the $g$-factor measured experimentally for Bi [111]~\cite{Du2016} and $\epsilon_F/k_B=1000$ K, we obtain $\gamma= f_h R^{(N)}_\textit{BMR }/ R_0 \simeq 300\text{A}^{-1}\text{T}^{-1}$ for $f_h=0.3$, which is in reasonable quantitative agreement with our experimental data, see Fig.~\ref{Comp} and Ref.~\cite{Gorini2026} for details. (Alternatively, to understand strong BMR contributions detected in edge transport of the 2D topological insulator WTe$_2$ monolayer~\cite{Cobden}, it was suggested that electron-electron interactions could generate an effective magnetic field acting on spin texture, causing spin-dependent scattering responsible for the observed positive linear magnetoresistance therein.)

To conclude, these qualitative estimates show that the magnitude of the measured BMR is of the order of magnitude of the expected values both for surfaces and 1D helical states.

\subsubsection{ Discussion of the angular dependence of the nonreciprocal transport. }
We now discuss the angular dependence of the nonreciprocal transport in relation to the crystalline structure of our wire.

TEM measurements, shown in Fig.~\ref{DeviceS1}, determine the nanowire axis of device $S_1$ to be perpendicular to the $[111]$ axis of bismuth, along the $x$- or $[1\bar{1}0]$ axis corresponding to a high-symmetry crystalline axis of bismuth. We also find that the direction for which $\eta_B$ and $\gamma$ are maximal forms an angle of $65 \pm 5^\circ$ with the $[1\bar{1}0]$ axis in the $xy$ plane (the ``device plane") of the nanowire.
This direction, corresponding to the maximum current induced magnetisation direction in the nanowire, also coincides with a high-symmetry crystalline axis of bismuth known as the binary axis~\cite{hofmann2006pss}, see Fig.~\ref{figure_geometry}(b).

\subsection{Discussion of ARPES experiments and estimation of surface g factors}

At the time of writing there are, to our knowledge, only few experimental results identifying spin axes of hinge states in bismuth nanostructures or in any 3D topological crystalline material. ARPES experiments on crystalline Bi reveal complex wavevector-dependent spin textures with significant out-of-plane components attributed to hybridization between surface and bulk states ~\cite{Takayama2011,PerfettiBiARPES}. More specifically, the experiments of \cite{Takahashi2015} identified a preferred spin polarisarion axis 
along the edges of 2D triangle-shaped crystallites in the $[111]$ plane. In that case, the spin polarization of edge states was found to exhibit components both along the $\hat{z}$- ($[111]$ ) and in-plane $\hat{x}$- ($[1\bar{1}0]$ ) axes with similar magnitude, which agrees with the spin texture and bulk spin-resolved topology calculations obtained in ab initio calculations \cite {Bard_Gerber2027}. Moreover, separate ARPES measurements also explored the orbital texture of the electronic bands, using circularly polarized light. However, it is difficult to relate these findings to our magnetotransport measurements since spin components or electronic dispersion alone do not determine the angular dependence of the effective $g$-factor which enters in the magnetotransport. The $g$-factor is defined from the Zeeman splitting of
electronic states in a magnetic field and is not determined solely by the spin polarization of an isolated Bloch band. 
It depends on virtual transitions between bands and therefore on interband matrix elements. 
In bulk bismuth, this quantity has been computed in Ref.~\cite{Zhu2018} using a relativistic multiband $\mathbf{k}\cdot \mathbf{p}$ Hamiltonian. 
The low-energy Hamiltonian near the high-symmetry L and T points is constructed from band parameters (band gaps and velocity matrix elements) obtained from the Liu-Allen model~\cite{Allen1995prb}. The Zeeman response is then obtained by coupling the multiband Hamiltonian to an external magnetic field, and the effective $g$-factor is determined by matrix elements connecting the low-energy bands to remote bands with energy separations of the order of eV. 
This calculation shows that both the magnitude and anisotropy of the $g$-factor are set by these interband couplings and depend on the orientation of the magnetic field relative to the crystallographic axes. 
For surface states, quantitative information is limited. Ref.~\cite{Du2016} measures Landau levels of bismuth $[111]$ surface states using scanning tunneling spectroscopy in a perpendicular magnetic field. 
The observed Landau level energies are compared to density-functional theory (DFT) slab calculations to identify the surface-state dispersion. 
The Zeeman splitting of these levels is used to extract an effective $g$-factor for the surface states. 
This analysis is restricted to a fixed surface orientation and an out-of-plane magnetic field, and therefore does not determine the full angular dependence of the surface spin response. 
In order to interpret our results, in which the nonreciprocal response depends on sample-specific field orientations, it is therefore necessary to fully characterize the spin texture and current-induced spin response of bismuth 2D surface states, which, can also inform the spin texture of networks of 1D hinge states. This is the motivation of the work presented in \
\cite{Bard_Gerber2027}.

 \section{Summary and conclusion}
 
 In this work we explored the nonreciprocal magnetotransport of several Bi nanowires connected to superconducting electrodes, revealing the existence of a well-defined current-induced spin response in these devices. 
 
 The striking similarity between the angular dependence of the nonreciprocal magnetotransport in normal and superconducting states for the bismuth-wire Josephson junction $S_1$ suggests that both effects are related. This is surprising since linear transport measurements indicate that normal state transport is expected to be dominated by surface states while superconducting transport occurs via protected, nearly ballistic hinge states.

We therefore propose that the same hinge states are responsible for both manifestations of nonreciprocal transport. In our interpretation, there must be more hinge states of one helicity than the other, which breaks inversion symmetry. The nonreciprocal transport is linked to the current-induced spin polarization in these hinge states. Another striking result is the observation of a critical current that is maximal at a nonzero magnetic field, and cannot simply be explained by a sawtooth-shaped CPR that would be identical for all hinges. We suggest that the CPR of spatially separated hinge states is also substantially modified by the Edelstein effect, and includes an extra phase shift proportional to the current in the junction. Further experiments are needed to investigate this spin-orbit-induced distortion of the CPR in non-centrosymmetric Josephson junctions, ideally in systems where SOC can be easily tuned by a gate voltage.

\section*{Acknowledgments}
We acknowledge fruitful discussions with B. Wieder, E. Gerber C. Gorini, G. Vignale, T. Neupert, A. Fert, M. Bibes, M. Feigelman, A. Chepelianskii, F. Chiodi, R. Delagrange and M. Aprili as well as the support of the European Union’s BALLISTOP ERC project. 

\appendix
\makeatletter
\renewcommand{\thesubsection}{\thesection\arabic{subsection}}
\renewcommand{\theHsubsection}{\thesection\arabic{subsection}}
\makeatother

\section{Further Experimental Data on Samples 
}
\label{extradata}

\subsection{Transmission Electron Microscopy (TEM)}
\label{appendixTEM}

\begin{figure}[t]
 \includegraphics[width=\columnwidth]{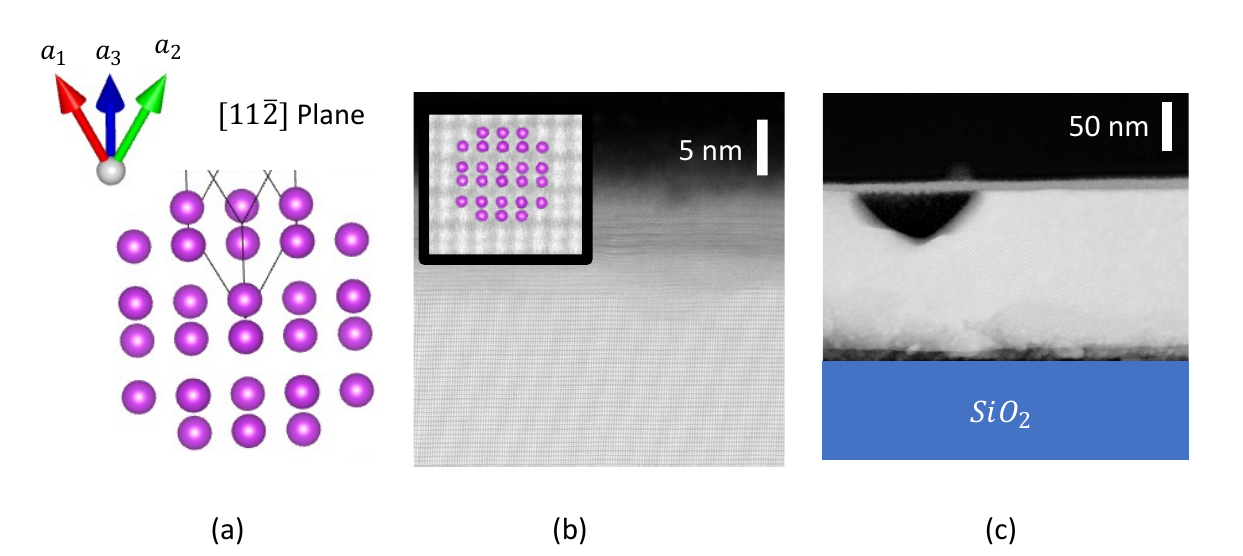}        
\caption{{\bf Analysis of the longitudinal section of nanowire $S_1$ :} 
{\bf (a)} Schematic view of the crystallographic plane identified from the transmission electron microscopy (TEM) image in (b), plotted using the Visualization for Electronic and STructural Analysis (\texttt{VESTA}) program~\cite{vesta}.
The high magnification TEM image in (b) indicates that the longitudinal section of device $S_{1}$ lies in the $[11\bar{2}]$ plane (up to symmetry-equivalent crystallographic directions), using the real-space lattice-vector notation $[hkl]$.
The inset in (b) overlays the VESTA atomic structure of (a) on a numerical zoom of the TEM image. 
{\bf (c)} Large-scale TEM image of the longitudinal section of $S_{1}$.}
\label{figure_coupe_longitudinale}
\end{figure}

\begin{figure}[t]
 \includegraphics[width=\columnwidth]{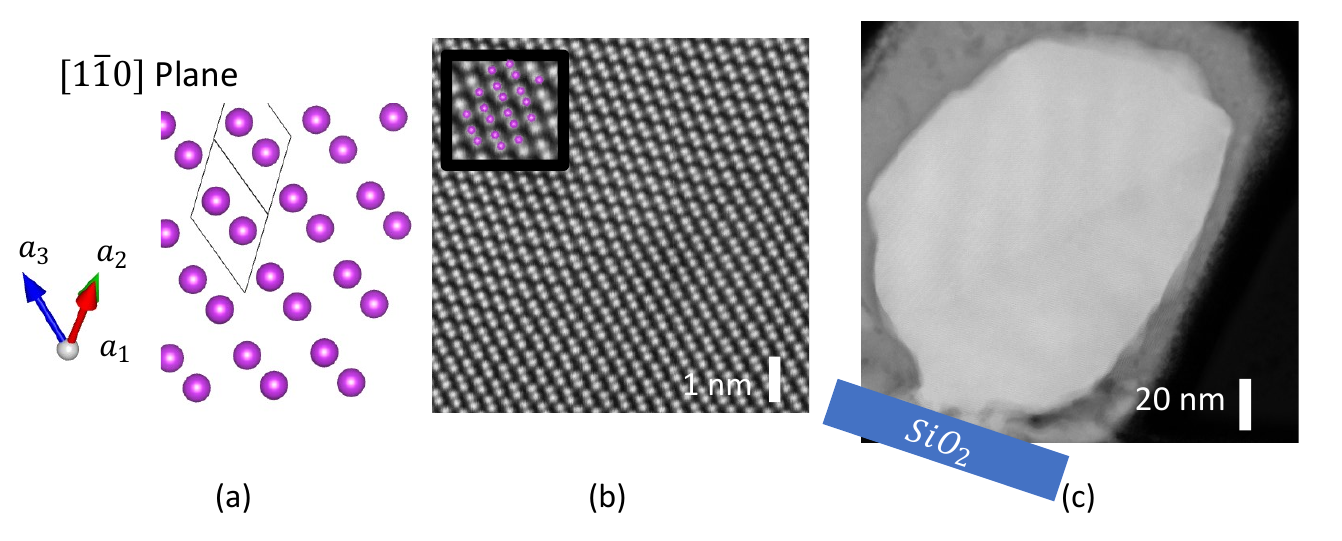}        
\caption{{\bf Analysis of the transverse section of nanowire $S_1$:} 
{\bf (a)} Schematic view of the crystallographic plane identified from the TEM image in (b), plotted using \texttt{VESTA}~\cite{vesta}.
The high magnification TEM image in (b) indicates that the transverse section of device $S_{1}$ lies in the $[1\bar{1}0]$ plane (up to symmetry-equivalent crystallographic directions).
The inset panel in (b) overlays the VESTA atomic structure of (a) on a numerical zoom of the TEM image. 
{\bf (c)} Large-scale TEM image of the transverse section of $S_{1}$.
} 
\label{figure_coupe_transverse}
\end{figure}

To determine the crystallographic orientation of the two samples $S_{1}$ and $S_{2}$, high-resolution transmission electron microscopy (TEM) experiments were performed using an FEI ThermoFisher TEM/STEM Titan Themis 200 microscope on sections of the nanowires with thickness $\sim 50$ nm. Because these are destructive operations, they were performed after the transport measurements were completed.

\begin{figure}[t]
 \includegraphics[width=\columnwidth]{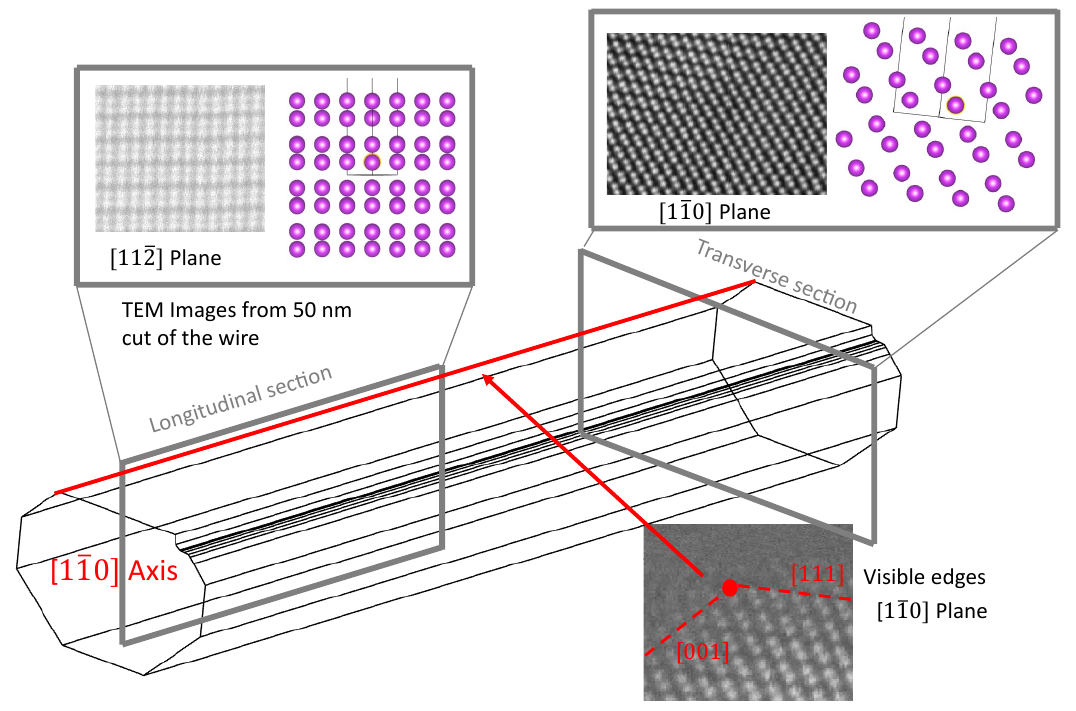}       \caption{\textbf{3D sketch of the $S_1$ wire with the crystallographic orientation indicated:}
 On the TEM pictures with the highest magnification, crystalline surfaces and edges can be seen and identified. As only one TEM section of sample $S_2$ was achieved, an equivalent figure cannot be presented.
 }
  \label{conclusionTEM}
\end{figure}

\begin{figure}[t]
\includegraphics[width=\columnwidth]{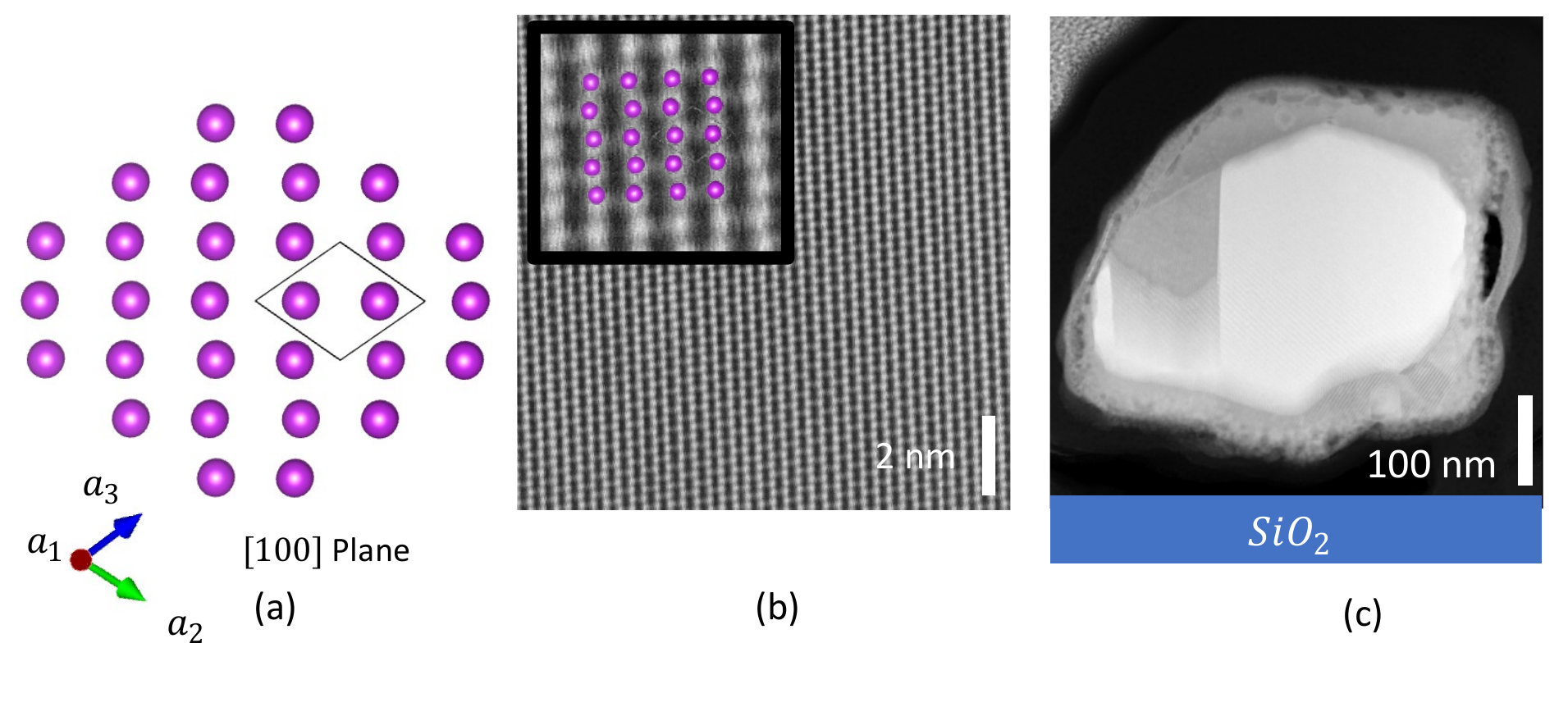 }
\caption{{\bf Analysis of the transverse section of the $S_2$ nanowire:} 
{\bf (a)} Schematic view of the crystallographic plane identified from the TEM image in (b), plotted using \texttt{VESTA}~\cite{vesta}.
The high magnification TEM data in (b) indicate that the transverse section of device $S_{2}$ lies in the $[100]$ plane (up to symmetry-equivalent crystallographic directions).
The inset panel in (b) is a numerical zoom of the TEM image used to identify the atomic structure in (a). 
{\bf (c)} Large-scale TEM image of the transverse section of $S_{1}$.}
\label{figure_coupe_transverse_S2}
\end{figure}

\begin{figure}[t]
\includegraphics[width=\columnwidth]{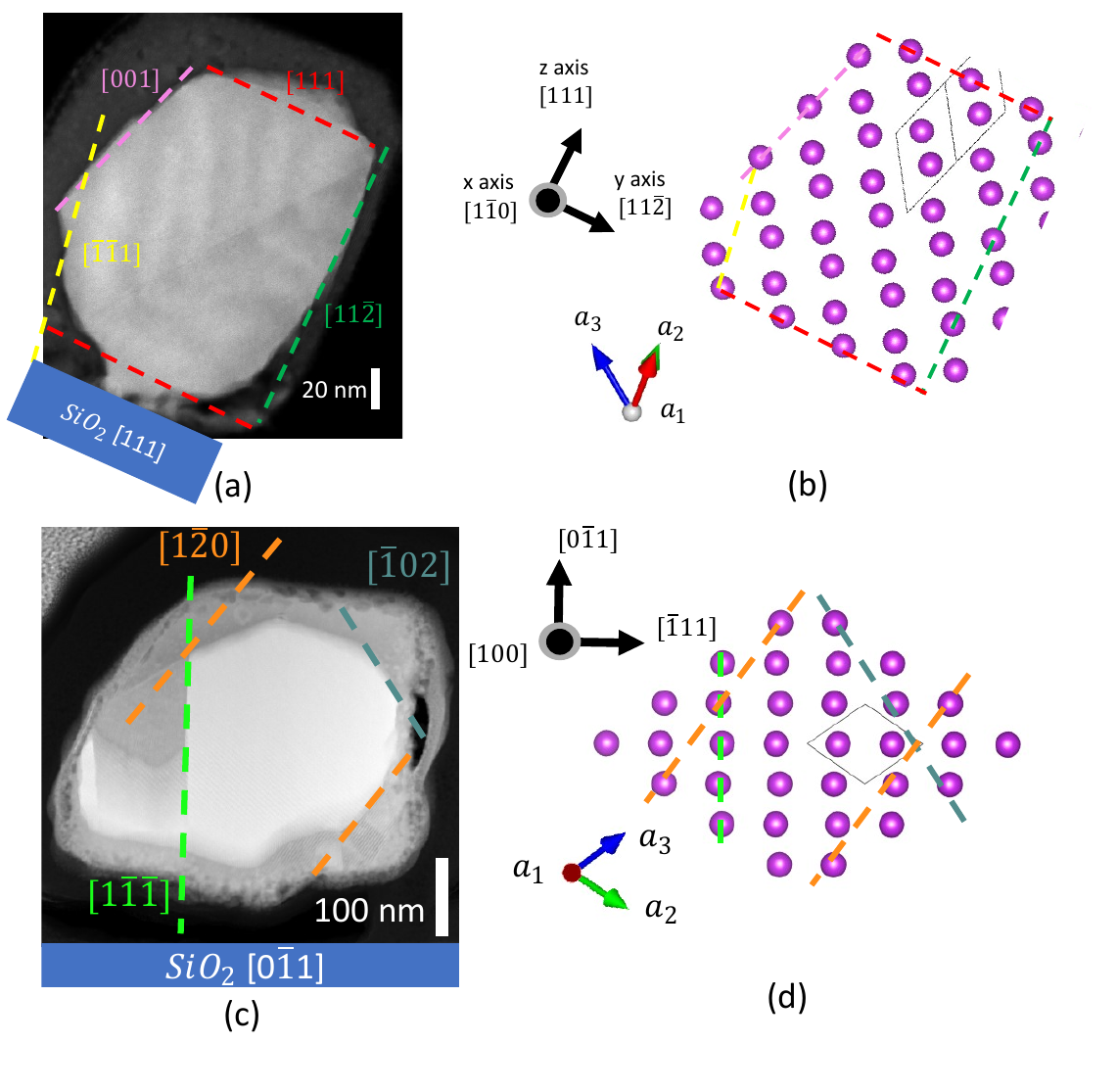 }        
\caption{\textbf{Orientation of the surfaces used in our \textit{ab initio} calculations (in preparation \cite{Bard_Gerber2027}), overlaid on the transverse section TEM images of samples $S_{1}$ and $S_{2}$}: {\bf (a)} TEM transverse section image of nanowire $S_{1}$, reproduced from Fig.~\ref{figure_coupe_transverse}(c), with approximate wire surfaces indicated by dashed lines, restricting for computational efficiency in numerical modeling to surfaces with $|h|,\, |k|,\, |l| \leq 2$ for $[hkl]$.
{\bf (b)} The surfaces in (a) reproduced in \texttt{VESTA}~\cite{vesta}.
In (a,b), sample $S_1$ rests on the SiO$_2$ substrate whose normal is the $[111]$ direction.
{\bf (c)} TEM transverse section image of nanowire $S_{2}$, reproduced from Fig.~\ref{figure_coupe_transverse_S2}(c), with approximate wire surfaces indicated by dashed lines, again restricting for computational efficiency to surfaces with $|h|,\, |k|,\, |l| \leq 2$.
{\bf (d)} The surfaces in (c) reproduced in \texttt{VESTA}~\cite{vesta}.
In (c,d), the normal to the substrate corresponds to sample $S_2$'s $[01\bar{1}]$ direction. 
}
\label{figure_surfaces_S1S2}
\end{figure}

To prepare the samples for TEM measurements, we used focused Ga$^+$-ion beam milling to cut nanowire $S_1$ along two perpendicular directions -- one section along the wire axis (longitudinal) and another perpendicular to the wire axis (transverse), and cut device $S_{2}$ perpendicular to the wire axis (transverse as well).
Though the wire slices were made outside of the connected regions where electrical current was applied in the transport measurements, we assume that the crystallographic orientation remains constant throughout the wires, such that TEM measurements of the slices are indicative of the crystallographic orientations probed in the transport experiments.
We then analyzed the slices as detailed above.

While the resulting TEM images do not enable us to extract the physical locations or widths of current-carrying channels (\emph{e.g.} hinges), especially since these are not sections between the contacts, the TEM images nontheless allow us to deduce general properties of the samples.
Firstly, it is clear from the TEM images in Figs.~\ref{figure_coupe_longitudinale}(b,c),~\ref{figure_coupe_transverse}(b,c), and~\ref{figure_coupe_transverse_S2}(b,c) that the bismuth wires are surrounded by a shell of oxide.

\begin{figure}[t]
\includegraphics[width=0.45\columnwidth]{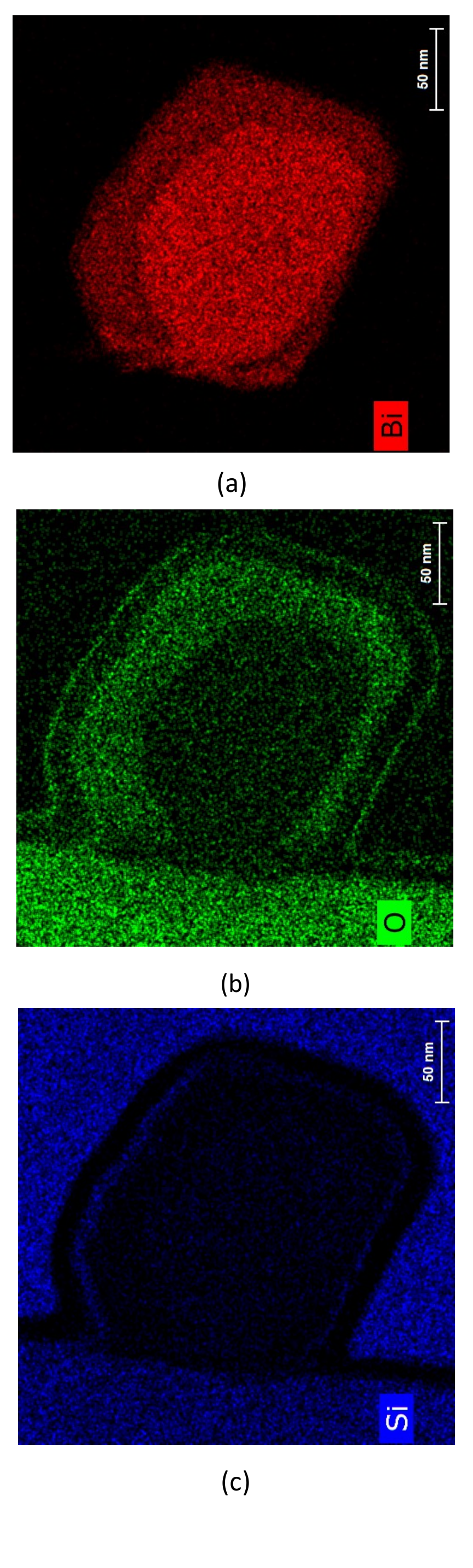} \caption{\textbf{Energy-Dispersive X-ray Spectroscopy of the transverse section of sample $S_1$.} EDX spectroscopy allows to map the distribution of \textbf{(a)} bismuth, \textbf{(b)} oxygen and \textbf{(c)}, silicon atoms. This allows to visualize the bismuth nanowire cross-section, the bismuth oxide layer, and the silicon oxide layer on the substrate, showing that the substrate is roughly parallel to the $[111]$ nanowire top surface. One can also visualise in (c) the silicon atoms which are part of the silicon nitride/carbon/platinum protective capping layer deposited on the sample prior to focused-ion-beam etching of the cross-section for TEM analysis.}
\label{figure_edx}
\end{figure}

Energy-Dispersive X-ray spectroscopy (EDX) measurements (see Fig.~\ref{figure_edx}) on samples $S_1$ and $S_2$, as an option in the ThermoFisher TEM/STEM Titan Themis 200 microscope, confirm the sole presence of bismuth in the wire, with a surrounding shell of bismuth oxide, which in some places has the stoichiometry of 2 oxygen atoms per 3 bismuth atoms, with periodically stacked 2D layers of Bi$_2$O$_3$.
Next, the resolution of the TEM allows us to determine the distances between bismuth atoms. 
Using this data and knowledge of the bulk crystal structure of bismuth, we can then determine the crystallographic plane of the wire slices and further deduce the crystallographic orientation of the entire wire. The orientation of each slice is determined by aligning the VESTA model with the TEM pictures as shown Fig.~\ref{figure_coupe_longitudinale},\ref{figure_coupe_transverse} and \ref{figure_coupe_transverse_S2}.
The resulting crystallographic directions obtained from TEM are shown in Figs.~\ref{figure_coupe_longitudinale}(a) and~\ref{figure_coupe_transverse}(a) for sample $S_1$. The wire axis is along the $[1\bar{1}0]$ direction (chosen as the cartesian $x$-axis). The substrate plane is perpendicular to the $[111]$ axis chosen as the $z$ axis, see Fig.~\ref{figure_surfaces_S1S2}(a),(b) and
the Energy dispersive X-ray (EDX) analysis of Fig.~\ref{figure_edx}(a),(b) and (c), where the maps of elements Bi, O and Si evidence that the Si/SiOx substrate is parallel to the (top) bismuth $[111]$ surface. The cartesian y-axis corresponds to the $[11\bar{2}]$ direction. 
In the case of $S_{2}$, the transverse section yields the wire axis direction, $[100]$, and the direction perpendicular to the substrate, $[0\bar{1}1]$. The $[111]$ direction is also in the substrate plane. The corresponding TEM images are shown in Fig.~\ref{figure_coupe_transverse_S2}. 

\begin{figure*}[t]
\includegraphics [width=0.9 \textwidth]{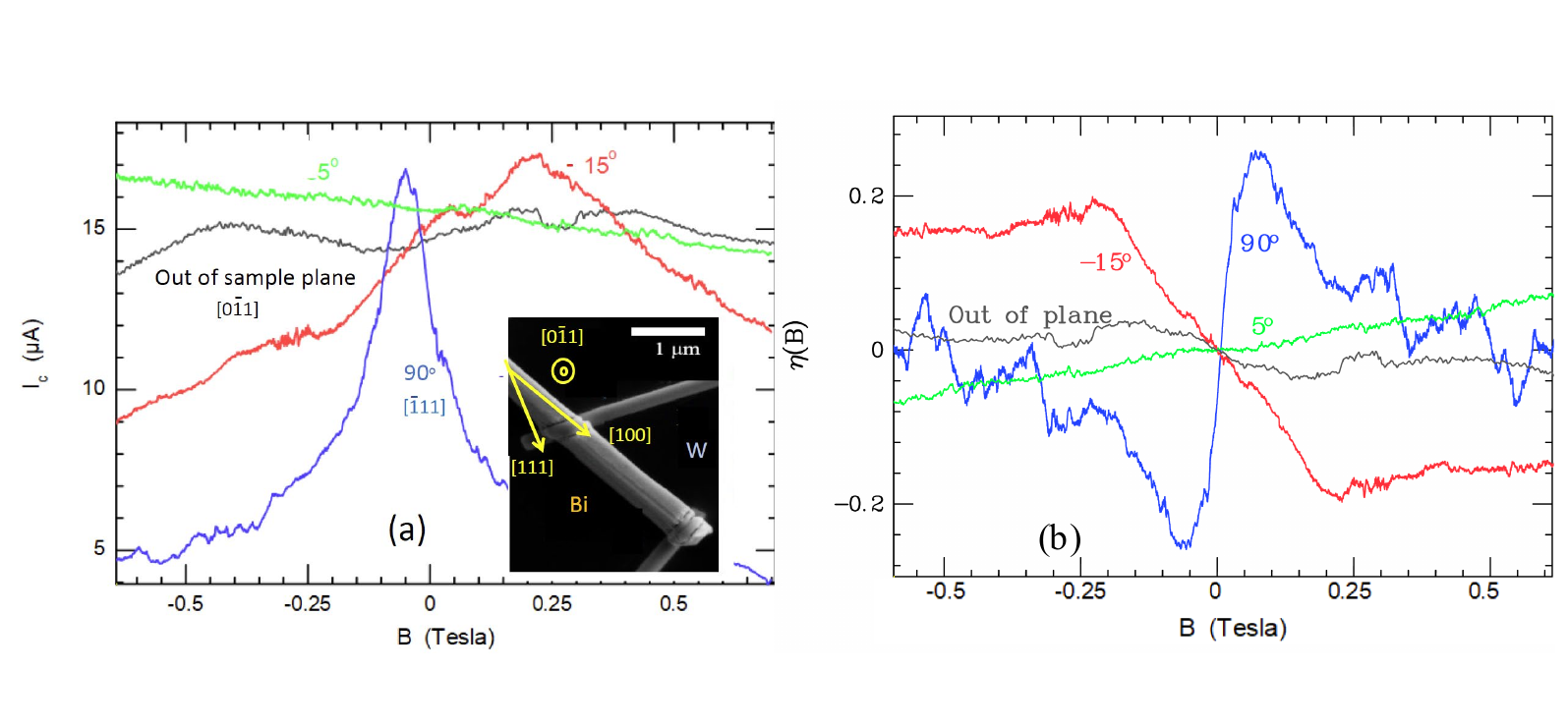} \caption{ \textbf{Critical current and diode efficiency of bismuth nanowire Josephson junction $S_2$:} 
The (a) critical current and (b) Josephson diode efficiency $\eta(\bf{B})$ (Eq.~\eqref{eq:eta}) are shown for different orientations with respect to the direction of the wire: the black curves corresponds to the e orientation of the magnetic field oriented perpendicular to the substrate plane of the sample. Red green, and blue curves correspond the magnetic field in the substrate plane making angles respectively equal to -15$^\circ$, 5$^\circ$ and 90$^\circ$ with the sample axis. The maximum of $\eta(\bf{B})$ is found for the magnetic field in the substrate plane and at $90^\circ$ from the wire axis. Inset: scanning electron microscopy picture on the nanowire connected to superconducting electrodes.}

\label{Bi_wire}
\end{figure*}

\subsection{Superconducting Diode Effect in the Bi-based Josephson Junction Device \texorpdfstring{$S_2$}{S2}}
\label{appendixSCdiodeS2}

 We present now the angular dependence of the diode efficiency parameter $\eta(\bf{B})$ (defined in Eq.~\eqref{eq:eta}) characterizing the nonreciprocity of the field dependence of the critical current for nanowire sample $S_2$. 
Device $S_{2}$ has a different geometry from that of $S_1$, with length, width and height respectively equal to 2 µm, 0.4 µm and 0.3 µm i.e. larger by a factor $\sim 2$ than those of $S_1$. 
As shown in Fig.~\ref{figure_surfaces_S1S2}, the main crystallographic axes in $S_{2}$ are different than in $S_{1}$. 
Specifically, the wire axis in $S_{2}$ lies along the [100] rhombohedral axis see Fig. \ref{figure_coupe_transverse_S2}). It lies, in the substrate plane at an angle of 30$^\circ$ with respect to the [111] axis of the device. The sample plane lying on the substrate is perpendicular to the $[0\bar{1}1]$ axis.
These indices are determined up to symmetry-equivalent directions from the TEM data taken on the transverse cut of the wire shown Fig.~\ref{figure_coupe_transverse_S2}). 
Data on the field dependence of the critical current is shown in Fig.~\ref{Bi_wire}. A maximum superconducting diode effect is clearly visible when the magnetic field lies in the substrate plane and is oriented perpendicular to the wire axis.
At the angle of maximum $\eta_B$, the diode efficient parameter reaches a value of 2 $T^{-1}$, roughly twice the maximum value observed in sample $S_1$ . We also observe that $\eta_B$ in $S_2$ is strongly suppressed along the wire axis and for an out-of-plane field.

\begin{figure}[t]
\includegraphics [width=0.8\columnwidth]{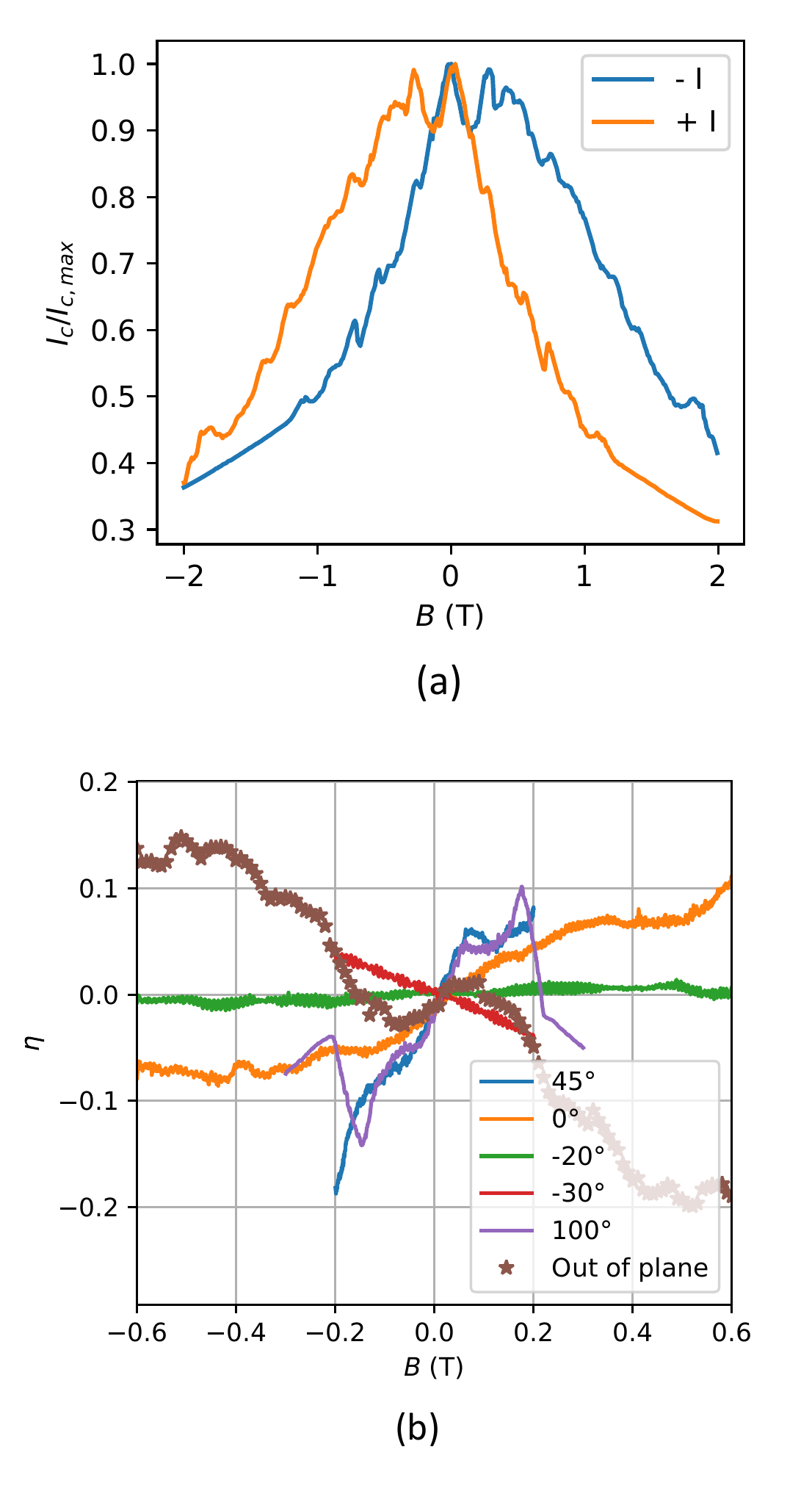}
\caption{{\bf Nonreciprocal effects in device $S_1$ in the superconducting state for an out-of-plane magnetic field:} 
{\bf (a)} Field dependence of the critical current for both signs of the bias current in comparison with similar data taken with in-plane field shown in section shown in Fig.3. 
{\bf (b)} Diode efficiency parameter $\eta(\bf{B})$ (see equ.1) deduced from data shown in {\bf (a)}
for the out-of-plane field along the $[111]$ axis (brown stars), see Fig.~\ref{figure_surfaces_S1S2}(a,b)) compared to the in-plane field results (labeled by the in-plane field angle with respect to the wire axis). When focusing to the low field linear dependence of $\eta(\bf{B})$ we find that $\eta_B $ is of the same order of magnetitude for out-of-plane field and for the in-plane-field along the wire axis (see orange curve).}
\label{eta_vert}
\end{figure}

\begin{figure}[t]
\includegraphics[width=0.8\columnwidth]{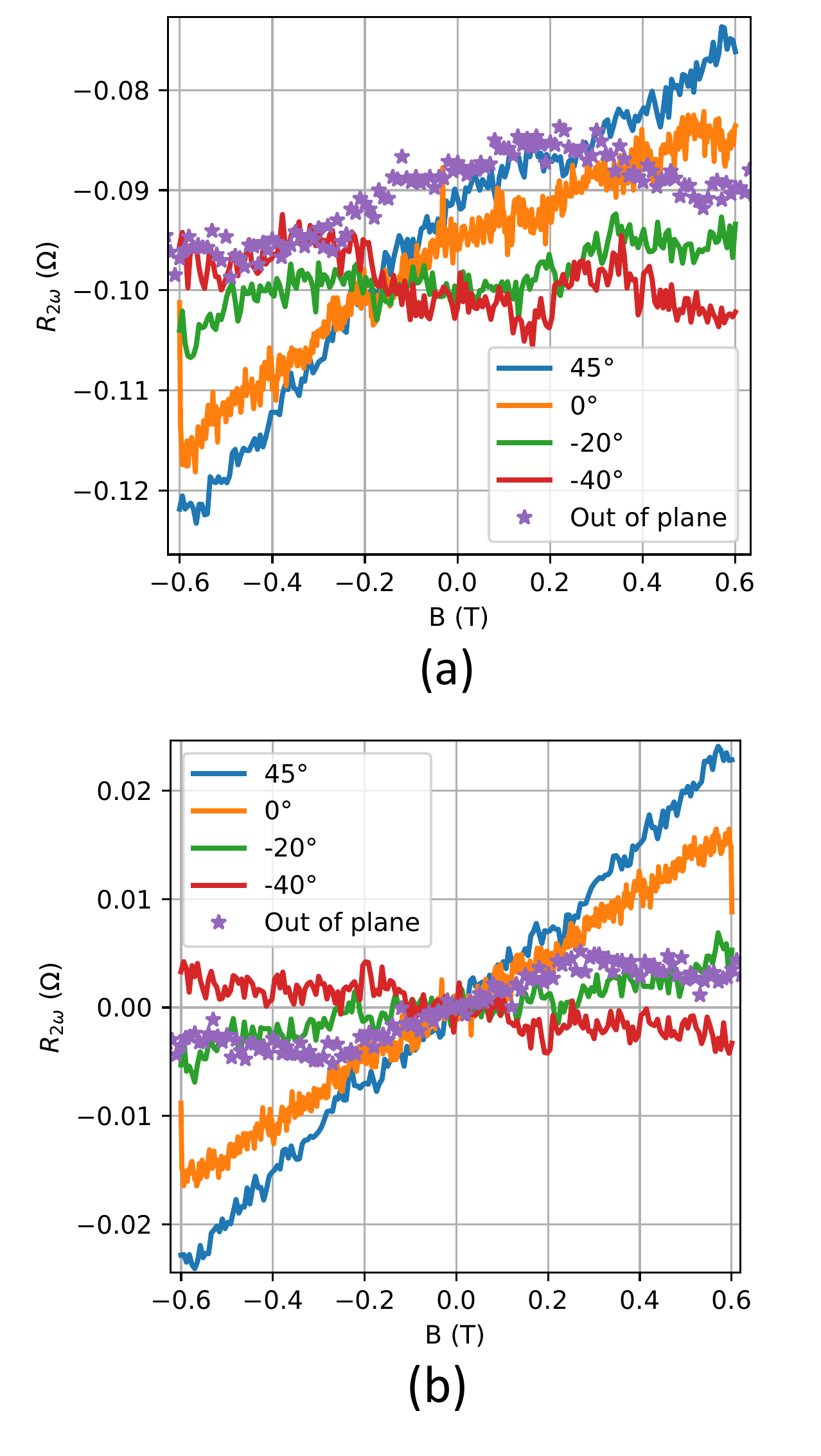}
\caption{{\bf Bilinear magnetoresistance of device $S_{1}$ in an out-of-plane magnetic field:} 
{\bf (a)} Field dependence of the total second harmonic resistive response of the $S_1$ device to an AC current amplitude of 2.5 $\mu A $. 
{\bf (b)} The bilinear magnetoresistance, which is an odd function of $B$, obtained by extracting the antisymmetric in $B$ component of the data in (a). We observe that the low field odd component of the BMR (purple curve) is comparable in magnitude to the BMR observed when $B$ is directed along the wire axis in $S_{1}$ (orange curve).}
\label{vertical_data}
\end{figure}

\subsection{Magnetochiral Effects in Sample \texorpdfstring{$S_1$}{S1} for an Out-of-Plane Magnetic Field} 
\label{appendixmagnetochiralS1}

Fig.~\ref{eta_vert} displays nonreciprocal transport for the $S_1$ device with an out-of-plane magnetic field $B$, in contrast to the in-plane magnetic field data shown throughout the main text for $S_{1}$ shown in Fig. 3. For the measurements of out-of-plane field dependence of the critical current shown in Fig.~\ref{eta_vert}, the critical current was recorded for fields up to 2 T. 
Besides small-field-scale oscillations of $I_{c}$, which we attribute to interferences induced by the magnetic flux between the different edge channels along the wire, the net decrease of $I_{c}$ occurs on a scale of 0.5 T, which is comparable to the decrease in $I_{c}$ observed when $B$ is oriented in the device plane shown in Fig. 3 and 4. We also find that the diode efficiency parameter $\eta (B)$ shown in Fig.~\ref{eta_vert} exhibits a low-field dependence whose slope $\eta_B$ is similar to the in-plane field value measured along the wire. However, in Fig.~\ref{eta_vert} (b) we observe that $\eta(\bf{B})$ changes sign at 0.15 T, which does not occur for in-plane magnetic field orientations. Such sign changes are not observed for sample $S_2.$, see fig~\ref{Bi_wire}(b). 
Lastly, in Fig.~\ref{vertical_data}(a), we show the total second harmonic response of the resistance, which exhibits a sizable even-in-$B$ term. 
We then in Fig.~\ref{vertical_data}(b) further show the (odd-in-$B$) bilinear magnetoresistance (BMR) for an out-of-plane magnetic field $B$.
We observe that the odd component of the BMR in Fig.~\ref{vertical_data}(b) (purple curve) is comparable in magnitude to the BMR observed when $B$ is directed along the wire axis in $S_{1}$ (orange curve).

\subsection{Diode Effect Observed in the Bi-based Josephson SQUID \texorpdfstring{$S_3$}{S3}}\label{appendixdiodeS3}

\begin{figure}[t]
 \includegraphics [width=0.5 \textwidth]{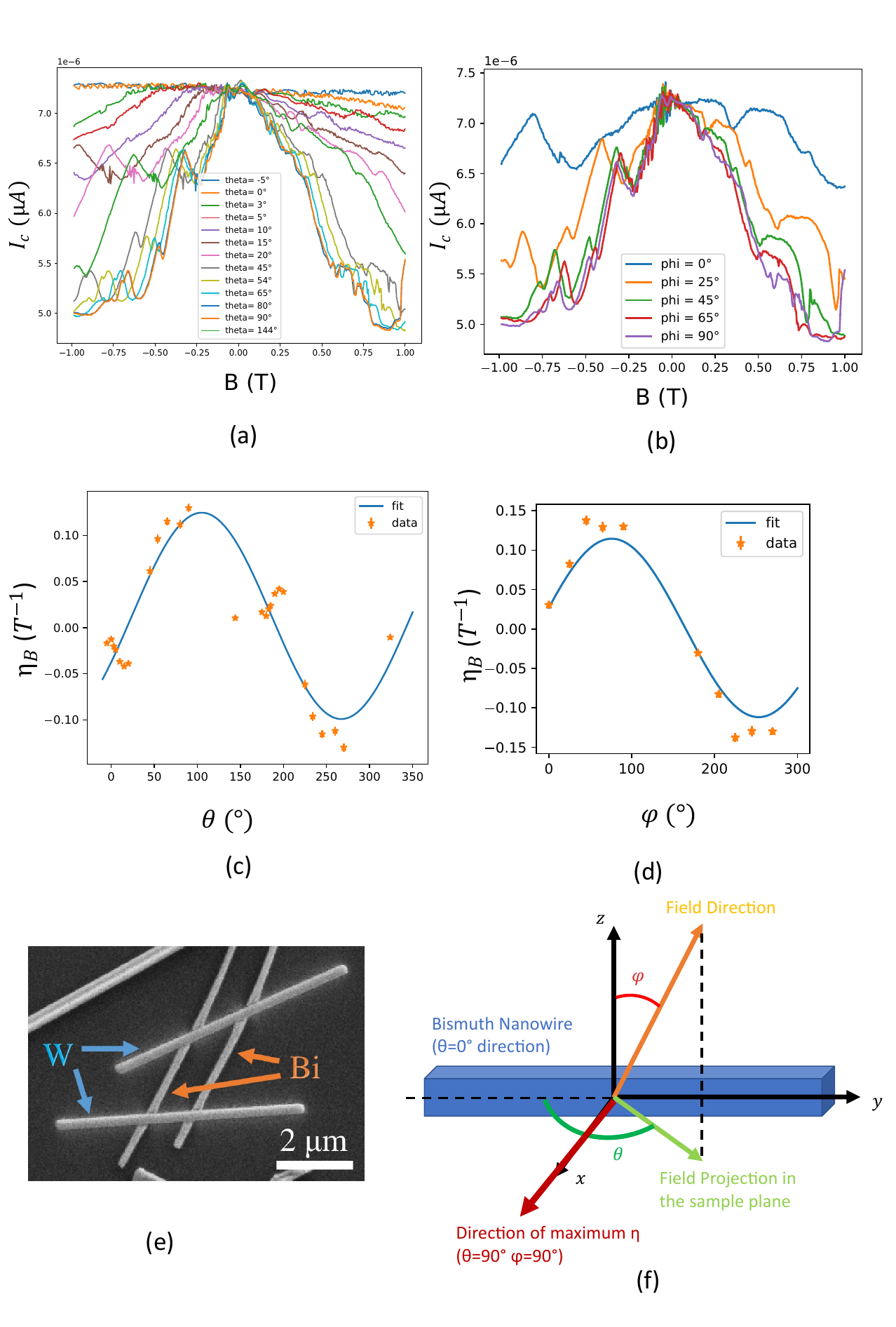}        
    \caption{\label{2021_data}{\bf Data obtained on sample $S_3$ which is an asymmetric Bi nanowire SQUID}, fabricated by the connection of two parallel Bi wires. The field dependence of the critical current for (a) in plane magnetic field and (b) out-of-plane magnetic field, for different angles. (c) and (d) As with the main part experiment, we extract the parameter $\eta_B$. The maximum spin-orbit direction in both case is found to be perpendicular to the direction of the wire and thus the current. (e) SEM Image of $\text{S}_3$ before deposition of Ti/Au contacts. (f) Definition of the angles $\theta$ and $\phi$ with respect to axis of the wires.}
\end{figure}

In the following we present the angular dependence of the parameter $\eta(\bf{B})$ characteristing the nonreciprocity of the field dependence of critical current for a Bi crystalline nanowire sample $S_3$, see Fig. \ref{2021_data}, in addition to the data on samples $S_1$ and $S_2$ shown the main part of the paper. The sample shown in Fig. \ref{2021_data}, like $S_1$, has an asymmetric SQUID geometry. We also find a sinusoidal angular dependence indicating the existence of a well defined axis for the spin-orbit field corresponding to the maximum value of the Edelstein effect. 

For this sample, as for sample $S_2$ , the spin polarization axis forms a 90 $^\circ$ angle with the wire axis with no detectable component along the current axis, in contrast with the sample $S_1$. The angular dependence of $\eta(\bf{B})$ in the xy and yz planes indicate that the spin orbit axis is in the plane perpendicular to the wire axis, with nearly identical projections in and out of the substrate planes. 

\section{ Field-Dependent Interference Pattern of Supercurrent Carried by Multiple Helical Edge States in Long Josephson Junctions.}

\subsection{Two-helical-edge-pair toy model}\label{Modelofinterference}

\begin{figure}[t]
\begin{centering}
\includegraphics[width=0.75\columnwidth]{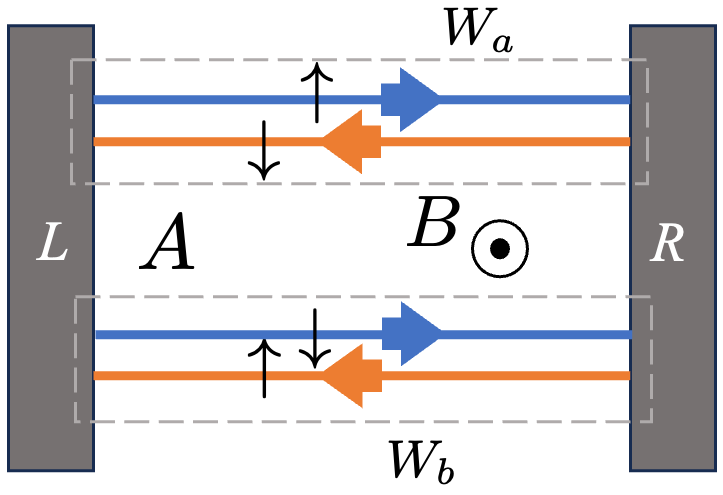}
\end{centering}
\caption{
{\bf Minimal two-helical-edge-pair model:}
Two opposite-helicity helical edge pairs connect left ($L$) and right ($R$) superconducting reservoirs. The effective edge weights $W_a$ and $W_b$ determine the relative contribution of each edge pair to the Josephson current. A magnetic field generates opposite Zeeman phase shifts $\pm\phi_Z$ on opposite-helicity edge pairs. If the two edge pairs enclose a finite area $A$,
an additional relative Aharonov--Bohm phase
$\phi_{AB}=2\pi\mathbf{B}\cdot\mathbf{A}/\Phi_0$
is generated. The total phase shifts in the symmetric
phase convention are
$\delta_a=\phi_Z+\phi_{AB}/2$
and $\delta_b=-\phi_Z-\phi_{AB}/2$.
}
\label{fig:modelschematic}
\end{figure}

The purpose of this section is to identify the
minimal conditions under which Zeeman- and/or
Aharonov--Bohm-phase-shifted helical edge contributions
produce nonreciprocal Josephson transport.
We consider two parallel helical edge pairs (shown in
Fig.~\ref{fig:modelschematic}), labeled $a$ and $b$,
connecting left and right superconducting reservoirs.
At zero magnetic field, each edge pair contains a Kramers
pair of counterpropagating modes. Edge $a$ has
\begin{equation}
(+k,\uparrow),\qquad (-k,\downarrow),
\end{equation}
while edge $b$ has the opposite helicity,
\begin{equation}
(+k,\downarrow),\qquad (-k,\uparrow).
\end{equation}
Each edge pair is treated as one effective Josephson
channel with nonnegative weight $W_a$ or $W_b$.
The magnetic flux entering the model is the flux
through the area $A$ enclosed between the two edge pairs.

The total Josephson current is
\begin{equation}
I(\varphi,B)=W_a F(\varphi+\delta_a)
+W_b F(\varphi+\delta_b),
\end{equation}
where $F(\varphi)$ is the common dimensionless,
odd, $2\pi$-periodic intrinsic CPR of the two edge
pairs, $\varphi$ is the superconducting phase difference,
and $\delta_{a,b}$ are field-induced phase shifts.
We assume that the magnetic field enters only through
these phase shifts, neglecting inductive screening and
current-induced phase shifts.

The positive and negative critical-current magnitudes
are defined as
\begin{equation}
I_c^+(B)=\max_{\varphi}I(\varphi,B),
\qquad
I_c^-(B)=-\min_{\varphi}I(\varphi,B).
\end{equation}

A magnetic field generates two distinct contributions to
the phase shifts. The first is a Zeeman contribution
$\phi_Z$, which has opposite signs for the two
opposite-helicity edge pairs and can remain finite even
when they enclose no area~\cite{Dolcini}.
The second is a relative orbital Aharonov--Bohm phase
between the two edge pairs~\cite{Tchakhov2015},
\begin{equation}
\phi_{AB}
=
\frac{2\pi\mathbf{B}\cdot\mathbf{A}}{\Phi_0},
\qquad
\Phi_0=\frac{h}{2e},
\end{equation}
where $\mathbf{A}$ is the enclosed area vector.

Using a symmetric phase convention, the total phase
shifts are therefore
\begin{equation}
\delta_a=\phi_Z+\frac{\phi_{AB}}{2},
\qquad
\delta_b=-\phi_Z-\frac{\phi_{AB}}{2}.
\end{equation}
\subsubsection{Case 1a: Zeeman phase only}

We consider equal edge weights, $W_a=W_b=W>0$.
Suppose first that the two edge pairs enclose no area,

\begin{equation}
A=0.
\end{equation}

Then

\begin{equation}
\phi_{AB}=0,
\end{equation}

and the only field-induced phase shift is Zeeman:

\begin{equation}
\delta_a=\phi_Z,
\qquad
\delta_b=-\phi_Z.
\end{equation}

The Josephson current is therefore

\begin{equation}
I(\varphi,B)
=
W F(\varphi+\phi_Z)
+
W F(\varphi-\phi_Z).
\end{equation}

Using the oddness of the intrinsic CPR,

\begin{equation}
F(-\varphi)=-F(\varphi),
\end{equation}

then

\begin{equation}
I(-\varphi,B)=-I(\varphi,B).
\end{equation}

Therefore

\begin{equation}
I_c^+(B)=I_c^-(B).
\end{equation}

Thus, for equally weighted opposite-helicity edge pairs with identical intrinsic CPRs, opposite Zeeman-induced phase shifts cannot produce a Josephson diode effect, regardless of the presence of higher harmonics in the CPR.

\subsubsection{Case 1b: Zeeman and orbital phase shifts}

Keeping $W_a=W_b=W$, we now consider a finite
area enclosed between the two edge pairs,

\begin{equation}
A\neq0.
\end{equation}

The resulting relative Aharonov--Bohm phase is
\begin{equation}
\phi_{AB}
=
\frac{2\pi\mathbf{B}\cdot\mathbf{A}}{\Phi_0}.
\end{equation}

The total phase shifts become
\begin{equation}
\delta_a=\phi_Z+\frac{\phi_{AB}}{2},
\qquad
\delta_b=-\phi_Z-\frac{\phi_{AB}}{2}.
\end{equation}

The current is therefore

\begin{equation}
I(\varphi,B)
=
W F(\varphi+\delta)
+
W F(\varphi-\delta),
\end{equation}

where

\begin{equation}
\delta=\phi_Z+\frac{\phi_{AB}}{2}.
\end{equation}

Again, if $F$ is odd,

\begin{equation}
I(-\varphi,B)=-I(\varphi,B),
\end{equation}

so that

\begin{equation}
I_c^+(B)=I_c^-(B).
\end{equation}

Thus, neither Zeeman nor orbital phase shifts can generate nonreciprocity when the two edge pairs contribute equally and have identical intrinsic CPRs, consistent with the symmetry requirements for the Josephson diode effect in supercurrent
interferometers~\cite{Souto2022PRL,Ciaccia2023PRR}.

\subsubsection{Case 2: unequal weights with sinusoidal CPR}

Now suppose both edge pairs contribute with unequal
weights,
\begin{equation}
W_a,W_b>0,\qquad W_a\neq W_b,
\end{equation}
and take
\begin{equation}
F(\varphi)=\sin\varphi.
\end{equation}

Then
\begin{equation}
I(\varphi,B)
=
(W_a+W_b)\cos\delta\,\sin\varphi
+
(W_a-W_b)\sin\delta\,\cos\varphi.
\end{equation}

This can be rewritten as
\begin{equation}
I(\varphi,B)
=
I_0\sin(\varphi+\varphi_0),
\end{equation}
with
\begin{equation}
I_0
=
\sqrt{
\big[(W_a+W_b)\cos\delta\big]^2
+
\big[(W_a-W_b)\sin\delta\big]^2
}.
\end{equation}

The phase shift $\varphi_0$ is determined by
\begin{equation}
\varphi_0=\operatorname{atan2}\left[
(W_a-W_b)\sin\delta,\,
(W_a+W_b)\cos\delta
\right].
\end{equation}

Therefore
\begin{equation}
I_c^+(B)=I_c^-(B).
\end{equation}

Thus, unequal edge weights and a finite relative phase shift can generate an anomalous Josephson phase $\varphi_0$~\cite{Budzin2008PRL}, but cannot produce a Josephson diode
effect when the intrinsic CPRs are purely
sinusoidal~\cite{Fominov2022}.

\subsubsection{Case 3: unequal weights with nonsinusoidal CPR}

We now consider unequal, nonzero edge weights and an intrinsic CPR containing a second harmonic, motivated by models of the Josephson diode effect in
supercurrent interferometers~\cite{Souto2022PRL,Fominov2022},
\begin{equation}
F(\varphi)
=
\sin\varphi+r\sin2\varphi,
\end{equation}
with $r\neq0$.

Then
\begin{equation}
\begin{aligned}
I(\varphi,B)
=
 W_a&
\left[
\sin(\varphi+\delta)
+
r\sin2(\varphi+\delta)
\right] \\
&+
W_b
\left[
\sin(\varphi-\delta)
+
r\sin2(\varphi-\delta)
\right].
\end{aligned}
\end{equation}

Introducing
\begin{equation}
a_1=(W_a+W_b)\cos\delta,
\qquad
b_1=(W_a-W_b)\sin\delta,
\end{equation}
the first harmonic can be written as $R\sin x$, where
$x=\varphi+\varphi_0$ and
\begin{equation}
R=\sqrt{a_1^2+b_1^2},
\qquad
\cos\varphi_0=\frac{a_1}{R},
\qquad
\sin\varphi_0=\frac{b_1}{R}.
\end{equation}

After this phase shift, the CPR becomes
\begin{equation}
I(x)=R\sin x+P\sin2x+Q\cos2x,
\end{equation}
where
\begin{align}
P={}&r(W_a+W_b)\cos(2\delta)\cos(2\varphi_0)
\nonumber\\
&+r(W_a-W_b)\sin(2\delta)\sin(2\varphi_0),
\\
Q={}&\frac{8rW_aW_b(W_a-W_b)
\sin^3\delta\cos\delta}{R^2}.
\end{align}

When the second harmonic is small compared with the
first, $\sqrt{P^2+Q^2}\ll R$, the critical currents
are, to leading order,
\begin{equation}
I_c^+\sim R-Q,
\qquad
I_c^-\sim R+Q,
\end{equation}
so that
\begin{equation}
I_c^+-I_c^-\sim-2Q.
\end{equation}

The diode effect thus requires $Q\neq0$. Within this
two-harmonic model, the conditions for nonreciprocity
in the perturbative regime are therefore
\begin{equation}
r\neq0,\qquad
W_aW_b\neq0,\qquad
W_a\neq W_b,
\end{equation}
and
\begin{equation}
\delta=\phi_Z+\frac{\phi_{AB}}{2}
\notin\frac{\pi}{2}\mathbb{Z}.
\end{equation}
The relative phase shift $2\delta$ can have both Zeeman and orbital contributions. 
In particular, nonreciprocity
can occur for $\phi_{AB}=0$, provided that
$\phi_Z\notin\frac{\pi}{2}\mathbb{Z}$ and the conditions on $r$, $W_a$, and $W_b$ are satisfied.

\subsubsection{Case 4: only one edge pair contacted}

If only edge $a$ contributes,
\begin{equation}
W_a>0,\qquad W_b=0,
\end{equation}
the total current reduces to
\begin{equation}
I(\varphi,B)=W_aF(\varphi+\delta).
\end{equation}
Since $F(\varphi)$ is odd,
\begin{equation}
\max_{\varphi}F(\varphi)
=
-\min_{\varphi}F(\varphi).
\end{equation}
A phase translation leaves the extrema unchanged, so that
\begin{equation}
I_c^+(B)=I_c^-(B).
\end{equation}
Thus, within the phase-shift approximation, a single helical edge pair does not exhibit a Josephson diode effect, even in the presence of a Zeeman-induced phase shift~\cite{Dolcini}.

\subsubsection*{Summary}
Within the present two-helical-edge-pair model,
nonreciprocity requires two nonvanishing and unequal
edge contributions, a relative phase shift, and an
intrinsic CPR containing more than one Fourier harmonic.
For the two-harmonic CPR considered in Case 3, the
conditions for nonreciprocity in the perturbative
regime are
\begin{equation}
W_a,W_b>0,\qquad
W_a\neq W_b,\qquad
r\neq0,\qquad
\delta\notin\frac{\pi}{2}\mathbb{Z}.
\end{equation}
\subsubsection{Inversion symmetry}

Spatial inversion of the junction exchanges the two
helical edge pairs and the two superconducting reservoirs,
\begin{equation}
\mathcal I:\qquad
a\leftrightarrow b,\qquad
L\leftrightarrow R,\qquad
\varphi\rightarrow-\varphi.
\end{equation}
Since the magnetic field is an axial vector, it is
invariant under spatial inversion. Inversion symmetry of the junction, including the
superconducting contacts, therefor imposes
\begin{equation}
I(\varphi,B)=-I(-\varphi,B),
\end{equation}
which implies
\begin{equation}
I_c^+(B)=I_c^-(B).
\end{equation}

Within the present model,
\begin{equation}
I(\varphi,B)=W_aF(\varphi+\delta)
+W_bF(\varphi-\delta),
\label{eq:Iinv}
\end{equation}
inversion symmetry requires $W_a=W_b$, and the system
reduces to Case 1. The cancellation between equivalent
opposite-helicity edge contributions has also been
obtained in microscopic models of quantum spin Hall
Josephson junctions~\cite{Scharf2024PRB}.

Inversion breaking permits $W_a\neq W_b$ but does not
necessarily imply it. Furthermore, as shown in Cases
2--4, unequal edge weights alone are insufficient to
produce nonreciprocity.

Under time reversal, $\varphi\rightarrow-\varphi$ and $B\rightarrow-B$. Since $\delta(-B)=-\delta(B)$, the CPR satisfies
\begin{equation}
I(\varphi,B)=-I(-\varphi,-B),
\end{equation}
which implies
\begin{equation}
I_c^+(B)=I_c^-(-B).
\end{equation}
Breaking both inversion and time-reversal symmetry
is therefore necessary but not sufficient for
nonreciprocal Josephson critical
currents~\cite{Davydova2022SciAdv,Souto2022PRL}.

\subsection{Self-consistent CPR of a single helical Andreev state}
 We first discuss how the CPR of a single helical state $S_1(\varphi)$ is modified by the current-induced spin polarization of the junction due to the Edelstein effect.
 This spin polarization induced by a current $I$ is expected to be $M_\alpha(I) = \alpha\mu_B I/I_0$ , with $I_0 =e v_F/L$ being the maximum supercurrent carried by a single ballistic helical state. Here $\alpha$ is a positive numerical coefficient equal to 1 for perfectly polarized Andreev states. Smaller values of $\alpha$ can be expected for hinge states not well-separated from their counterpropagating partners on the scale of the superconducting coherence length .
 This spin polarization is expected to shift the applied phase $\varphi$ by $\varphi_{eff} (I)= \alpha g_{eff}\B_{eff} (I) \mu_B L/ v_F\hbar$ , where $\B_{eff}$ is the equivalent Zeeman field which would result from the same spin polarization $M_\alpha(I)$, leading to $ \varphi_{eff}=\alpha \pi I/I_0$, yielding:
 
\begin{equation} 
I_{\alpha} (\varphi)/I_0 = Saw(\varphi+\varphi_{eff} ) =Saw(\varphi_{tot}), \label{eq:Ialpha}
\end{equation}

 with $\varphi_{tot} = \varphi + \alpha\pi Saw(\varphi_{tot}) $. In Eq.~\eqref{eq:Ialpha}, $Saw(\varphi)$ is the $2\pi$ periodic saw tooth function: $Saw(x)= Mod [x + 1, 2] - 1$ where $x= \varphi/\pi$ describing the CPR of a single 1D ballistic SNS Josephson junction whose length is longer than the superconducting coherence length.
 
\begin{figure}[t]
 \includegraphics [width=0.5 \textwidth]{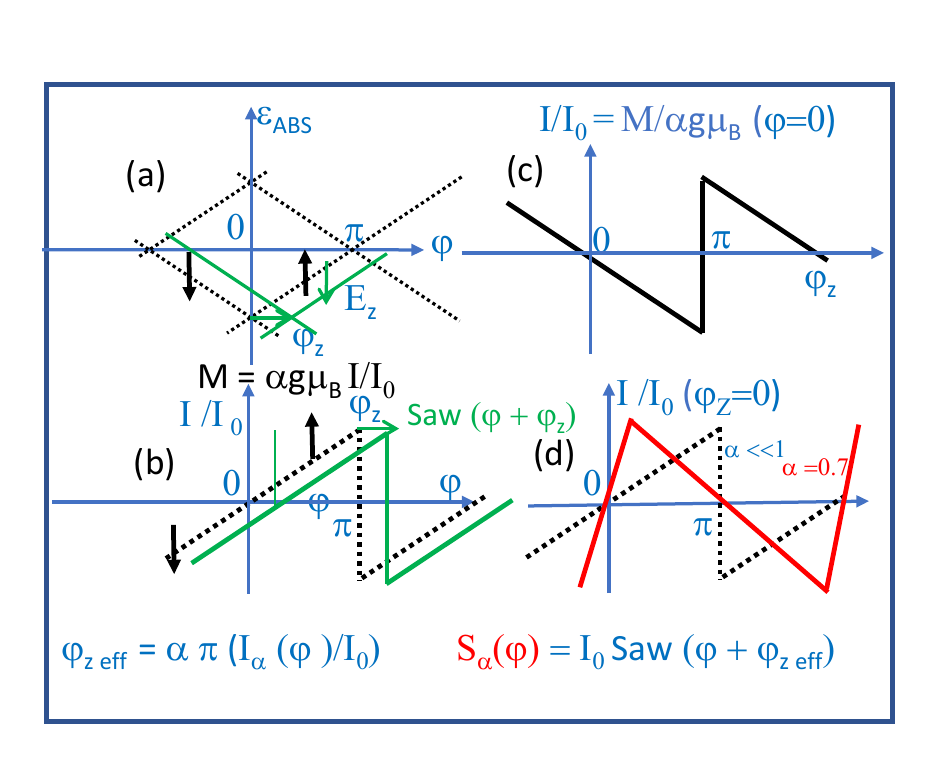}    
    \caption{ \label{i_alpha} 
 {\bf Distortion of the CPR of a single helical junction induced by the Edelstein effect:} {\bf (a)} Schematic representation of the spin-polarized Andreev levels for a helical junction, including
 the orientation of their spin polarization ($s_Z =\pm\alpha)$. In the presence of a Zeeman field $B$, the Andreev levels are shifted by the Zeeman energy $E_Z=-g_{eff}\mu_B s_Z B $ (green curves), leading to a phase shift $\varphi_Z = - E_Z / E_{Th}$ of the CPR $I(\varphi)$ shown in {\bf (b)}, where the black dotted line denotes $\varphi_Z=0$ and the solid green line denotes finite $\varphi_Z$.
 {\bf (c)} Josephson current through the junction and spin polarization function of $\varphi_Z$ at $\varphi=0$.
 {\bf (d)} In the absence of the Zeeman field, current-induced spin polarization of the junction gives rise to a phase shift of the CPR equal to $\varphi_{Z eff}$ which can change the skewing of the CPR for $\alpha >0.5$. }
\end{figure}

 This current-induced phase shift gives rise to an additional increase in current with $\varphi$ close to $\varphi=0$ (see Fig.~\ref{i_alpha}) which for $\alpha >0.5$ can result in the skewness of the original sawtooth function $Saw(\varphi)$ becoming reversed. In other words, the induced spin polarization has an effect similar to that of a negative inductance in series with the helical channel.

The $\alpha = 1$ limit, corresponding to a fully polarized
helical channel in the effective 1D model, leads to the
following phase dependence of $I_1$ (obtained by plotting $Saw$ as a function of $\varphi= \varphi_{tot}-\pi Saw(\varphi_{tot})$):
 
\begin{equation}
I_1(\varphi) = Saw_1 (\varphi) =-Saw (\varphi + \pi ).
\label{saw1}
\end{equation}

\begin{figure}[t]
\includegraphics [width=0.3 \textwidth]{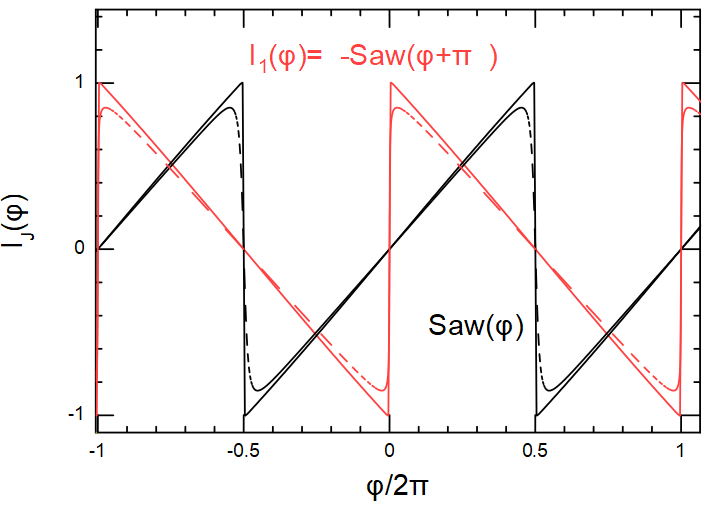} 
 \caption{ \label{Cayssol}{ \bf Phase dependence of the functions $Saw$ and $I_1$:} Dashed lines indicate thermal rounded saw-tooth functions (T= $0.1 \hbar v_F/L$), solid lines indicate the zero-temperature limits of the $Saw$ and $I_1$ functions.}
\end{figure}

 One finds that $I_1$ is reversed and shifted by $\pi$ compared to the $Saw$ function as shown in Fig.~\ref{Cayssol}.
 We present data both at zero temperature, and at finite temperature where the sawtooth shape becomes slightly rounded.

\subsection {Magnetic Field Interference Effects Generated by Edge States in Long Helical Junctions}
\subsubsection{Basic model}

\begin{figure}[t]
 \includegraphics [width=0.4 \textwidth]{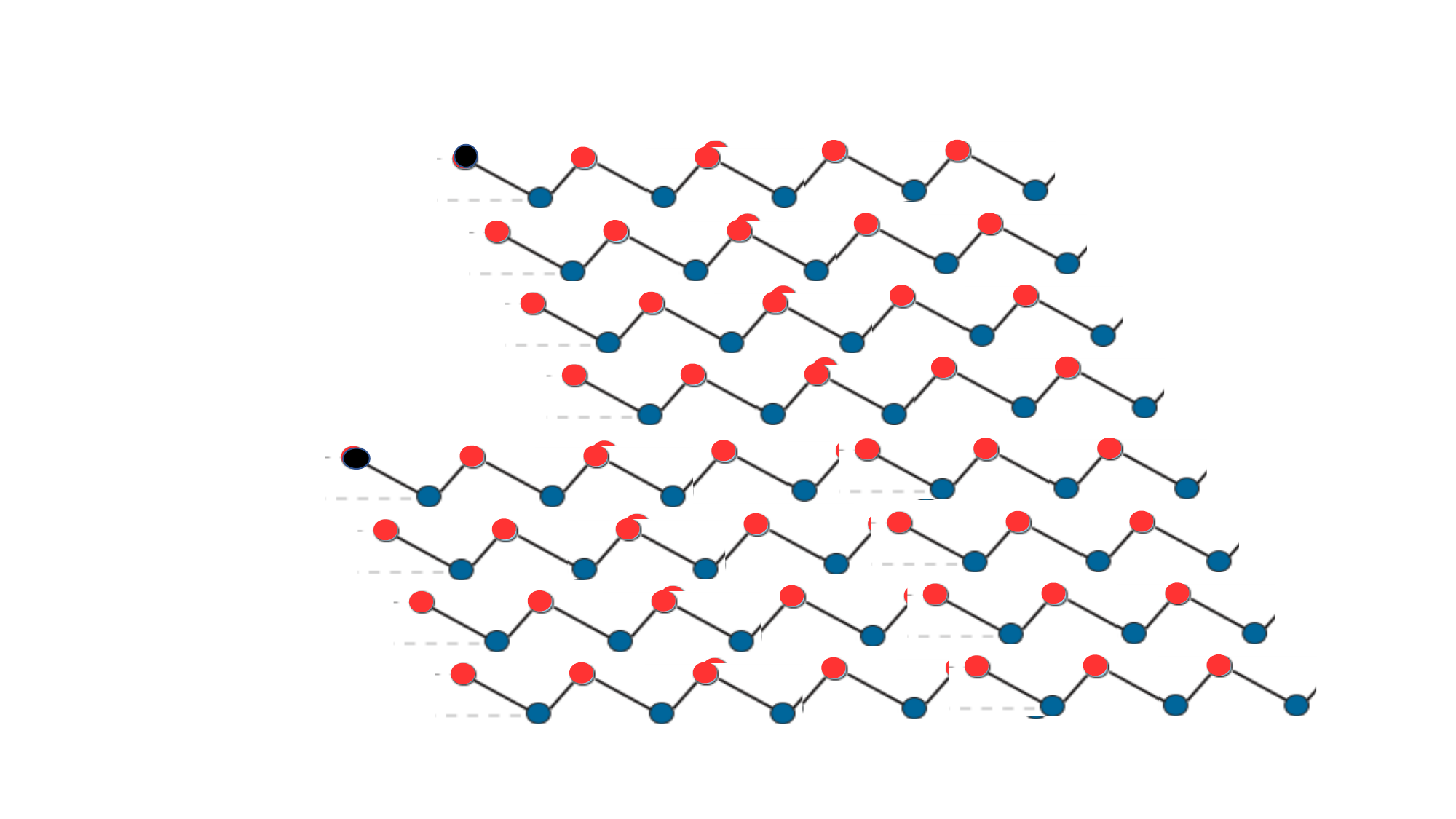}    
  \caption{\label{sketch_sample} {\bf Schematic representation of the section of a multi-step Bi nanowire with a [111] facet.} Conducting hinge states (black spots) are located along steps with acute (30$^\circ$) angles.}
\end{figure}

We now consider a quasi-1D single crystal wire or ribbon made from a second order topological insulator connected to massive superconducting ($s$-wave) electrodes. We assume the existence of a large number of crystalline steps along the wire, randomly distributed, and that the Josephson current is exclusively carried by infinitely narrow 1D helical edge states along those steps see \cite{hu2026bibr} who propose a similar schematic picture for step edged in BiBr crystals . We assume that some of the edge states constitute $N_p$ pairs of opposite helicities strongly coupled to each other (separated by a distance less than the superconducting coherence length $\xi_S$, which is much larger than the spin-orbit length $L_{SO}$). It is reasonable to assume that a non-negligible number $N_1 = N^+-N^-$ of these edge states with a given helicity (defined as the sign of the spin expectation value, which is correlated with the propagation direction, see Eq.~\eqref{eq:helicitydef}) are connected to the superconducting electrodes without their opposite-helicity counterparts. This situation is expected along steps of the Bi $[111]$ surface where conducting helical states are expected only along outer step edges, and more generally in higher-order topological insulators where two corresponding states of opposite helicity are not on the same side of the crystal~\cite{Sekine2022}, see Fig. \ref{sketch_sample}.

The aim of the following calculation is to derive the field dependence of the critical Josephson current $I_c$ of the wire. $I_c$ is calculated by maximizing the phase dependent Josephson current $I_J(\varphi)$, where $\varphi$ is the phase difference between the superconducting reservoirs. 
Helical states are characterized by the orientation of their spin-orbit field and their effective $g$-factor, which can differ from state to state. The phase-dependent Josephson current resulting from all edge state contributions can be written as:
\begin{equation} 
I_J(\varphi) = I_p (\varphi)+ I_1(\varphi)
\label{IJ},
\end{equation}
where $I_p$ and $I_1$ are the paired and single helical states contributions, labeled $n_p$ and $n_1$, respectively:

\begin{equation} 
I_p(\varphi) =\sum_{n_p} i_{n_p} \left( Saw( \varphi + \varphi_{n_p}(B)\right) + \left( Saw( \varphi -\varphi_{n_p}(B)\right)
\label{IJp}
\end{equation}
\begin{equation} 
I_1(\varphi) =\sum_{n_1} i_{n1} \left( Saw_1( \varphi + h(n_1)\varphi_{n1}(B)\right) 
\label{IJ1}
\end{equation}
In Eqs.~\eqref{IJp}, \eqref{IJ1}, The applied magnetic field enters via the phases $\varphi_{np}(B)$ and $\varphi_{n1}(B)$. These phases have two contributions coming from $\varphi_{orb}$ and $\varphi_Z$, the orbital and Zeeman phases acquired along the ballistic edges of length $L$. We introduce parameters $i_{n_p}$, the amplitude of the Josephson current carried by one of the pair $n_p$ which combines two helical states with opposite helicities, identical Josephson current, amplitude and phase. Similarly $i_{n_1}$ is the amplitude of the Josephson current carried by the single edge state $n_1$ with helicity $h(n_1)$.

\begin{figure}[t]
 \includegraphics [width=0.3 \textwidth]{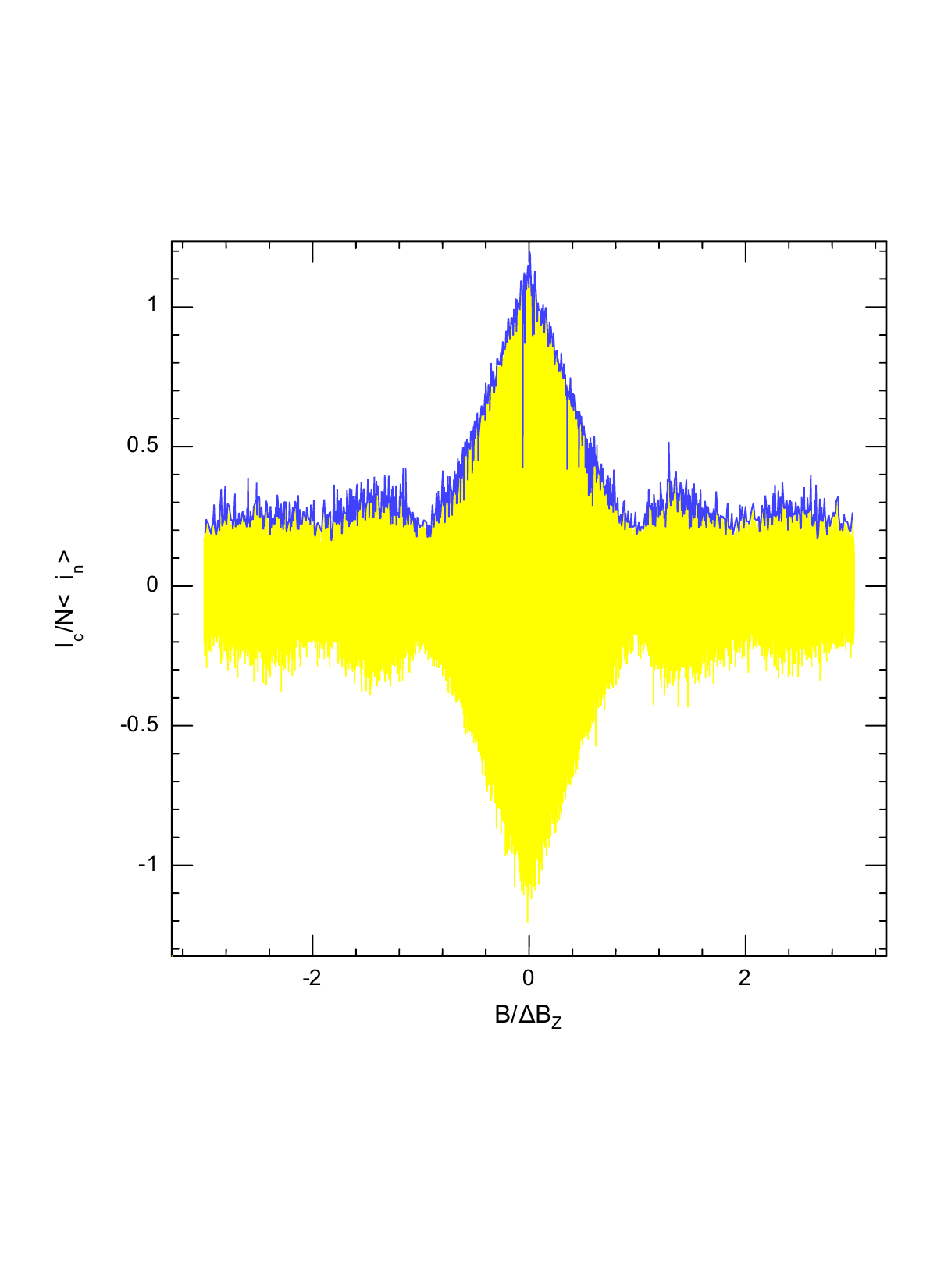}        
  \caption{\label{sawhelisym}{\bf Field dependence of critical current in units of $ \phi_Z= B/\Delta B_Z$ of a junction with a large number of paired opposite- helicity channels with identical transmission and Zeeman phases ($N_1=0$).} Field dependence of the Josephson current in a fictitious ac SQUID closed by a wire with 100 paired channels with random $i_{np}$ amplitudes of variance 1. These paired channels are endowed with random Zeeman phases of standard deviation $\Delta _{\varphi Z} =300 \varphi_{AB} $, where $\varphi_{AB}$ is the Aharonov Bohm phase in the superconducting ring.
  The rapid SQUID oscillations are not resolved on this graph. The critical current, shown in blue, can be extracted from the envelope of the SQUID oscillations.}
\end{figure}

In the following we mostly focus on the Zeeman component $\varphi_Z$, neglecting the effect of $\varphi_{orb}$.

\begin{equation}
\varphi_n (B) = \frac{2\pi g_{eff} \mu_B B_Z h_n\cos(\theta_{n})}{E_{Th,n}}.
\label{eqphiZ}
\end{equation}
$h(n)=\pm1$ is the helicity of the $n$th Josephson junction. $\theta_{n}$ is the average angle between the spin-orbit field of the helical state $n$ and the applied magnetic field.

We assume that the Zeeman phase is a random quantity proportional to the magnetic field, with a flat distribution characterized by a standard deviation $\Delta_{ \varphi_Z}$ of the order of the modulus of its average $|\varphi_n (B)| $.
We also define the typical Zeeman field scale $\Delta B_Z= E_{Th}/g_{eff} \mu_B $, which corresponds to the experimental quantity $B_c$ introduced in section 3. The field dependence of the critical current $I_c (B) $ (see equations\ref{IJ},\ref{IJp},\ref{IJ1}) is then simply calculated from the maximum of $I_J(\varphi)$ shown in Fig.1 showing the ac SQUID oscillations of the junction inserted in a fictitious large superconducting loop (of area $S$) whose period in magnetic field $B_{AB} = \varphi_0 /S$ is very small compared to $B_Z$.

We first neglect the contribution of the $N_1$ unpaired states. 
We obtain a triangular Fraunhoffer-like pattern with oscillations of period $ \Delta_{ B_Z}$. This pattern is even in magnetic field. The oscillations are buried into the noise at large field leading to a residual critical current of the order of $2\sqrt{N_p}<i_p>$. 
We now consider the contribution of the unpaired helical states. We first neglect the modification of their CPR by the Edelstein effect. Assuming a random $\pm 1$ distribution of helicities, $h(n_1)$, therefore keeping on average the global spatial inversion symmetry of the system (for $N_1>>1$ ) , does not affect the global field symmetry of the critical current (see Fig.6 in the main part of the paper). We find instead that assuming a larger number $N_+$ of helical states; with one sign of helicity $N_- $compared to the other $N_+$, gives rise to an important field asymmetry $\eta(\bf{B})$ which can reach 0.2, see Fig.6 in the main text. The critical current is still maximum at zero field as shown in Fig.~\eqref{Simudiode}.

We find a different situation when considering the modification of the CPR of each 1D channel due to the current induced magnetisation by SOC as shown in previous section. We have shown above that $Saw_1(\varphi)$ , the CPR on a single 1D helical state, is possibly different from $Saw $ due to the current induced spin polarization of the junction due to the Edelstein effect \cite{Edelstein,Dyakonov}. In this model, the excess number of one helicity compared to the other is at the origin of the field asymmetry of $I_c(B)$, and also gives rise to the non zero field maximum in $I_c(B)$.

\begin{figure}[t]
\includegraphics [width=0.4 \textwidth]{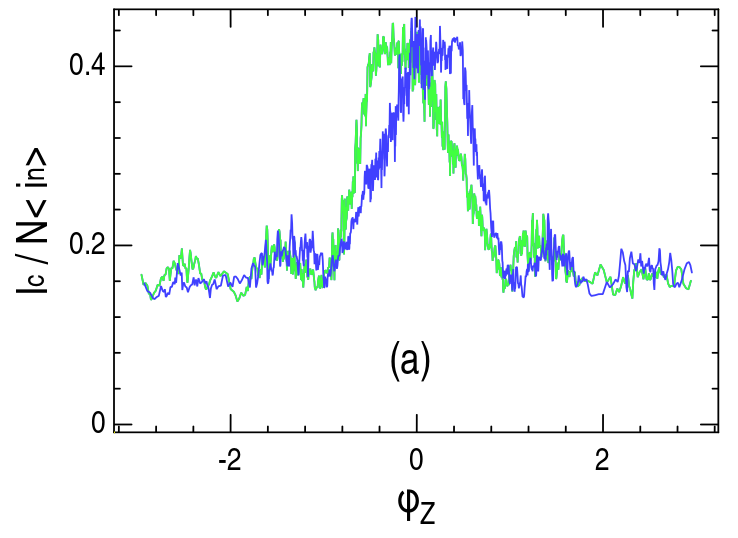} 
\includegraphics [width=0.4 \textwidth]{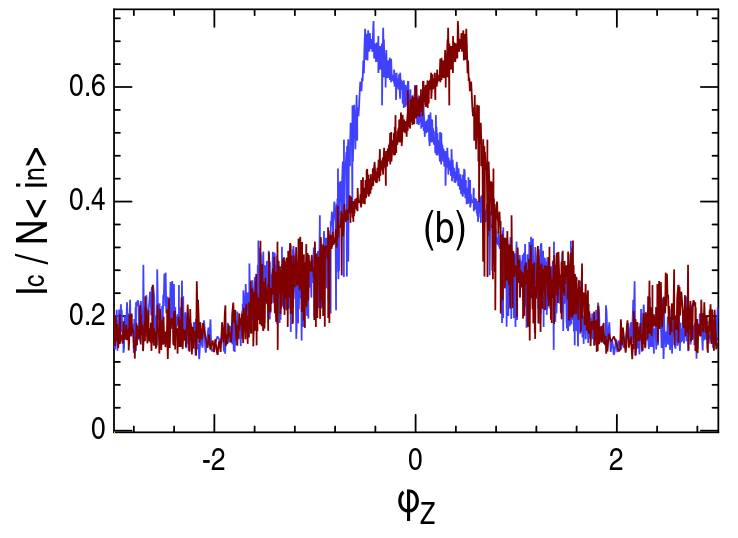} 
  \caption{\label{ JJdiode}{\bf\ Field dependence of the critical current considering the modification of the CPR of unbalanced helical states by the Edelstein effect.} The Zeeman magnetic field is in units of the Zeeman phase $\varphi_Z= 2\pi B_Z/\Delta B_Z$. $N_1$ and $N_p$, the numbers of unpaired and paired channels are $N_1 = N_p= 30$ in (a) and $N_1 =2N_p= 100$ in (b). $i_{np}$, $i_{n1}$ are random variables of amplitudes of variance equal to 1. The CPR of the unpaired states is taken equal to $Saw_1$ \ref{saw1}. 
 The critical current in blue is the critical current for a positive bias. The red (green) curve is the critical current for a negative bias, illustrating the Josephson diode effect. For these parameters, the maximum of the critical current is obtained for a Zeeman phase of the order of its standard deviation.}
\end{figure}

\subsubsection{Possible Refinements of the Model}
 \begin{figure}[t]
 \includegraphics [width=0.4\textwidth]{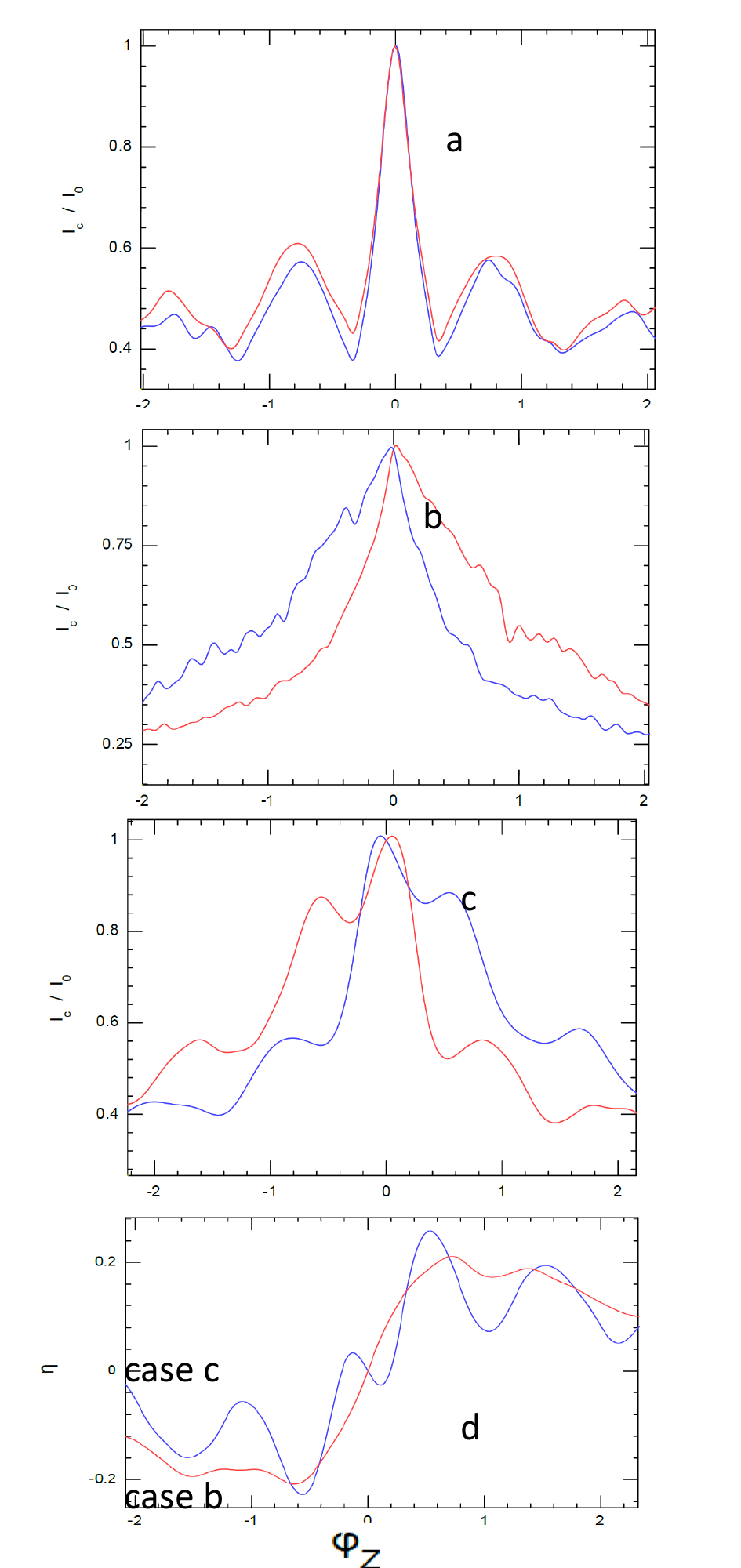} 
  \caption{{\bf Field dependence of the critical current for $\phi_n = 1/i_n$ for all helical channels} We take the following parameters: (a) All states are paired $N_p =30$, $N_1 =0$ with opposite helicities with $i_n =t_n$ randomly distributed between 0.1 and 1 and phases $\varphi_n= \varphi_Z / t_n$ identical for the two pair members. (b) $N_p =0$, $N_1 =60$ with all states having the same helicity, and $i_n$ randomly distributed between 0.3 and 1 for all the hinges and phases $\varphi_n= \varphi_Z / t_n$. (c) $N_p=30$, $N_1=60$ with the same distributions of $i_n$ and $\varphi_n$ used in (a) and (b) the $N_1$ unbalanced helical channels are endowed with the modified sawtooth CPR modified by the Edelstein effect with $\alpha =1$ see expression \ref{saw1} . For the cases (a), and (c) the Saw function is rounded with an effective temperature $T=E_{Th}/ k_B$, in order to model a partial suppression of the topological protection for the $N_p$ paired states \ref{tdes}. In (d) the diode efficiency coefficient is shown for cases (b) and (c). }\label{tdes}
\end{figure}
\begin{figure}[t]
 \includegraphics [width=0.4 \textwidth]{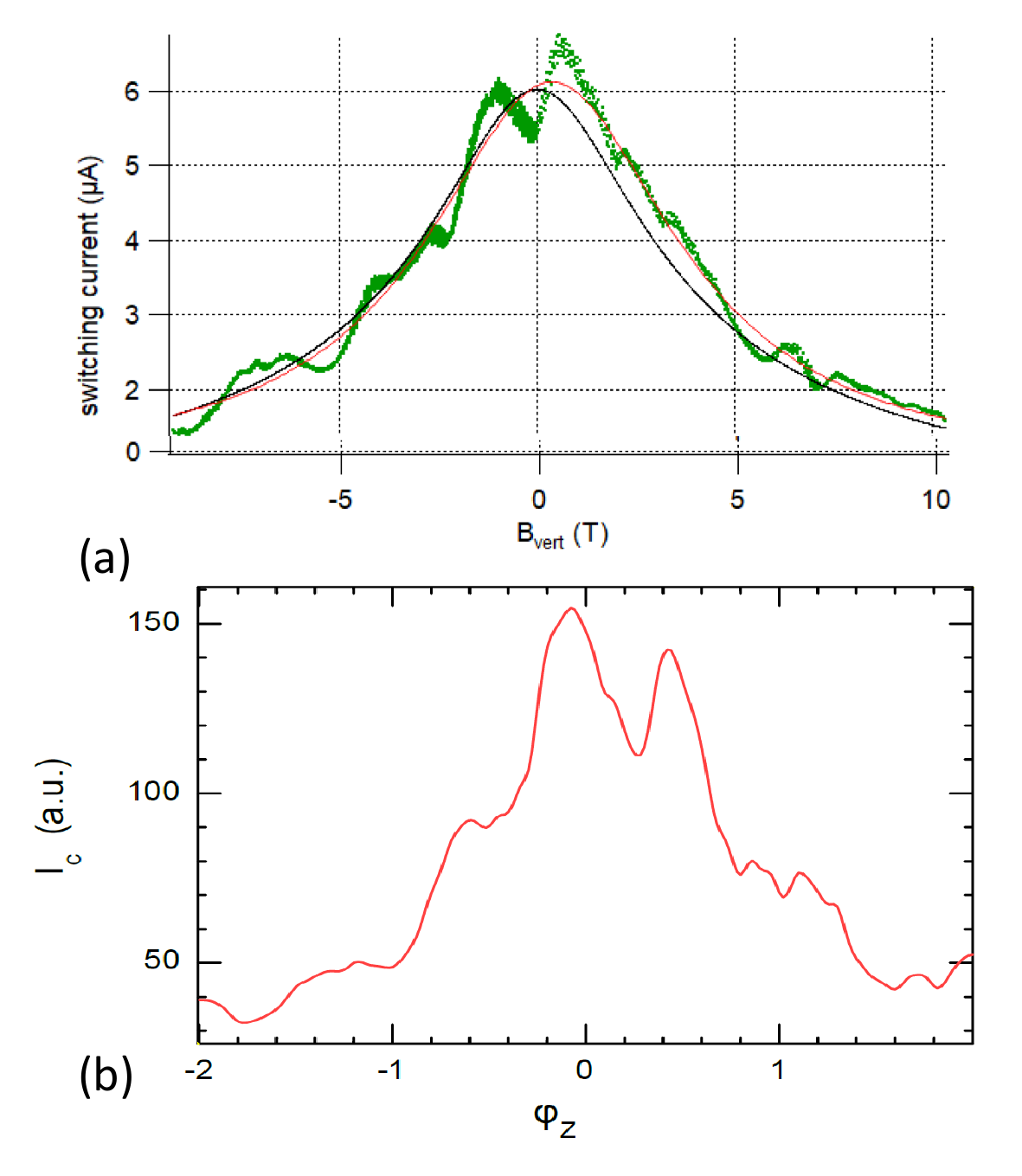} 
  \caption{ {(a) Non-monotonic field dependence of the critical current measured in a Bi nanowire Josepshson-junction. It exhibits a sriking similarity with the data shown in (b). (b) Data obtained with Eqs. (\ref{IJ}), (\ref{IJp}) and (\ref{IJ1}) taking $N_p= 100$, $N_1= 200$ (with CPR equal to $Saw_1$ modified by the Edelstein effect as above) and a random distribution of $t_n$ between 0.5 and 1 for all the hinges. \label{Bi12wire} }}
\end{figure}

So far we have neglected the correlations between the random variables $i_n$ and $\varphi_n$ in Eqs.\ref{IJp} and \ref{IJ1}. However our experimental results show that all the hinge states experience on average a spin orbit-field with the same orientation, and also probably the same values of $g$ factors. The disorder in $\phi_n$ is therefore mostly related to the random distribution of the transmissions at the NS interface $t_n$.
When the correlations between $i_n$ and $\varphi_n$ are taken into account we obtained different $I_c(B)$ variations (see Fig. \ref{tdes}) than the one shown in the main text (Fig. 6): that is, more pronounced field oscillations for the contribution of pairs. The sharpness of these oscillations depends on the amplitude of disorder, on $i_n$ as well as the damping of the sawtooth harmonics.
The Edelstein effect shifts the field maximum to smaller values compared to what is observed in the main text Fig.~\ref{Simudiode}. Playing with parameters, it is possible to reproduce nearly all the experimental shapes \cite{Bernard_thesis} we observed in Fig. \ref{tdes} as an example. On the other hand it is interesting that the general field dependence of the parameter $\eta$ does not depend on the detail of these parameters, reaching a maximum value of 20 to 25$\%$.

\clearpage

\IfFileExists{refs.bib}{\bibliography{refs}}{%

@article{Bard_Gerber2027,
  title = {To be published},
  author = { Bard, Matthieu and Gerber, Eli and Bernard, Alexandre and  Kasumov, Alik and  Kasumov,Y. A. and  Volkov, D. and Fortuna,Franck and  Ferrier, Meydi and 
 Deblock,R. and Brisset, F. and  Finding, N. and  Patriarche, G.  and Wieder, Benjamin J. and Guéron, S. and  Bouchiat, H.},
  journal = {},
  volume = {},
  issue = {},
  pages = {},
  numpages = {},
  year = {},
  month = {}, 
  doi = {},
  url = {}
}

@article{Chiodi,
  title = {Geometry-related magnetic interference patterns in long $SNS$ Josephson junctions},
  author = {Chiodi, F. and Ferrier, M. and Gu{\'e}ron, S. and Cuevas, J. C. and Montambaux, G. and Fortuna, F. and Kasumov, A. and Bouchiat, H.},
  journal = {Phys. Rev. B},
  volume = {86},
  issue = {6},
  pages = {064510},
  numpages = {5},
  year = {2012},
  month = {Aug},
  publisher = {American Physical Society},
  doi = {10.1103/PhysRevB.86.064510},
  url = {https://link.aps.org/doi/10.1103/PhysRevB.86.064510}
}

@article{herveHingeSTM,
  title = {{``Scanning tunneling microscopy observation of the hinge states of bismuth nanocrystals''}},
  author = {Zhang, Tianzhen and Vlaic, Sergio and Pons, St\'ephane and Roditchev, Dimitri and Sheina, Valeria and David, Christophe and Rodary, Guillemin and Girard, Jean-Christophe and Aubin, Herv\'e},
  journal = {Phys. Rev. B},
  volume = {108},
  issue = {8},
  pages = {085422},
  numpages = {10},
  year = {2023},
  month = {Aug},
  publisher = {American Physical Society},
  doi = {10.1103/PhysRevB.108.085422},
  url = {https://link.aps.org/doi/10.1103/PhysRevB.108.085422}
}

@Article{AliEarlyBismuth,
author={Drozdov, Ilya K.
and Alexandradinata, A.
and Jeon, Sangjun
and Nadj-Perge, Stevan
and Ji, Huiwen
and Cava, R. J.
and Andrei Bernevig, B.
and Yazdani, Ali},
title = {{``One-dimensional topological edge states of bismuth bilayers''}},
journal={Nature Physics},
year={2014},
month={Sep},
day={01},
volume={10},
number={9},
pages={664-669},
issn={1745-2481},
doi={10.1038/nphys3048},
url={https://doi.org/10.1038/nphys3048}
}

@article{schindler2018higherordera,
author={Schindler, Frank
and Wang, Zhijun
and Vergniory, Maia G.
and Cook, Ashley M.
and Murani, Anil
and Sengupta, Shamashis
and Kasumov, Alik Yu.
and Deblock, Richard
and Jeon, Sangjun
and Drozdov, Ilya
and Bouchiat, H{\'e}l{\`e}ne
and Gu{\'e}ron, Sophie
and Yazdani, Ali
and Bernevig, B. Andrei
and Neupert, Titus},
title = {{``Higher-order topology in bismuth''}},
journal={Nature Physics},
year={2018},
month={Sep},
day={01},
volume={14},
number={9},
pages={918-924},
issn={1745-2481},
doi={10.1038/s41567-018-0224-7},
url={https://doi.org/10.1038/s41567-018-0224-7}
}

@article{Gorini,
  title = {{``{Onsager Relations in a Two-Dimensional Electron Gas with Spin-Orbit Coupling}''}},
  author = {Gorini, C. and Raimondi, R. and Schwab, P.},
  journal = {Phys. Rev. Lett.},
  volume = {109},
  issue = {24},
  pages = {246604},
  numpages = {5},
  year = {2012},
  month = {Dec},
  publisher = {American Physical Society},
  doi = {10.1103/PhysRevLett.109.246604},
  url = {https://link.aps.org/doi/10.1103/PhysRevLett.109.246604}
}

@article{hofmann2006pss,
	author = {Ph. Hofmann},
	doi = {https://doi.org/10.1016/j.progsurf.2006.03.001},
	issn = {0079-6816},
	journal = {Progress in Surface Science},
	number = {5},
	pages = {191-245},
	title = {{``The surfaces of bismuth: Structural and electronic properties''}},
	url = {https://www.sciencedirect.com/science/article/pii/S0079681606000232},
	volume = {81},
	year = {2006}}

@article{Allen1995prb,
  title = {{``Electronic structure of the semimetals $\mathrm{Bi}$ and $\mathrm{Sb}$''}},
  author = {Liu, Yi and Allen, Roland E.},
  journal = {Phys. Rev. B},
  volume = {52},
  issue = {3},
  pages = {1566--1577},
  numpages = {0},
  year = {1995},
  month = {Jul},
  publisher = {American Physical Society},
  doi = {10.1103/PhysRevB.52.1566},
  url = {https://link.aps.org/doi/10.1103/PhysRevB.52.1566}
}

@article{Riken,
  title = {{``Electrical Magnetochiral Anisotropy''}},
  author = {Rikken, G. and F\"olling, J. and Wyder, P.},
  journal = {Phys. Rev. Lett.},
  volume = {87},
  issue = {23},
  pages = {236602},
  numpages = {4},
  year = {2001},
  month = {Nov},
  publisher = {American Physical Society},
  doi = {10.1103/PhysRevLett.87.236602},
  url = {https://link.aps.org/doi/10.1103/PhysRevLett.87.236602}
}

@article{Marcus,
  title = {{``Asymmetry of Nonlinear Transport and Electron Interactions in Quantum Dots''}},
  author = {Zumb\"uhl, D. M. and Marcus, C. M. and Hanson, M. P. and Gossard, A. C.},
  journal = {Phys. Rev. Lett.},
  volume = {96},
  issue = {20},
  pages = {206802},
  numpages = {4},
  year = {2006},
  month = {May},
  publisher = {American Physical Society},
  doi = {10.1103/PhysRevLett.96.206802},
  url = {https://link.aps.org/doi/10.1103/PhysRevLett.96.206802}
}

@article{Angers,
  title = {{``Magnetic-field asymmetry of mesoscopic $\mathit{dc}$ rectification in Aharonov-Bohm rings''}},
  author = {Angers, L. and Zakka-Bajjani, E. and Deblock, R. and Gu\'eron, S. and Bouchiat, H. and Cavanna, A. and Gennser, U. and Polianski, M.},
  journal = {Phys. Rev. B},
  volume = {75},
  issue = {11},
  pages = {115309},
  numpages = {5},
  year = {2007},
  month = {Mar},
  publisher = {American Physical Society},
  doi = {10.1103/PhysRevB.75.115309},
  url = {https://link.aps.org/doi/10.1103/PhysRevB.75.115309}
}

@article{Rashba,
    title = {{``Properties of a 2D electron gas with lifted spectral degeneracy''}},
    author = {Bychkov, Yu. A. and Rashba, E. I.},
    journal = {JETP Letters},
    volume = {39},
    issue = {2},
    pages = {66},
    year = {1984},
    doi = {},
    url = {http://jetpletters.ru/ps/0/article_19121.shtml},
}

@article{Vignale,
	author = {He, Pan and Zhang, Steven S. -L. and Zhu, Dapeng and Liu, Yang and Wang, Yi and Yu, Jiawei and Vignale, Giovanni and Yang, Hyunsoo},
	date = {2018/05/01},
	doi = {10.1038/s41567-017-0039-y},
	id = {He2018},
	isbn = {1745-2481},
	journal = {Nature Physics},
	number = {5},
	pages = {495--499},
	title = {{``Bilinear magnetoelectric resistance as a probe of three-dimensional spin texture in topological surface states''}},
	url = {https://doi.org/10.1038/s41567-017-0039-y},
	volume = {14},
	year = {2018}}

@article{Guillet,
  title = {{``Observation of Large Unidirectional Rashba Magnetoresistance in $\mathrm{Ge}$(111)''}},
  author = {Guillet, T. and Zucchetti, C. and Barbedienne, Q. and Marty, A. and Isella, G. and Cagnon, L. and Vergnaud, C. and Jaffr\`es, H. and Reyren, N. and George, J.-M. and Fert, A. and Jamet, M.},
  journal = {Phys. Rev. Lett.},
  volume = {124},
  issue = {2},
  pages = {027201},
  numpages = {5},
  year = {2020},
  month = {Jan},
  publisher = {American Physical Society},
  doi = {10.1103/PhysRevLett.124.027201},
  url = {https://link.aps.org/doi/10.1103/PhysRevLett.124.027201}
}

@article{Bibes,
  title = {{Determining the Rashba parameter from the bilinear magnetoresistance response in a two-dimensional electron gas}},
  author = {Vaz, D. C. and Trier, F. and Dyrda\l{}, A. and Johansson, A. and Garcia, K. and Barth\'el\'emy, A. and Mertig, I. and Barna\ifmmode \acute{s}\else \'{s}\fi{}, J. and Fert, A. and Bibes, M.},
  journal = {Phys. Rev. Mater.},
  volume = {4},
  issue = {7},
  pages = {071001},
  numpages = {7},
  year = {2020},
  month = {Jul},
  publisher = {American Physical Society},
  doi = {10.1103/PhysRevMaterials.4.071001},
  url = {https://link.aps.org/doi/10.1103/PhysRevMaterials.4.071001}
}

@article{Sekine2022,
    author = {Sekine, Akihiko and Ohtomo, Manabu and Kawaguchi, Kenichi and Ohfuchi, Mari},
    title = {{``Emergent one-dimensional helical channel in higher-order topological insulators with step edges''}},
    journal = {Journal of Applied Physics},
    volume = {134},
    number = {16},
    pages = {165707},
    year = {2023},
    month = {10},
    issn = {0021-8979},
    doi = {10.1063/5.0165566},
    url = {https://doi.org/10.1063/5.0165566}
}

@article{Fermiarcs,
	author = {He, Pan and Hsu, Chuang-Han and Shi, Shuyuan and Cai, Kaiming and Wang, Junyong and Wang, Qisheng and Eda, Goki and Lin, Hsin and Pereira, Vitor M. and Yang, Hyunsoo},
	date = {2019/03/20},
	doi = {10.1038/s41467-019-09208-8},
	id = {He2019},
	isbn = {2041-1723},
	journal = {Nature Communications},
	number = {1},
	pages = {1290},
	title = {{``Nonlinear magnetotransport shaped by Fermi surface topology and convexity''}},
	url = {https://doi.org/10.1038/s41467-019-09208-8},
	volume = {10},
	year = {2019}}

@article{Dyakonov,
	author = {M.I. Dyakonov and V.I. Perel},
	doi = {https://doi.org/10.1016/0375-9601(71)90196-4},
	issn = {0375-9601},
	journal = {Physics Letters A},
	number = {6},
	pages = {459-460},
	title = {{``Current-induced spin orientation of electrons in semiconductors''}},
	url = {https://www.sciencedirect.com/science/article/pii/0375960171901964},
	volume = {35},
	year = {1971}}

@article{Edelstein,
	author = {V.M. Edelstein},
	doi = {https://doi.org/10.1016/0038-1098(90)90963-C},
	issn = {0038-1098},
	journal = {Solid State Communications},
	number = {3},
	pages = {233-235},
	title = {{``Spin polarization of conduction electrons induced by electric current in two-dimensional asymmetric electron systems''}},
	url = {https://www.sciencedirect.com/science/article/pii/003810989090963C},
	volume = {73},
	year = {1990}}

@inbook{Paterno,
publisher = {John Wiley `I\&' Sons, Ltd},
isbn = {9783527602780},
author = {Antonio Barone and Gianfranco Paterno},
title = {{``Physics and Applications of the Josephson Effect''}},
year = {1982},
doi = {https://doi.org/10.1002/352760278X.ch3},
url = {https://onlinelibrary.wiley.com/doi/abs/10.1002/352760278X.ch3}
}

@article{Fu,
  title = {{``Supercurrent diode effect and finite-momentum superconductors''}},
  author = {Fu, Liang and Yuan, F. Q. Noah},
  journal = {Proc. Natl. Acad. Sci.},
  volume = {119},
  issue = {15},
  year = {2022},
  month = {April},
  publisher = {American Physical Society},
  doi = {https://doi.org/10.1073/pnas.2119548119},
  url = {https://www.pnas.org/doi/full/10.1073/pnas.2119548119}
}

@article{Maschulkov2010,
  title = {{``Inverse spin Hall effect in superconductor/normal-metal/superconductor Josephson junctions''}},
  author = {Mal'shukov, A. G. and Sadjina, Severin and Brataas, Arne},
  journal = {Phys. Rev. B},
  volume = {81},
  issue = {6},
  pages = {060502},
  numpages = {4},
  year = {2010},
  month = {Feb},
  publisher = {American Physical Society},
  doi = {10.1103/PhysRevB.81.060502},
  url = {https://link.aps.org/doi/10.1103/PhysRevB.81.060502}
}

@article{Maschulkov2008,
  title = {{``Spin Hall effect in a Josephson contact''}},
  author = {Mal'shukov, A. G. and Chu, C. S.},
  journal = {Phys. Rev. B},
  volume = {78},
  issue = {10},
  pages = {104503},
  numpages = {5},
  year = {2008},
  month = {Sep},
  publisher = {American Physical Society},
  doi = {10.1103/PhysRevB.78.104503},
  url = {https://link.aps.org/doi/10.1103/PhysRevB.78.104503}
}

@article{Alicea,
	author = {Alicea, Jason},
	doi = {10.1088/0034-4885/75/7/076501},
	journal = {Reports on Progress in Physics},
	month = {jun},
	number = {7},
	pages = {076501},
	publisher = {IOP Publishing},
	title = {{``New directions in the pursuit of Majorana fermions in solid state systems''}},
	url = {https://doi.org/10.1088/0034-4885/75/7/076501},
	volume = {75},
	year = {2012}}

@article{Komnik,
	author = {Komnik, Yu. F. and Berkutov, I. B. and Andrievskii, V. V.},
	doi = {10.1063/1.1884436},
	issn = {1063-777X},
	journal = {Low Temperature Physics},
	month = {03},
	number = {3},
	pages = {326-330},
	title = {{``Spin-orbit interaction in thin bismuth films''}},
	url = {https://doi.org/10.1063/1.1884436},
	volume = {31},
	year = {2005}
    }

@article{Shabani,
	author = {Lotfizadeh, Neda and Schiela, William F. and Pekerten, Barı{\c s} and Yu, Peng and Elfeky, Bassel Heiba and Strickland, William M. and Matos-Abiague, Alex and Shabani, Javad},
	doi = {10.1038/s42005-024-01618-5},
	id = {Lotfizadeh2024},
	isbn = {2399-3650},
	journal = {Communications Physics},
	number = {1},
	pages = {120},
	title = {{``Superconducting diode effect sign change in epitaxial $\mathrm{Al}$-$\mathrm{InAs}$ Josephson junctions''}},
	url = {https://doi.org/10.1038/s42005-024-01618-5},
	volume = {7},
	year = {2024}}

@article{Zhu2018,
author = {Zhu, Zengwei and Fauqu{\'e}, Beno{\^\i}t and Behnia, Kamran and Fuseya, Yuki},
	doi = {10.1088/1361-648X/aaced7},
	journal = {Journal of Physics: Condensed Matter},
	month = {jul},
	number = {31},
	pages = {313001},
	publisher = {IOP Publishing},
	title = {{``Magnetoresistance and valley degree of freedom in bulk bismuth''}},
	url = {https://doi.org/10.1088/1361-648X/aaced7},
	volume = {30},
	year = {2018}}

@article{Du2016,
	author = {Du, Hongjian and Sun, Xia and Liu, Xiaogang and Wu, Xiaojun and Wang, Jufeng and Tian, Mingyang and Zhao, Aidi and Luo, Yi and Yang, Jinlong and Wang, Bing and Hou, J. G.},
	date = {2016/03/11},
	doi = {10.1038/ncomms10814},
	id = {Du2016},
	isbn = {2041-1723},
	journal = {Nature Communications},
	number = {1},
	pages = {10814},
	title = {{``Surface Landau levels and spin states in bismuth (111) ultrathin films''}},
	url = {https://doi.org/10.1038/ncomms10814},
	volume = {7},
	year = {2016}}

@article{Zhao2025,
title = {{``Revealing higher-order topological bulk-boundary correspondence in bismuth crystal with spin-helical hinge state loop and proximity superconductivity''}},
journal = {Science Bulletin},
volume = {70},
number = {20},
pages = {3310-3313},
year = {2025},
issn = {2095-9273},
doi = {https://doi.org/10.1016/j.scib.2025.08.047},
url = {https://www.sciencedirect.com/science/article/pii/S2095927325008783},
author = {Dongming Zhao and Yang Zhong and Tian Yuan and Haitao Wang and Tianxing Jiang and Yang Qi and Hongjun Xiang and Xingao Gong and Donglai Feng and Tong Zhang}
}

@article{Delaroca,
  title = {{``Measurement of the Current-Phase Relation of Superconducting Atomic Contacts''}},
  author = {Della Rocca, M. L. and Chauvin, M. and Huard, B. and Pothier, H. and Esteve, D. and Urbina, C.},
  journal = {Phys. Rev. Lett.},
  volume = {99},
  issue = {12},
  pages = {127005},
  numpages = {4},
  year = {2007},
  month = {Sep},
  publisher = {American Physical Society},
  doi = {10.1103/PhysRevLett.99.127005},
  url = {https://link.aps.org/doi/10.1103/PhysRevLett.99.127005}
}

@article{Maschulkov2011,
  title = {{``Spin-Hall current and spin polarization in an electrically biased $\mathrm{SNS}$ Josephson junction''}},
  author = {Mal'shukov, A. G. and Chu, C. S.},
  journal = {Phys. Rev. B},
  volume = {84},
  issue = {5},
  pages = {054520},
  numpages = {9},
  year = {2011},
  month = {Aug},
  publisher = {American Physical Society},
  doi = {10.1103/PhysRevB.84.054520},
  url = {https://link.aps.org/doi/10.1103/PhysRevB.84.054520}
}

@article{Buzdin,
  title = {{``Direct Coupling Between Magnetism and Superconducting Current in the Josephson ${\ensuremath{\varphi}}_{0}$ Junction''}},
  author = {Buzdin, A.},
  journal = {Phys. Rev. Lett.},
  volume = {101},
  issue = {10},
  pages = {107005},
  numpages = {4},
  year = {2008},
  month = {Sep},
  publisher = {American Physical Society},
  doi = {10.1103/PhysRevLett.101.107005},
  url = {https://link.aps.org/doi/10.1103/PhysRevLett.101.107005}
}

@article{Nazarov,
  title = {{``Anomalous Josephson effect induced by spin-orbit interaction and Zeeman effect in semiconductor nanowires''}},
  author = {Yokoyama, Tomohiro and Eto, Mikio and Nazarov, Yuli V.},
  journal = {Phys. Rev. B},
  volume = {89},
  issue = {19},
  pages = {195407},
  numpages = {14},
  year = {2014},
  month = {May},
  publisher = {American Physical Society},
  doi = {10.1103/PhysRevB.89.195407},
  url = {https://link.aps.org/doi/10.1103/PhysRevB.89.195407}
}

@article{Perge,
	author = {Szombati, D. B. and Nadj-Perge, S. and Car, D. and Plissard, S. R. and Bakkers, E. P. A. M. and Kouwenhoven, L. P.},
	date = {2016/06/01},
	doi = {10.1038/nphys3742},
	id = {Szombati2016},
	isbn = {1745-2481},
	journal = {Nature Physics},
	number = {6},
	pages = {568--572},
	title = {{``Josephson $\phi$0-junction in nanowire quantum dots''}},
	url = {https://doi.org/10.1038/nphys3742},
	volume = {12},
	year = {2016}}

@article{Assouline,
	author = {Assouline, Alexandre and Feuillet-Palma, Cheryl and Bergeal, Nicolas and Zhang, Tianzhen and Mottaghizadeh, Alireza and Zimmers, Alexandre and Lhuillier, Emmanuel and Eddrie, Mahmoud and Atkinson, Paola and Aprili, Marco and Aubin, Herv{\'e}},
	date = {2019/01/10},
	doi = {10.1038/s41467-018-08022-y},
	id = {Assouline2019},
	isbn = {2041-1723},
	journal = {Nature Communications},
	number = {1},
	pages = {126},
	title = {{``Spin-Orbit induced phase-shift in $\mathrm{Bi}_{2}\mathrm{Se}_{3}$ Josephson junctions''}},
	url = {https://doi.org/10.1038/s41467-018-08022-y},
	volume = {10},
	year = {2019}}

@article{Strunk,
	author = {Baumgartner, Christian and Fuchs, Lorenz and Costa, Andreas and Reinhardt, Simon and Gronin, Sergei and Gardner, Geoffrey C. and Lindemann, Tyler and Manfra, Michael J. and Faria Junior, Paulo E. and Kochan, Denis and Fabian, Jaroslav and Paradiso, Nicola and Strunk, Christoph},
	date = {2022/01/01},
	doi = {10.1038/s41565-021-01009-9},
	id = {Baumgartner2022},
	isbn = {1748-3395},
	journal = {Nature Nanotechnology},
	number = {1},
	pages = {39--44},
	title = {{``Supercurrent rectification and magnetochiral effects in symmetric Josephson junctions''}},
	url = {https://doi.org/10.1038/s41565-021-01009-9},
	volume = {17},
	year = {2022}}

@article{Dolcini,
  title = {{``Topological Josephson ${\ensuremath{\phi}}_{0}$ junctions''}},
  author = {Dolcini, Fabrizio and Houzet, Manuel and Meyer, Julia S.},
  journal = {Phys. Rev. B},
  volume = {92},
  issue = {3},
  pages = {035428},
  numpages = {7},
  year = {2015},
  month = {Jul},
  publisher = {American Physical Society},
  doi = {10.1103/PhysRevB.92.035428},
  url = {https://link.aps.org/doi/10.1103/PhysRevB.92.035428}
}

@Article{Harmonics,
	title = {{``{Evidence of $\phi_0$-Josephson junction from skewed diffraction patterns in Sn-InSb nanowires}''}},
	author={B. Zhang and Z. Li and V. Aguilar and P. Zhang and M. Pendharkar and C. Dempsey and J. S. Lee and S. D. Harrington and S. Tan and J. S. Meyer and M. Houzet and C. J. Palmstrom and S. M. Frolov},
	journal={SciPost Phys.},
	volume={18},
	pages={013},
	year={2025},
	publisher={SciPost},
	doi={10.21468/SciPostPhys.18.1.013},
	url={https://scipost.org/10.21468/SciPostPhys.18.1.013},
}

@article{bismuth_gene,
	author = {Ph. Hofmann},
	doi = {https://doi.org/10.1016/j.progsurf.2006.03.001},
	issn = {0079-6816},
	journal = {Progress in Surface Science},
	number = {5},
	pages = {191-245},
	title = {{``The surfaces of bismuth: Structural and electronic properties''}},
	url = {https://www.sciencedirect.com/science/article/pii/S0079681606000232},
	volume = {81},
	year = {2006}}

@article{Li2014,
  title = {{``Magnetic field resistant quantum interferences in Josephson junctions based on bismuth nanowires''}},
  author = {Li, Chuan and Kasumov, A. and Murani, Anil and Sengupta, Shamashis and Fortuna, F. and Napolskii, K. and Koshkodaev, D. and Tsirlina, G. and Kasumov, Y. and Khodos, I. and Deblock, R. and Ferrier, M. and Gu\'eron, S. and Bouchiat, H.},
  journal = {Phys. Rev. B},
  volume = {90},
  issue = {24},
  pages = {245427},
  numpages = {5},
  year = {2014},
  month = {Dec},
  publisher = {American Physical Society},
  doi = {10.1103/PhysRevB.90.245427},
  url = {https://link.aps.org/doi/10.1103/PhysRevB.90.245427}
}

@article{Murani2017,
	author = {Murani, Anil and Kasumov, Alik and Sengupta, Shamashis and Kasumov, Yu A. and Volkov, V. T. and Khodos, I. I. and Brisset, F. and Delagrange, Rapha{\"e}lle and Chepelianskii, Alexei and Deblock, Richard and Bouchiat, H{\'e}l{\`e}ne and Gu{\'e}ron, Sophie},
	date = {2017/07/05},
	doi = {10.1038/ncomms15941},
	id = {Murani2017},
	isbn = {2041-1723},
	journal = {Nature Communications},
	number = {1},
	pages = {15941},
	title = {{``Ballistic edge states in Bismuth nanowires revealed by SQUID interferometry''}},
	url = {https://doi.org/10.1038/ncomms15941},
	volume = {8},
	year = {2017}}

@article{Bernard2023,
	author = {Bernard, A. and Peng, Y. and Kasumov, A. and Deblock, R. and Ferrier, M. and Fortuna, F. and Volkov, V. T. and Kasumov, Yu. A. and Oreg, Y. and von Oppen, F. and Bouchiat, H. and Gu{\'e}ron, S.},
	date = {2023/03/01},
	doi = {10.1038/s41567-022-01858-8},
	id = {Bernard2023},
	isbn = {1745-2481},
	journal = {Nature Physics},
	number = {3},
	pages = {358--364},
	title = {{``Long-lived Andreev states as evidence for protected hinge modes in a bismuth nanoring Josephson junction''}},
	url = {https://doi.org/10.1038/s41567-022-01858-8},
	volume = {19},
	year = {2023}}

@article{Parkin,
	author = {Pal, Banabir and Chakraborty, Anirban and Sivakumar, Pranava K. and Davydova, Margarita and Gopi, Ajesh K. and Pandeya, Avanindra K. and Krieger, Jonas A. and Zhang, Yang and Date, Mihir and Ju, Sailong and Yuan, Noah and Schr{\"o}ter, Niels B. M. and Fu, Liang and Parkin, Stuart S. P.},
	date = {2022/10/01},
	doi = {10.1038/s41567-022-01699-5},
	id = {Pal2022},
	isbn = {1745-2481},
	journal = {Nature Physics},
	number = {10},
	pages = {1228--1233},
	title = {{``Josephson diode effect from Cooper pair momentum in a topological semimetal''}},
	url = {https://doi.org/10.1038/s41567-022-01699-5},
	volume = {18},
	year = {2022}}

@article{Kasumov,
  title = {{``Proximity effect in a superconductor-metallofullerene-superconductor molecular junction''}},
  author = {Kasumov, A. Yu. and Tsukagoshi, K. and Kawamura, M. and Kobayashi, T. and Aoyagi, Y. and Senba, K. and Kodama, T. and Nishikawa, H. and Ikemoto, I. and Kikuchi, K. and Volkov, V. T. and Kasumov, Yu. A. and Deblock, R. and Gu\'eron, S. and Bouchiat, H.},
  journal = {Phys. Rev. B},
  volume = {72},
  issue = {3},
  pages = {033414},
  numpages = {4},
  year = {2005},
  month = {Jul},
  publisher = {American Physical Society},
  doi = {10.1103/PhysRevB.72.033414},
  url = {https://link.aps.org/doi/10.1103/PhysRevB.72.033414}
}

@article{Cobden,
  title = {{``Determination of the Spin Axis in Quantum Spin Hall Insulator Candidate Monolayer $\mathrm{WT}{\mathrm{e}}_{2}$''}},
  author = {Zhao, Wenjin and Runburg, Elliott and Fei, Zaiyao and Mutch, Joshua and Malinowski, Paul and Sun, Bosong and Huang, Xiong and Pesin, Dmytro and Cui, Yong-Tao and Xu, Xiaodong and Chu, Jiun-Haw and Cobden, David H.},
  journal = {Phys. Rev. X},
  volume = {11},
  issue = {4},
  pages = {041034},
  numpages = {7},
  year = {2021},
  month = {Nov},
  publisher = {American Physical Society},
  doi = {10.1103/PhysRevX.11.041034},
  url = {https://link.aps.org/doi/10.1103/PhysRevX.11.041034}
}

@article{Fert21,
  title = {{``Spin-Momentum-Locking Inhomogeneities as a Source of Bilinear Magnetoresistance in Topological Insulators''}},
  author = {Dyrda\l{}, A. and Barna\ifmmode \acute{s}\else \'{s}\fi{}, J. and Fert, A.},
  journal = {Phys. Rev. Lett.},
  volume = {124},
  issue = {4},
  pages = {046802},
  numpages = {6},
  year = {2020},
  month = {Jan},
  publisher = {American Physical Society},
  doi = {10.1103/PhysRevLett.124.046802},
  url = {https://link.aps.org/doi/10.1103/PhysRevLett.124.046802}
}

@article{Liu2023,
  title = {{``Crystallographically dependent bilinear magnetoelectric resistance in a thin $\mathrm{WT}{\mathrm{e}}_{2}$ layer''}},
  author = {Liu, Tian and Roy, Arunesh and Hidding, Jan and Jafari, Homayoun and de Wal, Dennis K. and S\l{}awi\ifmmode \acute{n}\else \'{n}\fi{}ska, Jagoda and Guimar\~aes, Marcos H. D. and van Wees, Bart J.},
  journal = {Phys. Rev. B},
  volume = {108},
  issue = {16},
  pages = {165407},
  numpages = {8},
  year = {2023},
  month = {Oct},
  publisher = {American Physical Society},
  doi = {10.1103/PhysRevB.108.165407},
  url = {https://link.aps.org/doi/10.1103/PhysRevB.108.165407}
}

@article{Takahashi2015,
  title = {{``One-Dimensional Edge States with Giant Spin Splitting in a Bismuth Thin Film''}},
  author = {Takayama, A. and Sato, T. and Souma, S. and Oguchi, T. and Takahashi, T.},
  journal = {Phys. Rev. Lett.},
  volume = {114},
  issue = {6},
  pages = {066402},
  numpages = {5},
  year = {2015},
  month = {Feb},
  publisher = {American Physical Society},
  doi = {10.1103/PhysRevLett.114.066402},
  url = {https://link.aps.org/doi/10.1103/PhysRevLett.114.066402}
}

@article{EdelsteinN,
	author = {V.M. Edelstein},
	doi = {https://doi.org/10.1016/0038-1098(90)90963-C},
	issn = {0038-1098},
	journal = {Solid State Communications},
	number = {3},
	pages = {233-235},
	title = {{``Spin polarization of conduction electrons induced by electric current in two-dimensional asymmetric electron systems''}},
	url = {https://www.sciencedirect.com/science/article/pii/003810989090963C},
	volume = {73},
	year = {1990}}

@article{PerfettiBiARPES,
  title = {{Giant Anisotropy of Spin-Orbit Splitting at the Bismuth Surface}},
  author = {Ohtsubo, Y. and Mauchain, J. and Faure, J. and Papalazarou, E. and Marsi, M. and Le F{\`e}vre, P. and Bertran, F. and Taleb-Ibrahimi, A. and Perfetti, L.},
  journal = {Phys. Rev. Lett.},
  volume = {109},
  issue = {22},
  pages = {226404},
  numpages = {5},
  year = {2012},
  month = {Nov},
  publisher = {American Physical Society},
  doi = {10.1103/PhysRevLett.109.226404},
  url = {https://link.aps.org/doi/10.1103/PhysRevLett.109.226404}
}

@article{Takayama2011,
  title = {{``Giant Out-of-Plane Spin Component and the Asymmetry of Spin Polarization in Surface Rashba States of Bismuth Thin Film''}},
  author = {Takayama, A. and Sato, T. and Souma, S. and Takahashi, T.},
  journal = {Phys. Rev. Lett.},
  volume = {106},
  issue = {16},
  pages = {166401},
  numpages = {4},
  year = {2011},
  month = {Apr},
  publisher = {American Physical Society},
  doi = {10.1103/PhysRevLett.106.166401},
  url = {https://link.aps.org/doi/10.1103/PhysRevLett.106.166401}
}

@article{Rikken2002,
	author = {Krsti{\'c}, V. and Roth, S. and Burghard, M. and Kern, K. and Rikken, G. L. J. A.},
	doi = {10.1063/1.1523895},
	journal = {The Journal of Chemical Physics},
	month = {12},
	number = {24},
	pages = {11315-11319},
	title = {{``Magneto-chiral anisotropy in charge transport through single-walled carbon nanotubes''}},
	url = {https://doi.org/10.1063/1.1523895},
	volume = {117},
	year = {2002}
    }

@article{Rikken2019,
  title = {{``Strong electrical magnetochiral anisotropy in tellurium''}},
  author = {Rikken, G. and Avarvari, N.},
  journal = {Phys. Rev. B},
  volume = {99},
  issue = {24},
  pages = {245153},
  numpages = {4},
  year = {2019},
  month = {Jun},
  publisher = {American Physical Society},
  doi = {10.1103/PhysRevB.99.245153},
  url = {https://link.aps.org/doi/10.1103/PhysRevB.99.245153}
}

@article{Hueso2023,
Author = {Calavalle, Francesco and Suarez-Rodriguez, Manuel and Martin-Garcia,
   Beatriz and Johansson, Annika and Vaz, Diogo C. and Yang, Haozhe and
   Maznichenko, V, Igor and Ostanin, Sergey and Mateo-Alonso, Aurelio and
   Chuvilin, Andrey and Mertig, Ingrid and Gobbi, Marco and Casanova, Felix
   and Hueso, Luis E.},
title = {{``Gate-tuneable and chirality-dependent charge-to-spin conversion in
   tellurium nanowires''}},
Journal = {NATURE MATERIALS},
Year = {2022},
Volume = {21},
Number = {5},
Pages = {526+},
Month = {MAY},
DOI = {10.1038/s41563-022-01211-7},
 url = {https://doi.org/10.1038/s41563-022-01211-7}
}

@article{Balestro,
	author = {Sch{\"o}nle, Joachim and Borisov, Kiril and Klett, Robin and Dyck, Denis and Balestro, Franck and Reiss, G{\"u}nter and Wernsdorfer, Wolfgang},
	date = {2019/02/13},
	doi = {10.1038/s41598-018-38008-1},
	id = {Sch{\"o}nle2019},
	isbn = {2045-2322},
	journal = {Scientific Reports},
	number = {1},
	pages = {1987},
    title = {{``Field-Tunable $0-\pi$ -Transitions in $\mathrm{SnTe}$ Topological Crystalline Insulator SQUIDs''}},
	url = {https://doi.org/10.1038/s41598-018-38008-1},
	volume = {9},
	year = {2019}}

@article{Bernard_thesis,
  title = {{``Transport signatures of higher-order topology in bismuth nanostructures''}},
  author = {A.Bernard},
  journal = {https://theses.hal.science/tel-04165403},
  volume = {},
  issue = {},
  pages = {},
  numpages = {},
  year = {2023},
  month = {},
  publisher = {},
  doi = {},
  url = {https://theses.hal.science/tel-04165403}
}

@article{Cuevas,
  title = {{``Magnetic Interference Patterns and Vortices in Diffusive SNS Junctions''}},
  author = {Cuevas, J. C. and Bergeret, F. S.},
  journal = {Phys. Rev. Lett.},
  volume = {99},
  issue = {21},
  pages = {217002},
  numpages = {4},
  year = {2007},
  month = {Nov},
  publisher = {American Physical Society},
  doi = {10.1103/PhysRevLett.99.217002},
  url = {https://link.aps.org/doi/10.1103/PhysRevLett.99.217002}
}

@article{Adroguer,
  title = {{``Probing the helical edge states of a topological insulator by Cooper-pair injection''}},
  author = {Adroguer, P. and Grenier, C. and Carpentier, D. and Cayssol, J. and Degiovanni, P. and Orignac, E.},
  journal = {Phys. Rev. B},
  volume = {82},
  issue = {8},
  pages = {081303},
  numpages = {4},
  year = {2010},
  month = {Aug},
  publisher = {American Physical Society},
  doi = {10.1103/PhysRevB.82.081303},
  url = {https://link.aps.org/doi/10.1103/PhysRevB.82.081303}
}

@article{Murani_simus,
  title = {{``Andreev spectrum with high spin-orbit interactions: Revealing spin splitting and topologically protected crossings''}},
  author = {Murani, A. and Chepelianskii, A. and Gu\'eron, S. and Bouchiat, H.},
  journal = {Phys. Rev. B},
  volume = {96},
  issue = {16},
  pages = {165415},
  numpages = {10},
  year = {2017},
  month = {Oct},
  publisher = {American Physical Society},
  doi = {10.1103/PhysRevB.96.165415},
  url = {https://link.aps.org/doi/10.1103/PhysRevB.96.165415}
}

@article{Tchakhov2015,
  title = {{``Quantum interference of edge supercurrents in a two-dimensional topological insulator''}},
  author = {Tkachov, G. and Burset, P. and Trauzettel, B. and Hankiewicz, E. M.},
  journal = {Phys. Rev. B},
  volume = {92},
  issue = {4},
  pages = {045408},
  numpages = {7},
  year = {2015},
  month = {Jul},
  publisher = {American Physical Society},
  doi = {10.1103/PhysRevB.92.045408},
  url = {https://link.aps.org/doi/10.1103/PhysRevB.92.045408}
}

@article{Rashba1959,
  author       = {E. I. Rashba and V. I. Sheka},
  title = {{``Symmetry of Energy Bands in Crystals of Wurtzite Type $\mathrm{II}$. Symmetry of Bands with Spin-Orbit Interaction Included''}},
  journal      = {Fiz. Tverd. Tela: Collected Papers},
  volume       = {2},
  pages        = {162--176},
  year         = {1959},
  address      = {Leningrad},
  note         = {In Russian; English translation available in the Supplemental Material of G. Bihlmayer, O. Rader, and R. Winkler, ``Focus on the Rashba Effect,'' New J. Phys. 17, 050202 (2015)},
  url          = {https://dash.harvard.edu/bitstreams/7312037d-b15f-6bd4-e053-0100007fdf3b/download},
  howpublished = {English translation reprinted in 2015},
}

@misc{hu2026bibr,
      title = {{``Direct Visualization of Room-temperature Stair-stepped Quantum Spin Hall States in Bi4Br4''}}, 
      author={Zhiqiang Hu and Yuqi Zhang and Yuyang Wang and Kebin Xiao and Xiang Li and Zhiwei Wang and Huaixin Yang and Yugui Yao and Qi-Kun Xue and Wei Li},
      year={2026},
      eprint={2602.09660},
      archivePrefix={arXiv},
      primaryClass={cond-mat.mes-hall},
      url={https://arxiv.org/abs/2602.09660}, 
}

@article{Budzin2008PRL,
  title = {{``Direct Coupling Between Magnetism and Superconducting Current in the Josephson ${\ensuremath{\varphi}}_{0}$ Junction''}},
  author = {Buzdin, A.},
  journal = {Phys. Rev. Lett.},
  volume = {101},
  issue = {10},
  pages = {107005},
  numpages = {4},
  year = {2008},
  month = {Sep},
  publisher = {American Physical Society},
  doi = {10.1103/PhysRevLett.101.107005},
  url = {https://link.aps.org/doi/10.1103/PhysRevLett.101.107005}
}

@article{Hou2023PRL,
  title = {{``Ubiquitous Superconducting Diode Effect in Superconductor Thin Films''}},
  author = {Hou, Yasen and Nichele, Fabrizio and Chi, Hang and Lodesani, Alessandro and Wu, Yingying and Ritter, Markus F. and Haxell, Daniel Z. and Davydova, Margarita and Ili\ifmmode \acute{c}\else \'{c}\fi{}, Stefan and Glezakou-Elbert, Ourania and Varambally, Amith and Bergeret, F. Sebastian and Kamra, Akashdeep and Fu, Liang and Lee, Patrick A. and Moodera, Jagadeesh S.},
  journal = {Phys. Rev. Lett.},
  volume = {131},
  issue = {2},
  pages = {027001},
  numpages = {6},
  year = {2023},
  month = {Jul},
  publisher = {American Physical Society},
  doi = {10.1103/PhysRevLett.131.027001},
  url = {https://link.aps.org/doi/10.1103/PhysRevLett.131.027001}
}

@misc{Gorini2026,
      title={{``Topological fragility and bilinear magnetoelectric resistance in gapless edge states''}}, 
      author={Cosimo Gorini and Matthieu Bard and Sophie Gueron and Hélène Bouchiat and Giovanni Vignale},
      year={2026},
      eprint={2605.25774},
      archivePrefix={arXiv},
      primaryClass={cond-mat.mes-hall},
      url={https://arxiv.org/abs/2605.25774}, 
}

@article{Onsager,
  title = {{''Reciprocal Relations in Irreversible Processes. II.''}},
  author = {Onsager, Lars},
  journal = {Phys. Rev.},
  volume = {38},
  issue = {12},
  pages = {2265--2279},
  numpages = {0},
  year = {1931},
  month = {Dec},
  publisher = {American Physical Society},
  doi = {10.1103/PhysRev.38.2265},
  url = {https://link.aps.org/doi/10.1103/PhysRev.38.2265}
}

@article{EdelsteinS,
  title = {{``Magnetoelectric Effect in Polar Superconductors''}},
  author = {Edelstein, Victor M.},
  journal = {Phys. Rev. Lett.},
  volume = {75},
  issue = {10},
  pages = {2004--2007},
  numpages = {0},
  year = {1995},
  month = {Sep},
  publisher = {American Physical Society},
  doi = {10.1103/PhysRevLett.75.2004},
  url = {https://link.aps.org/doi/10.1103/PhysRevLett.75.2004}
}

@article{Kanemele,
  title = {{``Quantum Spin Hall Effect in Graphene''}},
  author = {Kane, C. L. and Mele, E. J.},
  journal = {Phys. Rev. Lett.},
  volume = {95},
  issue = {22},
  pages = {226801},
  numpages = {4},
  year = {2005},
  month = {Nov},
  publisher = {American Physical Society},
  doi = {10.1103/PhysRevLett.95.226801},
  url = {https://link.aps.org/doi/10.1103/PhysRevLett.95.226801}
}

@article{bobcvova,
  title = {{``Theory of a two-dimensional superconductor with broken inversion symmetry''}},
  author = {Dimitrova, Olga and Feigelman, M. V.},
  journal = {Phys. Rev. B},
  volume = {76},
  issue = {1},
  pages = {014522},
  numpages = {22},
  year = {2007},
  month = {Jul},
  publisher = {American Physical Society},
  doi = {10.1103/PhysRevB.76.014522},
  url = {https://link.aps.org/doi/10.1103/PhysRevB.76.014522}
}

@article{ParkOAM,
  title = {``Orbital-Angular-Momentum Based Origin of Rashba-Type Surface Band Splitting''},
  author = {Park, Seung Ryong and Kim, Choong H. and Yu, Jaejun and Han, Jung Hoon and Kim, Changyoung},
  journal = {Phys. Rev. Lett.},
  volume = {107},
  issue = {15},
  pages = {156803},
  numpages = {5},
  year = {2011},
  month = {Oct},
  publisher = {American Physical Society},
  doi = {10.1103/PhysRevLett.107.156803},
  url = {https://link.aps.org/doi/10.1103/PhysRevLett.107.156803}
}

@article{vesta,
author = {Momma, Koichi and Izumi, Fujio},
title = {{``VESTA: a three-dimensional visualization system for electronic and structural analysis''}},
journal = {Journal of Applied Crystallography},
volume = {41},
number = {3},
pages = {653-658},
doi = {https://doi.org/10.1107/S0021889808012016},
url = {https://onlinelibrary.wiley.com/doi/abs/10.1107/S0021889808012016},
eprint = {https://onlinelibrary.wiley.com/doi/pdf/10.1107/S0021889808012016},
year = {2008}
}

@article{VidyaTaylor2021NatComm,
	author = {Aggarwal, Leena and Zhu, Penghao and Hughes, Taylor L. and Madhavan, Vidya},
	date = {2021/07/20},
	doi = {10.1038/s41467-021-24683-8},
	id = {Aggarwal2021},
	isbn = {2041-1723},
	journal = {Nature Communications},
	number = {1},
	pages = {4420},
	title = {{``Evidence for higher order topology in Bi and Bi$_{0.92}$Sb$_{0.08}$''}},
	url = {https://doi.org/10.1038/s41467-021-24683-8},
	volume = {12},
	year = {2021}}

@article{Go2017SciRep,
	author = {Go, Dongwook and Hanke, Jan-Philipp and Buhl, Patrick M. and Freimuth, Frank and Bihlmayer, Gustav and Lee, Hyun-Woo and Mokrousov, Yuriy and Bl{\"u}gel, Stefan},
	date = {2017/04/25},
	doi = {10.1038/srep46742},
	id = {Go2017},
	isbn = {2045-2322},
	journal = {Scientific Reports},
	number = {1},
	pages = {46742},
	title = {{``Toward surface orbitronics: giant orbital magnetism from the orbital Rashba effect at the surface of sp-metals''}},
	url = {https://doi.org/10.1038/srep46742},
	volume = {7},
	year = {2017}}

@article{Souto2022PRL,
  title = {Josephson Diode Effect in Supercurrent Interferometers},
  author = {Souto, Rub{\'e}n Seoane and Leijnse, Martin and Schrade, Constantin},
  journal = {Phys. Rev. Lett.},
  volume = {129},
  issue = {26},
  pages = {267702},
  numpages = {6},
  year = {2022},
  month = {Dec},
  publisher = {American Physical Society},
  doi = {10.1103/PhysRevLett.129.267702},
  url = {https://link.aps.org/doi/10.1103/PhysRevLett.129.267702}
}

@article{Ciaccia2023PRR,
  title = {{``Gate-tunable Josephson diode in proximitized InAs supercurrent interferometers''}},
  author = {Ciaccia, Carlo and Haller, Roy and Drachmann, Asbj{\o{}}rn C. C. and Lindemann, Tyler and Manfra, Michael J. and Schrade, Constantin and Sch{\"o}nenberger, Christian},
  journal = {Phys. Rev. Res.},
  volume = {5},
  issue = {3},
  pages = {033131},
  numpages = {12},
  year = {2023},
  month = {Aug},
  publisher = {American Physical Society},
  doi = {10.1103/PhysRevResearch.5.033131},
  url = {https://link.aps.org/doi/10.1103/PhysRevResearch.5.033131}
}

@article{Fominov2022,
  title = {{``Asymmetric higher-harmonic SQUID as a Josephson diode''}},
  author = {Fominov, Ya. V. and Mikhailov, D. S.},
  journal = {Phys. Rev. B},
  volume = {106},
  issue = {13},
  pages = {134514},
  numpages = {15},
  year = {2022},
  month = {Oct},
  publisher = {American Physical Society},
  doi = {10.1103/PhysRevB.106.134514},
  url = {https://link.aps.org/doi/10.1103/PhysRevB.106.134514}
}

@article{Davydova2022SciAdv,
	author = {Margarita Davydova and Saranesh Prembabu and Liang Fu},
	doi = {10.1126/sciadv.abo0309},
	eprint = {https://www.science.org/doi/pdf/10.1126/sciadv.abo0309},
	journal = {Science Advances},
	number = {23},
	pages = {eabo0309},
	title = {{``Universal Josephson diode effect''}},
	url = {https://www.science.org/doi/abs/10.1126/sciadv.abo0309},
	volume = {8},
	year = {2022}}

@article{Scharf2024PRB,
  title = {{``Superconducting diode effect in quantum spin Hall insulator based Josephson junctions''}},
  author = {Scharf, Benedikt and Kochan, Denis and Matos-Abiague, Alex},
  journal = {Phys. Rev. B},
  volume = {110},
  issue = {13},
  pages = {134511},
  numpages = {10},
  year = {2024},
  month = {Oct},
  publisher = {American Physical Society},
  doi = {10.1103/PhysRevB.110.134511},
  url = {https://link.aps.org/doi/10.1103/PhysRevB.110.134511}
}

@article{Babich2023,
	author = {Babich, Ian and Kudriashov, Andrei and Baranov, Denis and Stolyarov, Vasily S.},
	doi = {10.1021/acs.nanolett.3c01970},
	eprint = {https://pubs.acs.org/nalefd/article-pdf/23/14/6713/4585676/nl3c01970.pdf},
	issn = {1530-6984},
	journal = {Nano Letters},
	month = {07},
	number = {14},
	pages = {6713-6719},
	title = {{``Limitations of the Current--Phase Relation Measurements by an Asymmetric dc-SQUID''}},
	url = {https://doi.org/10.1021/acs.nanolett.3c01970},
	volume = {23},
	year = {2023}}

@article{Endres2023,
	author = {Endres, Martin and Kononov, Artem and Arachchige, Hasitha Suriya and Yan, Jiaqiang and Mandrus, David and Watanabe, Kenji and Taniguchi, Takashi and Sch{\"o}nenberger, Christian},
	doi = {10.1021/acs.nanolett.3c01416},
	eprint = {https://pubs.acs.org/nalefd/article-pdf/23/10/4654/9296817/nl3c01416.pdf},
	issn = {1530-6984},
	journal = {Nano Letters},
	month = {05},
	number = {10},
	pages = {4654-4659},
	title = {{``Current--Phase Relation of a WTe$_2$ Josephson Junction''}},
	url = {https://doi.org/10.1021/acs.nanolett.3c01416},
	volume = {23},
	year = {2023}}

@misc{liu2026snte,
      title={{``Supercurrent Confined to Edges in Bulk-Conducting SnTe(111) Films''}}, 
      author={Xiaoda Liu and Bomin Zhang and Hongtao Rong and Yufei Zhao and Zi-Jie Yan and Annie G. Wang and Zhiyuan Xi and Pu Xiao and Ke Wang and Chao-Xing Liu and Binghai Yan and Cui-Zu Chang},
      year={2026},
      eprint={2612.09367},
      archivePrefix={arXiv},
      primaryClass={cond-mat.supr-con},
      url={https://arxiv.org/abs/2612.09367}, 
}
}
\end{document}